%% file: main.tex
\documentclass[11pt,a4paper]{article}
\usepackage[affil-it]{authblk}
\input{Preamble}

\usepackage[sortcites,
backend=biber,
maxnames=5,
maxalphanames=5,
date=year,
style=alphabetic,
doi=false,
isbn=false,
url=false,
eprint=true]{biblatex}

\DeclareNameAlias{author}{family-given}
\AtEveryBibitem{
  \clearfield{month}
  \clearfield{url}
  \clearfield{urlyear}
  \clearfield{urlmonth} 
  \ifentrytype{online}{
    \clearfield{year}}
  {
    \clearfield{eprint}}
}
\renewbibmacro*{volume+number+eid}{%
  \printfield{volume}%
  \setunit*{\addnbspace}
  \printfield{number}%
  \setunit{\addcomma\space}%
  \printfield{eid}}
\DeclareFieldFormat[article]{volume}{\textbf{#1}}
\DeclareFieldFormat[article]{number}{\mkbibparens{#1}}
\DeclareFieldFormat*{title}{\textit{#1}}
\DeclareFieldFormat{journaltitle}{#1\isdot}
\renewbibmacro{in:}{}
\makeatother
\allowdisplaybreaks

\begin{document}
\title{Nonlinear stability of Kerr-Newman: the asymptotic region}

\author[1]{Allen Juntao Fang\footnote{allen.fang@polytechnique.edu}}
\author[2]{Elena Giorgi\footnote{elena.giorgi@columbia.edu}}
\author[3]{Jingbo Wan\footnote{jingbo.wan@sorbonne-universite.fr}}

\affil[1]{\small CNRS and Centre de M\'athematique Laurent-Schwartz}
\affil[2]{\small Department of Mathematics, Columbia University}
\affil[3]{\small Laboratoire Jacques-Louis Lions de Sorbonne Universit\'e}

\maketitle

\begin{abstract}
  We study solutions to the Einstein-Maxwell equations which are
  perturbations of Kerr-Newman black holes on a finite asymptotic
  region. In our previous works
  \cite{fangMassCenteredGCMFramework2025,
    fangEinsteinMaxwellEquationsMassCentered2025}, we obtained
  geometric control of the perturbations along a final spacelike
  hypersurface, under suitable gauge assumptions. Here, we extend
  these estimates to the entire asymptotic region by propagating them
  backwards along the outgoing null direction. We control the metric,
  connection, curvature and electromagnetic components of the
  perturbations in terms of norms of the gauge-invariant quantities
  representing gravitational and electromagnetic radiation. Decay
  estimates for these quantities are expected to follow from an
  analysis of the hyperbolic structure of the Einstein-Maxwell
  equations.  In comparison with the vacuum case, a key difficulty is
  that the center-of-mass quantity in electro-vacuum, supported on the
  $\ell=1$ mode, is coupled to the electromagnetic radiation at top
  order.

  In the context of a nonlinear stability proof of Kerr-Newman, the
  decay estimates obtained in this paper correspond to the delicate
  improvement of the bootstrap assumptions in an asymptotic region far
  from the black hole, where both time and radial decay play an
  essential role.
\end{abstract}

\tableofcontents

\section{Introduction}

The Kerr-Newman black holes form a three-parameter family of
stationary solutions to the Einstein-Maxwell equations, representing
rotating and charged black holes parametrized by their mass $M$,
angular momentum $a$, and charge $Q$. The stability problem for this
family has long been central in the study of general relativity, with
outstanding progress in recent years, especially in the subcases of
Schwarzschild \cite{dafermosLinearStabilitySchwarzschild2019,
  klainermanGlobalNonlinearStability2020,dafermosNonlinearStabilitySchwarzschild2021},
Kerr \cite{hafnerLinearStabilitySlowly2021,
  klainermanKerrStabilitySmall2023,
  hintzNonlinearStabilitySubextremal2026,
  szeftelKerrStabilityFull2026, maUniformEnergyBound2020a,
  dafermosBoundednessDecayTeukolsky2019,shlapentokh-rothmanBoundednessDecayTeukolsky2020,shlapentokh-rothmanBoundednessDecayTeukolsky2023, maEnergyMorawetzEstimatesWave2024, dafermosQuasilinearWaveEquations2024, dafermosQuasilinearWaveEquations2026, milletOptimalDecaySolutions2023},
Reissner-Nordstr\"om
\cite{giorgiLinearStabilityReissner2020,giorgiLinearStabilityReissner2020a, apetroaieInstabilityGravitationalElectromagnetic2023, angelopoulosNonlinearStabilityExtremal2026},
and Kerr-Newman black holes
\cite{hintzPerturbationsKerrNewmanBlack2026,
  giorgiBoundednessDecayTeukolsky2023, heLinearStabilityWeakly2026}.
See also \cite{hintzNonlinearStabilityKerr2018, hintzGlobalNonLinearStability2018} for results of nonlinear stability in the presence of a positive cosmological constant. 

A proof of nonlinear black hole stability naturally involves two
complementary tasks: the first is to identify the gauge-invariant
quantities describing the radiation, to derive the hyperbolic
equations that they satisfy, and to analyze their wave-like
dynamics. For perturbations of Kerr-Newman, such quantities were
identified in the second author's earlier work
\cite{giorgiElectromagneticgravitationalPerturbationsKerr2022}, and
they were shown to satisfy a coupled system of generalized Teukolsky
equations. Decay estimates for the linearized system were obtained in
very slowly rotating and very weakly charged Kerr-Newman black holes in
\cite{giorgiBoundednessDecayTeukolsky2023}, and for the nonlinear
system in subextremal Reissner-Nordstr\"om in
\cite{wanjingboNonlinearStabilitySubextremal2025}.

The second task is to choose a gauge for the perturbation and to
control all the remaining gauge-dependent geometric quantities in
terms of the radiation fields.  In
\cite{fangMassCenteredGCMFramework2025,
  fangEinsteinMaxwellEquationsMassCentered2025} we initiated a program
addressing this second difficulty.  The choice of gauge is encoded in
a carefully chosen, teleologically defined hypersurface, which
represents the ``final time'' of the evolution, upon which the
bootstrap argument proving nonlinear stability is anchored. On such a
hypersurface, suitable geometrical conditions are imposed and are then
used to control all the remaining quantities of the perturbation (such
as metric, connection, curvature, electromagnetic components).

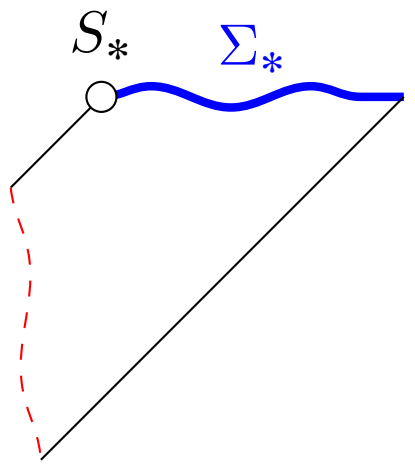
\begin{figure}
  \centering
  \input{MExt.tex}
  \caption{A depiction of the region $\MMext$ with the ``final slice''
    $\Sigma_{*}$ in blue, and the ``final sphere'' $S_{*}$
    highlighted, and a prototypical past boundary, here in red.}
  \label{fig:MExt}
\end{figure}

In this paper, we continue the program addressing the second
aforementioned task initiated in
\cite{fangMassCenteredGCMFramework2025,fangEinsteinMaxwellEquationsMassCentered2025},
where we constructed a future-normalized gauged hypersurface,
following the approach of \cite{klainermanKerrStabilitySmall2023}, on
which all geometric quantities associated with
perturbations of Kerr-Newman can be controlled in terms of a set of
seed data consisting of the gauge-invariant quantities identified in
\cite{giorgiElectromagneticgravitationalPerturbationsKerr2022} which
describe the coupled gravitational and electromagnetic radiation. In
particular we extend the control from the final hypersurface
$\Sigma_*$ to an entire ``asymptotic region'' of the perturbed
spacetime, denoted $\MMext$, whose future spacelike boundary is
$\Sigma_*$ (see~\zcref{fig:MExt}).

The asymptotic region $\MMext$ is equipped with
coordinates
\[ 
(r, u, \theta, \varphi)
\]
where $r$ is the affine parameter along the outgoing null geodesics, normalized by $e_4(r)=1$, and $u$ is constant along them, i.e. $e_4(u)=0$.  The coordinate range is 
\[
1\leq u \leq u_{S_*}, \qquad r\geq r_0
\]
for $r_0$ sufficiently large.
Thus, $\MMext$ represents the ``far-away'' region of the perturbation, in which decay is measured in terms of both $u$ and $r$. A \textit{dominance condition} is imposed on $\Sigma_*$, and it takes the form
\[
r \gtrsim \varepsilon_0^{-1} u^{1+\dec} \qquad \text{on $\Sigma_*$}
\]
for small parameters\footnote{In the full nonlinear stability argument, $\ep_0$ is related to the size of the initial data.} $\varepsilon_0, \dec >0$.

The main result of this paper provides the asymptotic-region part of the nonlinear stability proof. More precisely, we assume bootstrap bounds, with size $\ep=\ep_0^{\frac 2 3}$, for the geometrical quantities of the perturbations, and we then control all the geometric quantities  on $\MMext$ by weighted norms of the gauge invariant seed data and error terms of size $\varepsilon_0$. Since $\varepsilon_0 \ll \varepsilon$, suitable decay estimates for the seed data, expected to be obtained independently from the analysis of the hyperbolic system of PDEs they satisfy, would yield a strict improvement of the bootstrap bounds. 

We give here a rough statement of our main theorem, which is stated as \zcref{final-theorem}.

\begin{theorem}[Main theorem, rough statement]\label{thm:main-intro} 
Let $\Mext$ be an admissible asymptotic region of a perturbation of
a Kerr--Newman black hole, with future boundary given by a
well-chosen hypersurface $\Sigma_*$ as constructed in \cite{fangMassCenteredGCMFramework2025}. Suppose that, for every renormalized geometric quantity $\Gamma$, the bootstrap bound\footnote{Here $\dk=\{ r\nab, r\nab_4, \nab_3\}$ with respect to a principal geodesic structure in $\MMext$, see \zcref{sec:geom-setting}.}
\begin{equation}
\|\dk^{\leq k}\Gamma\|_{L^\infty}
\lesssim
\frac{\varepsilon}
     {ru^{1+\dec}},
\qquad k\leq N, \qquad \dec>0
\label{eq:BA-intro}
\end{equation}
holds. Then, for $k \leq N-21$ 
\begin{equation}
\|\dk^{\leq k}\Gamma\|_{L^\infty}
\lesssim
\mathcal G_\Gamma^k[\mathrm{seed}]
+
\frac{\varepsilon_0}
     {ru^{1+\dec}}.
\end{equation}

Moreover, if the bootstrap bound
\begin{equation}
\|\dk^{\leq k}\Gag\|_{L^\infty}
\lesssim
\frac{\varepsilon}
     {r^2u^{\frac 12+\dec}},
\qquad k\leq N, \qquad \dec>0,
\label{eq:BA-intro-Gag}
\end{equation}
holds for a subset of the renormalized geometric quantities denoted $\Gag$, then for $k \leq N-21$ 
\begin{equation}
\|\dk^{\leq k}\Gag\|_{L^\infty}
\lesssim
\tilde{\mathcal G}_\Gamma^k[\mathrm{seed}]
+
\frac{\varepsilon_0}
     {r^2u^{\frac 12+\dec}}.
\end{equation}

Here $\mathcal G_\Gamma^k[\mathrm{seed}]$ and $\tilde{\mathcal G}_\Gamma^k[\mathrm{seed}]$ schematically denote
appropriately weighted, and in some cases integrated, norms of the
gauge-invariant quantities describing the coupled gravitational and
electromagnetic radiation.

\end{theorem}

\zcref{thm:main-intro} isolates the gauge dependent part of the
nonlinear stability argument in the asymptotic region from the control 
of the gauge independent quantities. Once suitable decay estimates are
obtained for such seed data from their hyperbolic system, the
corresponding bounds for $\mathcal G_\Gamma^k[\mathrm{seed}]$ and $\tilde{\mathcal G}_\Gamma^k[\mathrm{seed}]$ can be
inserted in the Theorem above.

\begin{corollary}[Rough statement of \zcref{main-corollary}]
Suppose that the bootstrap bounds \eqref{eq:BA-intro} and \eqref{eq:BA-intro-Gag} hold, and that in addition 
\[
\mathcal G_\Gamma^k[\mathrm{seed}]
\lesssim
\frac{\varepsilon_0}
     {ru^{1+\dec}}, \qquad \tilde{\mathcal G}_\Gamma^k[\mathrm{seed}]\lesssim
\frac{\varepsilon_0}
     {r^2u^{\frac 1 2+\dec}}, \qquad \text{$k\leq N-21$.}
\]
Then on $\Mext$ for $k \leq N-21$
\begin{align}\label{eq:statement-corollary-intro}
    \|\dk^{\leq k}\Gamma\|_{L^\infty}
\lesssim
\frac{\varepsilon_0}
     {ru^{1+\dec}}, \qquad \|\dk^{\leq k}\Gag\|_{L^\infty}
\lesssim
\frac{\varepsilon_0}
     {r^2u^{\frac 1 2+\dec}}.
\end{align}
\end{corollary}

Since $\varepsilon_0\ll\varepsilon$, in particular
\eqref{eq:statement-corollary-intro} improves the bootstrap
assumptions \eqref{eq:BA-intro} and \eqref{eq:BA-intro-Gag} in the
asymptotic region $\MMext$. To compare to the vacuum case,
\zcref{thm:main-intro} provides the Kerr--Newman counterpart of
Theorem M4\footnote{Notice that this is different than the proof of nonlinear
  stability in the exterior region
  \cite{shenKerrStabilityExternal2024}, which addresses a
  complementary region which is the causal past of a fixed point at
  null infinity.} in the proof of the nonlinear stability of slowly
rotating Kerr in \cite{klainermanKerrStabilitySmall2023}.

Here are a few remarks concerning \zcref{thm:main-intro}.

\paragraph{The seed data and the bootstrap assumptions.}

The norms $\mathcal G_\Gamma^k[\mathrm{seed}]$ and
$\tilde{\mathcal G}_\Gamma^k[\mathrm{seed}]$ appearing in
\zcref{thm:main-intro} are not purely pointwise. In fact, since the
proof involves transport equations in the outgoing null direction,
they also contain integrated weighted norms of the gauge invariant
quantities along the outgoing null direction.  In a complete nonlinear
stability proof, the hyperbolic estimates for the gauge invariant
quantities and the estimates for the geometric gauge dependent ones
established here are expected to be proved within a common bootstrap
scheme. The present work establishes that control of the gauge
invariant quantities yields control of all the remaining geometric
quantities throughout the asymptotic region.  In particular, some of the
bootstrap assumptions are needed in the proof of
\zcref{thm:main-intro} while others are imposed in view of the
analysis of the nonlinear coupled Teukolsky system (see already
\zcref{rem:bootstrap-ass-nonl}).

\paragraph{Comparison with Theorem M4 in \cite{klainermanKerrStabilitySmall2023}.}

 In the proof of nonlinear stability of Kerr, the decay
estimates for the gauge invariant quantities are obtained as part of Theorem
M1 in \cite{giorgiWaveEquationsEstimates2024}. Consequently, the seed
data norms entering in Theorem M4 of \cite{klainermanKerrStabilitySmall2023} can be replaced there by explicit
bounds in terms of $\varepsilon_0$.  Here, in order to keep the
argument as modular as possible, we maintain the explicit dependence
on the gauge invariant quantities and their integrated norms.  Once
decay estimates for the nonlinear system of Teukolsky equations are
available, they can be inserted in the present result as an
independent input.

\paragraph{The choice of gauge and the center of mass.}

As in the proof of nonlinear stability of Kerr, the choice of gauge
is encoded in the final hypersurface $\Sigma_*$. In
\cite{fangMassCenteredGCMFramework2025}, generalizing the
constructions in
\cite{klainermanConstructionGCMSpheres2022,
klainermanEffectiveResultsUniformization2022,
shenConstructionGCMHypersurfaces2023}, we constructed a hypersurface
foliated by \emph{mass-centered} General Covariantly Modulated
(GCM) spheres, satisfying geometric conditions independent of the
choice of initial data and adapted to charged black holes.

One of the subtleties in electrovacuum is the identification of the
 correct notion of center of mass. 
 Our construction led to a renormalization of the curvature component $(\div\b)_{\ell=1}$, denoted $(\bm C)_{\ell=1}$,
which satisfies an integrable transport equation in the outgoing null
direction. In \cite{fangEinsteinMaxwellEquationsMassCentered2025} we showed
 that, on a hypersurface foliated with such mass-centered GCM spheres
 and satisfying the dominance condition, all
 geometric quantities associated with perturbations of Kerr-Newman can
 be controlled in terms of a set of seed data, consisting of the gauge-invariant quantities.

The identification and control of the
distinguished quantity $(\bm C)_{\ell=1}$ on $\Sigma_*$ in
\cite{fangEinsteinMaxwellEquationsMassCentered2025,fangMassCenteredGCMFramework2025},
plays a critical role in the present work.  The integrable transport equation of $(\bm C)_{\ell=1}$ then allows one to extend
the control of $(\bm C)_{\ell=1}$ achieved in
\cite{fangEinsteinMaxwellEquationsMassCentered2025,fangMassCenteredGCMFramework2025}
off the final slice $\Sigma_{*}$ and into the asymptotic region
$\MMext$, where it also yields control of $(\div \b)_{\ell=1}$.

\paragraph{Coupling with the electromagnetic radiation.}

The overall strategy of the proof follows closely that
of the proof of Theorem M4 in
\cite{klainermanKerrStabilitySmall2023}. There is, however, one
notable difference. In vacuum, the estimates for the geometric
quantities are conditional on the center of mass (see also \cite{klainermanCanonicalFoliationNull2024}), encoded by the
curvature component
\[
(\div \b)_{\ell=1}.
\]
This quantity is then subsequently controlled by an integrable transport equation.
In electrovacuum, the corresponding estimates are conditional on three quantities: 
\[
(\div \b)_{\ell=1},
\qquad
(\rhoFc)_{\ell=0},
\qquad
\bbF,
\]
representing, respectively, the center of mass, the charge and the
incoming electromagnetic radiation. The transport estimates for these
three quantities are coupled. We first control
the charge mode and the incoming electromagnetic radiation in
terms of integrals of the center-of-mass mode. Substituting these
estimates into the transport equation for the latter, we close
the argument through of a backward Gr\"onwall inequality.

\subsection{Sketch of the proof}

We give here a brief overview of the proof. The overarching idea is to
propagate the control obtained on the mass-centered GCM hypersurface
$\Sigma_*$ in \cite{fangEinsteinMaxwellEquationsMassCentered2025}
backwards into the asymptotic region $\Mext$, along the outgoing null
generators. This is achieved through a carefully organized hierarchy
of transport and elliptic estimates. The principal difficulty lies
in improving the time-integrable decay rates, since many of the
transport equations for the geometric quantities do not have
right-hand sides that are directly integrable with the desired
weights. The proof proceeds in the following steps.

\begin{enumerate}
\item \emph{Transfer of the estimates on $\Sigma_*$ to the outgoing principal geodesic frame of $\MMext$.}

  The estimates obtained in
  \cite{fangEinsteinMaxwellEquationsMassCentered2025}
  are expressed in the integrable frame on $\Sigma_*$, adapted to its
  foliation by spheres. By contrast, the asymptotic
  region $\Mext$ is equipped with an outgoing principal geodesic structure
  whose horizontal distribution is, in general, non-integrable and which
  is initialized from data on $\Sigma_*$. We first transform the
  estimates on $\Sigma_*$ from the integrable frame to the outgoing principal geodesic
  frame of $\Mext$.

  This yields
  \zcref{prop:improvedesitmatesfortemporalframeofMextonSigmastar},
  which schematically states that
  \begin{align*}
    \|\dk^{\leq k}\Gamma^{(ext)}\|_{L^\infty}
    \lesssim
    \mathcal G_\Gamma^k[\mathrm{seed}]
    +
    \frac{\varepsilon_0}
    {ru^{1+\dec}}
    \qquad\text{on }\Sigma_*,\\
    \|\dk^{\leq k}\Gag^{(ext)}\|_{L^\infty}
    \lesssim
    \tilde{\mathcal G}_\Gamma^k[\mathrm{seed}]
    +
    \frac{\varepsilon_0}
    {r^2u^{\frac 12+\dec}} \qquad\text{on }\Sigma_*,
  \end{align*}
  where $\Gamma^{(ext)}$ denotes a geometric quantity expressed in the
  outgoing principal geodesic frame.

\item \emph{First transport estimates and renormalized quantities.}

  Once correct boundary estimates have been established on
  $\Sigma_{*}$, we propagate them backwards from $\Sigma_*$ along the
  outgoing null generators, given by $\partial_r$. With the exception
  of the null expansion $\trch$, however, the geometric quantities needed at this stage
  do not directly satisfy transport equations with integrable
  right-hand sides.
Nonetheless, by appropriate algebraic manipulation, one can produce
  three renormalized quantities that do satisfy directly integrable
  transport equations, just like in the Kerr analysis (see section
  6.3.1 of \cite{klainermanKerrStabilitySmall2023})
  \[
    [\Hc]_{\mathrm{ren}},
    \qquad
    [\widecheck{\DD\cos\theta}]_{\mathrm{ren}},
    \qquad
    \overline q q^2[\Mc]_{\mathrm{ren}}.
  \]
  These renormalizations are designed so that the non-integrable
  leading terms cancel. Their transport equations then involve only
  $\trch$ and gauge-invariant source terms with integrable weights. We
  first integrate the equation for $\trch$ and then the transport
  equations for the three renormalized quantities.
  
\item \emph{Commuted transport equations and conditional estimates.}

  Unfortunately, the remaining geometric quantities do not satisfy
  integrable transport estimates, which complicates the proof of the
  first family of estimates in \zcref{thm:main-intro}, namely
  the bounds with decay
  \[
    r^{-1}u^{-1-\dec}.
  \]
  Consider for instance the outgoing null transport equation satisfied
  by $\widehat{X}$ (the complexification of $\chih)$,
  \begin{equation}
    \label{eq:intro:Xh-e4-eqn}
    \nab_4\Xh+\Re\left(\frac{2}{q}\right)\Xh = -A + \epsilon^2r^{-4} u^{-1-\dec},
  \end{equation}
  where $q=r+ia\cos\th$ and $A$ is the complexification of the gauge invariant quantity $\alpha$.
  Since one only expects $A$ to
  decay like $r^{-2}u^{-1-\dec}$, one cannot directly integrate
  \zcref{eq:intro:Xh-e4-eqn} to prove $u^{-1-\dec}$ decay for $\Xh$.
  Instead, we take advantage of the fact that Kerr-Newman is
  stationary, and that $\Lieb_{\T}$ of the gauge invariant quantities
  displays improved $r$ decay, where $\T$ is the perturbed time vectorfield (see for example the bootstrap
  assumptions for $A$ in \zcref{Ref1-smallk:B}, recalling that
  $\Lieb_{\T}$ is, to leading-order in terms of weights at infinity,
  $e_3$), by instead considering the twice-commuted equation
  \begin{equation}
    \label{eq:intro:LieT-Xh-e4-eqn}
    \nab_4\Lieb_{\T}^2\Xh+\Re\left(\frac{2}{q}\right)\Lieb_{\T}^2\Xh = -\Lieb_{\T}^2A + \epsilon^2r^{-4} u^{-1-\dec},
  \end{equation}
  which is directly integrable to yield commuted estimates.  We then
  combine these commuted estimates with elliptic identities on the
  spheres $S(u,r)$. This yields control of most of the quantities in
  $\Gag$, as well as additional quantities, conditionally on the three
  exceptional quantities
  \[
    (\ov\DD\c B)_{\ell=1},
    \qquad
    (\PFc)_{\ell=0},
    \qquad
    \BBF,
  \]
  which are the complexification of the center-of-mass quantity, the charge quantity, and the incoming
  electromagnetic radiation quantity respectively.

\item \emph{Closure of the coupled center-of-mass, charge, and electromagnetic estimates.}

  We next control the three quantities on which the preceding estimates
  are conditional. Their transport equations form a coupled system.
  First, we integrate the transport equations for the charge mode
  $(\PFc)_{\ell=0}$ and for the incoming electromagnetic component
  $\BBF$. This yields estimates for both quantities in terms of an
  integral of the center-of-mass quantity
    $(\ov\DD\c B)_{\ell=1}$.

  The appearance of $(\PFc)_{\ell=0}$ is due to the fact that the
  outgoing horizontal structure is non-integrable, since projecting
  the transport equation for $\PFc$ onto its $\ell=0$ mode does not
  simply eliminate the angular-divergence term. The resulting error
  terms couple the charge mode to the remaining electromagnetic
  components.  This differs from the treatment of the $\ell=0$ mode of
  the curvature quantity $P$, which is controlled through the
  renormalized mass-aspect quantity $[\Mc]_{\mathrm{ren}}$ introduced in Step~2.

  The transport equation for the center-of-mass mode, in turn, involves
  both $(\PFc)_{\ell=0}$ and $\BBF$. Substituting their conditional
  estimates into this equation leads to an inequality of the form
  \[
    f(r)
    \lesssim
    A(r)
    +
    \int_r^{r_*(u)}
    \lambda^{-3}f(\lambda)\,d\lambda,
    \qquad
    f(r)
    =
    r^5\left|(\ov\DD\c B)_{\ell=1}\right|.
  \]
  A backward Gr\"onwall inequality then provides an unconditional estimate
  for the center-of-mass quantity. Inserting this estimate back into the
  transport bounds for $(\PFc)_{\ell=0}$ and $\BBF$ closes the coupled
  system and yields unconditional control of all three quantities.

  This additional argument is absent in the vacuum Kerr case, where
  the estimates are conditional only on the center-of-mass quantity, which
  can be controlled directly through its integrable transport
  equation.

\item \emph{Completion of the transport hierarchy and the second
    decay regime.}
  
  Once the center-of-mass quantity, the charge quantity, and $\BBF$ have been
  controlled, the conditional elliptic estimates obtained in Step~3
  become unconditional. The remaining quantities can then be estimated
  successively through a triangular hierarchy of outgoing transport
  equations. This completes the bounds with decay
  \[
    r^{-1}u^{-1-\dec}
  \]
  for all the renormalized geometric quantities.

  It remains to establish the second family of estimates in
  \zcref{thm:main-intro}, namely
  \[
    r^{-2}u^{-\frac12-\dec}
  \]
  for the quantities in $\Gag$. These follow from a second, simpler
  transport--elliptic hierarchy, using the estimates already obtained
  for the gauge-invariant fields and for the geometric quantities
  controlled in the preceding steps. Combining the two decay regimes
  completes the proof of the main theorem.
\end{enumerate}

\subsection{Outline of the paper}
We provide here an outline of the remainder of the paper.
\begin{itemize}
    \item In \zcref{sec:preliminaries} we introduce the necessary preliminaries on perturbations of Kerr-Newman black holes. We also define the norms for the gauge-invariant quantities and state the main theorem. 
    \item In \zcref{sec:decayestimatesPGframeonSigmastar} we transfer the estimates on $\Sigma_*$ obtained in \cite{fangEinsteinMaxwellEquationsMassCentered2025} to the outgoing principal geodesic frame, proving Step 1 above.
    \item In \zcref{sec:renormalized-quantities} we derive the equations and deduce control on the asymptotic region for the three renormalized quantities, completing Step 2 above.
    \item In \zcref{sec:time-integrable-decay} we obtain the estimates for the $\Lieb_{\T}$-commuted equations, first conditional on the center-of-mass, charge and electromagnetic radiation, and then unconditional to those once their coupled system has also been closed. This completes Steps 3 and 4 above.
    \item In \zcref{sec:last-section} we complete the proof of the theorem by obtaining the decay of the remaining quantities by a successive hierarchy of transport equations. This completes Step 5 above.
\end{itemize}

\paragraph{Acknowledgments}

A.J.F. acknowledges support from the Deutsche
Forschungsgemeinschaft (DFG, German Research Foundation) through
Germany’s Excellence Strategy EXC 2044/2 390685587, Mathematics
M\"{u}nster: Dynamics–Geometry–Structure, from the Alexander von
Humboldt Foundation in the framework of the Alexander von Humboldt
Professorship endowed by the Federal Ministry of Education and
Research, and from NSF award DMS-2303241. E.G. acknowledges the support of NSF Grant DMS-2336118 and of a grant of the Sloan Foundation. J.W. is supported by ERC-2023 AdG 101141855 BlaHSt.

\paragraph{AI disclosure.} The mathematical arguments of the paper were developed by the authors without the use of AI tools. ChatGPT was subsequently used for proof-reading and typos corrections. 

\section{Preliminaries}
\label{sec:preliminaries}

In this paper we study spacetime solutions to the Einstein--Maxwell equations
\begin{align}
  \label{eq:EM}
  \operatorname{Ric}[\g]
  =2\F\c\F-\frac12\g|\F|^2,
  \qquad
  \div\F=0,
  \qquad
  d\F=0,
\end{align}
where $\operatorname{Ric}[\g]$ is the Ricci curvature of the Lorentzian
metric $\g$ and $\F$ is an electromagnetic $2$-form.

\subsection{Null frames and principal geodesic structures}
\label{subsection:review-horiz.structures}


We recall here the geometric settings for horizontal structures
introduced in \cite{giorgiWaveEquationsEstimates2024}.

Consider a fixed null pair $e_3, e_4$, i.e.
$\g(e_3, e_3)=\g(e_4, e_4)=0$, $\g(e_3, e_4)=-2,$ and denote by
$\O(\MM)$ the vector space of horizontal vectorfields $X$ on $\MM$,
i.e.  $\g(e_3, X)= \g(e_4, X)=0$.  A null frame on $\MM$ consists of a
choice of horizontal vectorfields $e_1, e_2$, such that
$\g(e_a, e_b)=\de_{ab}$ for $a,b=1,2$.

For $X,Y\in\mathcal \O(\mathcal M)$, define
\[
\chi(X,Y):=\mathbf g(\mathbf D_Xe_4,Y),
\qquad
\underline\chi(X,Y):=\mathbf g(\mathbf D_Xe_3,Y),
\]
where $\D$ denotes the Levi-Civita connection of the metric $\g$.
The horizontal structure is integrable if $\O(\mathcal M)$ is
an integrable distribution, equivalently if both $\chi$ and
$\underline\chi$ are symmetric. Let
\[
\epsilon(X,Y):=\frac12\epsilon(X,Y,e_3,e_4)
\]
be the induced horizontal volume form. We set
\[
\begin{gathered}
\tr\chi=\delta^{ab}\chi_{ab},\qquad
{}^{(a)}\tr\chi=\epsilon^{ab}\chi_{ab},\\
\tr\underline\chi=\delta^{ab}\underline\chi_{ab},\qquad
{}^{(a)}\tr\underline\chi=\epsilon^{ab}\underline\chi_{ab},
\end{gathered}
\]
and decompose
\[
\chi=\widehat\chi+\frac12\delta\,\tr\chi
+\frac12\epsilon\,{}^{(a)}\tr\chi,
\qquad
\underline\chi=\widehat{\underline\chi}
+\frac12\delta\,\tr\underline\chi
+\frac12\epsilon\,{}^{(a)}\tr\underline\chi.
\]

Let $\Pi$ denote the orthogonal projection onto $\O(\mathcal M)$.
The induced horizontal covariant derivatives are defined by
\[
\nabla_XU:=\Pi(\mathbf D_XU),
\qquad X\in\mathcal \O(\mathcal M)\cup\{e_3,e_4\},
\]
with $\Pi$ applied to every tensorial index.

For a horizontal covariant $k$-tensor $U$, let
$\slashed{\mathcal L}_XU$ denote the horizontal projection of
$\mathcal L_XU$. In horizontal indices,
\begin{equation}\label{eq:projectedLie}
(\slashed{\mathcal L}_XU)_{a_1\ldots a_k}
=
\nabla_XU_{a_1\ldots a_k}
+\sum_{j=1}^k
\mathbf D_{a_j}X^b\,
U_{a_1\ldots b\ldots a_k}.
\end{equation}




Relative to a null frame $(e_1,e_2,e_3,e_4)$, we use the connection
coefficients
\begin{gather*}
\underline\chi_{ab}=\mathbf g(\mathbf D_ae_3,e_b),\qquad
\chi_{ab}=\mathbf g(\mathbf D_ae_4,e_b),\\
\underline\xi_a=\frac12\mathbf g(\mathbf D_3e_3,e_a),\qquad
\xi_a=\frac12\mathbf g(\mathbf D_4e_4,e_a),\\
\underline\omega=\frac14\mathbf g(\mathbf D_3e_3,e_4),\qquad
\omega=\frac14\mathbf g(\mathbf D_4e_4,e_3),\\
\underline\eta_a=\frac12\mathbf g(\mathbf D_4e_3,e_a),\qquad
\eta_a=\frac12\mathbf g(\mathbf D_3e_4,e_a), \qquad \zeta_a=\frac12\mathbf g(\mathbf D_ae_4,e_3).
\end{gather*}
The null curvature and electromagnetic components are
\[
\begin{aligned}
\alpha_{ab}&=\mathbf W(e_a,e_4,e_b,e_4),
&\underline\alpha_{ab}&=\mathbf W(e_a,e_3,e_b,e_3),\\
\beta_a&=\frac12\mathbf W(e_a,e_4,e_3,e_4),
&\underline\beta_a&=\frac12\mathbf W(e_a,e_3,e_3,e_4),\\
\rho&=\frac14\mathbf W(e_3,e_4,e_3,e_4),
&{}^\star\rho&=\frac14{}^\star\mathbf W(e_3,e_4,e_3,e_4),\\
{}^{(\mathbf F)}\beta_a&=\mathbf F(e_a,e_4),
&{}^{(\mathbf F)}\underline\beta_a&=\mathbf F(e_a,e_3),\\
{}^{(\mathbf F)}\rho&=\frac12\mathbf F(e_3,e_4),
&{}^{(\mathbf F)}{}^\star\rho&=\frac12{}^\star\mathbf F(e_3,e_4).
\end{aligned}
\]
where $\W$ is the Weyl curvature of the spacetime metric $\g$ and $\dual \W$ is its Hodge dual.

Following \cite{giorgiWaveEquationsEstimates2024}, we complexify the
horizontal components by setting
\[
\begin{gathered}
X=\chi+i{}^\star\chi,\qquad
\underline X=\underline\chi+i{}^\star\underline\chi,\qquad
H=\eta+i{}^\star\eta,\qquad
\underline H=\underline\eta+i{}^\star\underline\eta,\\
\Xi=\xi+i{}^\star\xi,\qquad
\underline\Xi=\underline\xi+i{}^\star\underline\xi,\qquad
Z=\zeta+i{}^\star\zeta,\\
A=\alpha+i{}^\star\alpha,\qquad
B=\beta+i{}^\star\beta,\qquad
P=\rho+i{}^\star\rho,\qquad
\underline B=\underline\beta+i{}^\star\underline\beta,\qquad
\underline A=\underline\alpha+i{}^\star\underline\alpha,\\
{}^{(\mathbf F)}B
={}^{(\mathbf F)}\beta+i{}^\star{}^{(\mathbf F)}\beta,\qquad
{}^{(\mathbf F)}\underline B
={}^{(\mathbf F)}\underline\beta
+i{}^\star{}^{(\mathbf F)}\underline\beta,\qquad
{}^{(\mathbf F)}P
={}^{(\mathbf F)}\rho+i{}^{(\mathbf F)}{}^\star\rho.
\end{gathered}
\]
In particular,
\[
\tr X=\tr\chi-i{}^{(a)}\tr\chi,\qquad
\tr\underline X
=\tr\underline\chi-i{}^{(a)}\tr\underline\chi.
\]

Finally, for a given horizontal   1-form $\xi$, we recall the frame independent   operators
\begin{align*}
\div\xi&=&\de^{ab}\nab_b\xi_a,\qquad 
\curl\xi=\in^{ab}\nab_a\xi_b,\qquad 
(\nab\hot \xi)_{ba}=\nab_b\xi_a+\nab_a  \xi_b-\de_{ab}( \div \xi),
\end{align*}
and the complexified derivative
\begin{align*}
    \DD:=\nabla+i\dual\nabla.
\end{align*}

As a consequence of the Einstein-Maxwell equations \zcref{eq:EM}, the above Ricci, electromagnetic and curvature components satisfy a list of equations known as null structure, Maxwell and Bianchi identities. See \cite{giorgiElectromagneticgravitationalPerturbationsKerr2022} for a complete list.

\subsubsection{Principal geodesic structures and associated integrable frames}\label{sec:integrable-frame-general}

Because the principal frame of Kerr--Newman is nonintegrable, whereas
elliptic estimates are performed in frames tangent to the spheres, we
will repeatedly pass between different null frames. The general frame
transformation is
\begin{eqnarray}
  \label{eq:changofframedefiningthefrmaeofMext:chap5}
  \begin{aligned}
    (\lambda')^{-1} e_4&=e_4' + (f')^b  e_b' +\frac{1}{4} |f'|^2  e_3',\\
    e_a&= \left(\de_a^b +\frac{1}{2}\fb'_a(f')^b\right) e_b'
         +\frac{1}{2}  \fb'_a  e_4' +\left(\frac{1}{2} f'_a
         +\frac{1}{8}|f'|^2\fb'_a\right)   e_3',\\
    \la' e_3&= \left(1+\frac{1}{2}f'\c\fb'  +\frac{1}{16} |f'|^2  |\fb'|^2\right) e_3' + \left((\fb')^b+\frac{1}{4} |\fb'|^2(f')^b\right) e_b'  + \frac{1}{4} |\fb'|^2 e_4' ,
  \end{aligned}
\end{eqnarray}
 where $f', \fb'$ are arbitrary one forms and $\la'$ is an arbitrary   scalar function.

 We will work in a region equipped with a principal geodesic structure, defined as follows.

 \begin{definition}[Outgoing principal geodesic structure]\label{def:pg-structure}
   An outgoing principal geodesic structure $(r, (\O, e_3, e_4))$
   consists of a null pair $(e_3, e_4)$ and the induced horizontal
   structure $\O(\MM)$ together with a scalar function $r$ such that
   \begin{enumerate}
   \item $e_4$ is a null outgoing geodesic vectorfield, i.e.
     $\D_4 e_4=0$,

   \item $r$ is an affine parameter, i.e. $e_4(r)=1$,

   \item the gradient of $r$, given by $N=\g^{\a\b} \pr_\b r \pr_\a$, is
     perpendicular to $\O(\MM)$.
   \end{enumerate}
 \end{definition}

 Such outgoing principal geodesic structure are initialized on a
 smooth hypersurface $\Sigma$ in the following way.

 \begin{definition}[Principal geodesic data set]\label{def:PG-data-set}
   A principal geodesic data set consists of
   \[
     (\Sigma,r,(\O,e_3,e_4),f),
   \]
   where $\Sigma$ is a smooth hypersurface, $e_4$ is transverse to
   $\Sigma$, $\O$ is tangent to $\Sigma$, and $r$ is regular on
   $\Sigma$ with $\O(r)=0$. Moreover, $f$ is a one-form on the
   leaves of the $r$-foliation satisfying
   \[
     b_\Sigma|f|^2<4,
     \qquad
     \nu=e_3+b_\Sigma e_4\in T\Sigma.
   \]
 \end{definition}

 According to Proposition 2.57 in
 \cite{klainermanKerrStabilitySmall2023}, given a boundary data of a
  outgoing principal geodesic structure
 $(\Sigma, r', (\O', e_3', e_4'), f')$, there exists a unique outgoing principal geodesic
 structure $(r, (\O, e_3, e_4))$ defined in a neighborhood of $\Sigma$
 such that on $\Sigma$ we have $r'=r$ and $(e_3', e_4')$ and
 $(e_3, e_4)$ are related by the transformation formulas
 \eqref{eq:changofframedefiningthefrmaeofMext:chap5} where $f'$ is
 part of the boundary data and
\begin{align}\label{eq:frame-transformation-PG}
    \lambda'=1, \qquad \fb'= -\frac{(\nu(r')-b_{\Sigma})}{1-\frac 1 4 b_{\Sigma}|f|^2}f'.
\end{align}

\paragraph{Associated integrable frame.}
Given an outgoing principal geodesic structure and a function $u$ with
$e_4(u)=0$, assume
\[
e_3(u)>0,
\qquad
(e_3(u))^2+4|\nabla u|^2e_3(r)>0.
\]
Then, according to Lemma 2.22 in
\cite{klainermanKerrStabilitySmall2023}, there is a uniquely
determined associated integrable frame $(e_3',e_4',e_1',e_2')$,
normalized by $\mathbf g(e_3',e_4)=-2$, such that $(e_1',e_2')$ is
tangent to $S(u,r)$.  Let $(\lambda,f,\underline f)$ denote the
coefficients of the frame transformation from the outgoing principal
geodesic frame $(e_3,e_4,e_1,e_2)$ to this primed frame. Then
\begin{align}
  \label{eq:formulas-integrable-frame}
  \begin{split}
    f  &= -\frac{4}{e_3(u)+ \sqrt{(e_3(u))^2 +4|\nab u|^2e_3(r)}}\nab u,\quad   \fb = \frac{2e_3(r)}{\sqrt{(e_3(u))^2 +4|\nab u|^2e_3(r)}}\nab u, \\
    \lambda&= 1+\frac 1 2 f \c \fb + \frac{1}{16} |f|^2 |\fb|^2.
  \end{split}
\end{align}

We refer to such frame as the \emph{associated integrable frame to the
  outgoing principal geodesic structure}.

\subsection{The Kerr--Newman background in the outgoing principal geodesic frame}

The Kerr-Newman metric in standard Boyer-Lindquist coordinates
$(t, r, \th, \phi) $ is given by
\begin{equation*}
  \g_{M,a,Q} = -\frac{\Delta}{|q|^2}\left(dt -a \sin^2\theta d\phi\right)^2
  + \frac{\abs*{q}^2}{\Delta}dr^2
  + \abs*{q}^2d\theta^2
  + \frac{\sin^2\theta}{\abs*{q}^2}\left(
a\,dt - \left(r^2+a^2\right)d\phi
  \right)^2,
\end{equation*}
where
\begin{align*}
  q :={} r + ia\cos\theta, \qquad  \Delta:={} r^2-2Mr + a^2 + Q^2.
\end{align*}
The stationary and axial Killing vector fields are
$\T=\partial_t$ and $\Z=\partial_\phi$, respectively.

The principal null directions $(e_3, e_4)$ for which $e_4$ is geodesic
are given by
\begin{equation}
  \label{eq:Out.PGframe-Kerr}
  \begin{split}
    e_4&=\frac{r^2+a^2}{\Delta}\pr_t+\pr_r+\frac{a}{\Delta}\pr_\phi,\quad
         e_3=\frac{r^2+a^2}{|q|^2}\pr_t-\frac{\Delta}{|q|^2}\pr_r+\frac{a}{|q|^2}\pr_\phi, \\
    e_1&=\frac{1}{|q|}\pr_\th,\quad
         e_2=\frac{a\sin\th}{|q|}\pr_t+\frac{1}{|q|\sin\th}\pr_\phi,
  \end{split}
\end{equation}
where they have been completed to a null frame with $(e_1, e_2)$.

\begin{lemma}
  The function $r$ and the frame \eqref{eq:Out.PGframe-Kerr} define an
  outgoing principal geodesic structure. Relative to this frame,
  \[
    \begin{gathered}
      \BF=\BBF=0,\qquad
      \PF=\frac{Q}{\bar q^2},\\
      A=B=\Bb=\Ab=0,\qquad
      P=-\frac{2M}{q^3}+\frac{2Q^2}{q^3\bar q},\\
      \Xh=\Xbh=\Xi=\Xib=\omega=0,
    \end{gathered}
  \]
  while
  \[
    \begin{aligned}
      \tr X&=\frac2q,
      &
        \tr\Xb&=-\frac{2\Delta q}{|q|^4},
      &
        \Hb&=-\frac{a\bar q}{|q|^2}\Jk,\\
      H&=\frac{aq}{|q|^2}\Jk,
      &
        Z&=\frac{a\bar q}{|q|^2}\Jk,
      &
        \underline\omega&=\frac12\partial_r
                          \left(\frac{\Delta}{|q|^2}\right),
    \end{aligned}
  \]
  where $\Jk=j+i{}^\star j$ is determined by
  \[
    \Jk_1=\frac{i\sin\theta}{|q|},
    \qquad
    \Jk_2=\frac{\sin\theta}{|q|}.
  \]
\end{lemma}

Since
\[
e_4(r)=1,\qquad e_4(\theta)=0,\qquad
e_4(\phi)=\frac a\Delta,
\]
the outgoing principal geodesic coordinates are completed by
\[
u=t-f(r),\qquad f'(r)=\frac{r^2+a^2}{\Delta},
\qquad
\varphi=\phi-h(r),\qquad h'(r)=\frac a\Delta,
\]
so that $e_4(u)=e_4(\varphi)=0$.

\begin{corollary}\label{corollary:Kerr.PG.asymptotics}
  Let $\jS$ be the real horizontal one-form defined by
  \[
    (\jS)_1=0,\qquad (\jS)_2=\frac{\sin\theta}{r}.
  \]
  In the canonical outgoing principal geodesic frame, as $r\to\infty$,
  \[
    \begin{gathered}
      j=(1+O(r^{-2}))\jS,\qquad
      \nabla u=aj,\\
      e_3(r)=-\big(1-\frac{2M}{r} \big)+O(r^{-2}),\qquad
      e_3(u)=2+O(r^{-2})
,    \end{gathered}
  \]
  and
  \[
    \begin{aligned}
      \tr\chi&=\frac2r+O(r^{-3}),
      &
        \tr\underline\chi&=-\frac{2}{r}\big( 1-\frac{2M}{r}\big)+O(r^{-3}),\\
      {}^{(a)}\tr\chi
             &=\frac{2a\cos\theta}{r^2}+O(r^{-4}),
      &
        {}^{(a)}\tr\underline\chi
                         &=\frac{2a\cos\theta}{r^2}\big(1-\frac{2M}{r} \big)+O(r^{-4}),\\
      \underline\omega&=\frac{M}{r^2}+O(r^{-3}),&&
    \end{aligned}
  \]
  while
  \[
    \begin{aligned}
      \underline\eta=-\zeta
      &=-\frac ar\left(
        \jS+\frac{a\cos\theta}{r}{}^\star\jS
        \right)(1+O(r^{-2})),\\
      \eta
      &=\frac ar\left(
        \jS-\frac{a\cos\theta}{r}{}^\star\jS
        \right)(1+O(r^{-2})).
    \end{aligned}
  \]
  Moreover,
  \[
    \begin{aligned}
      \rho&=-\frac{2M}{r^3}+\frac{2Q^2}{r^4}+O(r^{-5}),
      &
        {}^\star\rho&=\frac{6aM\cos\theta}{r^4}+O(r^{-5}),\\
      {}^{(\mathbf F)}\rho&=\frac{Q}{r^2}+O(r^{-3}),
      &
        {}^{(\mathbf F)}{}^\star\rho
                    &=\frac{2aQ\cos\theta}{r^3}+O(r^{-4}).
    \end{aligned}
  \]
\end{corollary}

Finally, \eqref{eq:formulas-integrable-frame} gives
\begin{equation}\label{eq:integrable-frame-KN}
f=-\frac{2|q|^2}{r^2+a^2+\Sigma^K}\nabla u,
\qquad
\fb=-\frac{\Delta}{\Sigma^K}\nabla u,
\end{equation}
where
\[
(\Sigma^K)^2=(r^2+a^2)^2-a^2\sin^2\theta\,\Delta.
\]

\subsection{Geometric setting for perturbations of Kerr--Newman}\label{sec:geom-setting}

We introduce the geometric framework for the asymptotic regions
considered in this paper. A GCM-admissible asymptotic region consists
of a spacetime domain $\Mext$ for large $r$, together
with a final spacelike boundary hypersurface $\Sigma_*$. The
hypersurface $\Sigma_*$ carries electrovacuum mass-centered GCM data
and determines the parameters $(M,a,Q)$, while the outgoing principal geodesic
structure on $\Mext$ is initialized from the corresponding boundary
data.

We first
describe the geometry and data on $\Sigma_*$, then the resulting
outgoing principal geodesic structure on $\Mext$, and finally collect these properties
in the definition of a GCM-admissible asymptotic region
(\zcref{definition-far-region}).

\subsubsection{Geometry and data on $\Sigma_*$}
\label{sec:geom-setting-Si}

\paragraph{Foliation and angular data.}
Let $\Sigma_*$ be a smooth spacelike hypersurface equipped with a null
frame $(e'_3,e'_4)$ and the corresponding horizontal structure
$\O'$. We assume the following.

\begin{enumerate}
\item The hypersurface $\Sigma_*$ is foliated by spheres $S(r')$, where
$r'$ is their area radius, so that
\[
|S(r')|=4\pi(r')^2.
\]
We define $u'$ on $\Sigma_*$ by
\[
u'=c_*-r'
\]
for some constant $c_*$.
\item The foliation has a terminal leaf $S_*$. We denote by
$r'_{S_*}$ and $u'_{S_*}$ the values of $r'$ and $u'$ on $S_*$.
\item On $S_*$ there exist coordinates $(\th', \vphi')$ such that the
  induced metric $g$ on $S_*$ takes the form
\begin{align*}
 g= (r_{S_*}')^2e^{2\phi}\Big( (d\th')^2+ \sin^2 \th' (d\vphi')^2\Big),
\end{align*}
and the  functions 
 \begin{align*}
 J^{(0)} \vcentcolon=\cos\th', \qquad J^{(-)} \vcentcolon=\sin\th'\sin\vphi', \qquad  J^{(+)} \vcentcolon=\sin\th'\cos\vphi',
 \end{align*}
 verify  the balanced  conditions 
\begin{align*}
 \int_{S_*}  J^{(p)} =0, \qquad p=0,+,-.
 \end{align*}
Let $(e'_1,e'_2)$ be the associated orthonormal frame, oriented so that
\[
e'_1=\frac{1}{r'_{S_*}e^\phi}\partial_{\theta'},
\qquad
e'_2=\frac{1}{r'_{S_*}e^\phi\sin\theta'}\partial_{\varphi'}.
\]
On $S_*$ we define the 1-forms $f_0$, $f_+$ and $f_-$ as:
 \begin{align*}
    &(f_0)_1 =0,  \qquad \qquad \qquad  (f_0)_2 =\sin\th', \\
    &(f_+)_1 =\cos\th'\cos\vphi',  \qquad (f_+)_2 =-\sin\vphi',\\
    & (f_-)_1 =\cos\th'\sin\vphi',  \qquad (f_-)_2=\cos\vphi'.
  \end{align*}

\item We denote  the vectorfield tangent to $\Si_*$, orthogonal to the foliation and normalized by the condition $\g(\nu, e'_4)=-2$ by
 \begin{align*}
 \nu= e'_3+b_* e'_4.
 \end{align*}
 The coordinates $(\theta',\varphi')$ are extended along $\Sigma_*$ by
\[
\nu(\theta')=\nu(\varphi')=0,
\]
and the $1$-forms $f_p$, $p=0,\pm$, by
\[
\nab_\nu f_p=0.
\]
We further impose
\[
e'_4(\theta')=e'_4(\varphi')=0.
\]
Consequently, $\nu(J^{(p)})=e'_4(J^{(p)})=0$ for $p=0,+,-$.

      \item The following transversality conditions on $\Si_*$ hold true:
\begin{align*}
\xi^{\Sigma_*}=0, \qquad \om^{\Sigma_*}=0, \qquad \etab^{\Sigma_*}=-\ze^{\Sigma_*}, \qquad  e'_4(r')=1, \qquad e'_4(u')=0,
\end{align*}
where the superscript ${}^{\Sigma_*}$ denotes a quantity defined in terms of the null frame $(e'_3, e'_4)$ of $\Sigma_*$.
Moreover, $(e'_1, e'_2)$ is adapted to the $r'$-foliation on $\Si_*$ and $\nab'(r')= \nab'(u')=0$.
\end{enumerate}

For a scalar function $\lambda$ on a leaf $S\subset\Sigma_*$, we denote
its spherical average and $\ell=1$ coefficients by
\[
\overline{\lambda}
\vcentcolon=\frac1{|S|}\int_S\lambda
=\frac1{4\pi(r')^2}\int_S\lambda, \qquad \lambda_{\ell=1}
\vcentcolon=
\left(\frac{1}{|S|}\int_S J^{(p)}\lambda
\right)_{p=0,+,-}.
\]
Thus, $\lambda_{\ell=1}=0$ means that all three coefficients vanish.

\paragraph{Parameters and renormalized quantities.}
Associated to a hypersurface $\Sigma_*$ satisfying the five points above, we can associate the following constant parameters $(M, a, Q)$.

\begin{definition}\label{def:parameters}
The charge, mass and rotation parameters associated with $\Sigma_*$ are
\[
\begin{gathered}
Q:=\frac1{4\pi}\int_{S_*}\rhoF^{\Sigma_*},\qquad
M:=m+\frac{Q^2}{2r'_{S_*}},\\
\frac{2m}{r'_{S_*}}
:=1+\frac1{16\pi}\int_{S_*}
\tr\chi^{\Sigma_*}\tr\underline\chi^{\Sigma_*},\\
a:=\frac{(r'_{S_*})^3}{8\pi M}
\int_{S_*}J^{(0)}\mathbf J^{\Sigma_*},
\end{gathered}
\]
where
\[
\mathbf J^{\Sigma_*}
:=\curl^{\Sigma_*}\beta^{\Sigma_*}
-\frac{Q}{(r')^2}\curl^{\Sigma_*}\bF^{\Sigma_*}
+\frac{2Q}{(r')^3}{}^\star\rhoF^{\Sigma_*}.
\]
\end{definition}

The parameters $(M,a,Q)$ are used to define the following renormalized
Ricci, electromagnetic and curvature components on $\Sigma_*$:
\begin{align*}
  \trchc^{\Sigma_*} &\vcentcolon=  \ds\trch^{\Sigma_*}-\frac{2}{r'},\qquad
                      \trchbc^{\Sigma_*} \vcentcolon= \ds\trchb^{\Sigma_*}+\frac{2\Up}{r'}, \qquad \ombc^{\Sigma_*} \vcentcolon= \ds\omb^{\Sigma_*}-\frac{M}{(r')^2}+\frac{Q^2}{(r')^3}, \\
  \widecheck{e'_3(r')}^{\Sigma_*} &\vcentcolon= e'_3(r')^{\Sigma_*} +\Up,\qquad
                                    \widecheck{e'_3(u')}^{\Sigma_*} \vcentcolon= e'_3(u')^{\Sigma_*} -2, \\
  \widecheck{b_*}^{\Sigma_*}&: = \ds b_*^{\Sigma_*} + 2 - \Upsilon, \qquad \widecheck{K}^{\Sigma_*}\vcentcolon= K^{\Sigma_*} - \frac{1}{(r')^2}, \\
  \rhoc^{\Sigma_*} &\vcentcolon= \ds \rho^{\Sigma_*} +\frac{2M}{(r')^3}  - \frac{2Q^2}{(r')^4},  \qquad \rhoFc^{\Sigma_*} \vcentcolon= \displaystyle\rhoF^{\Sigma_*} -\frac{Q}{(r')^2},\\
  \widecheck{\mu}^{\Sigma_*} &\vcentcolon= \ds \mu^{\Sigma_*} -\frac{2M}{(r')^3} + \frac{2Q^2}{(r')^4},
\end{align*}
where $\Up = 1-\frac{2M}{r'} + \frac{Q^2}{(r')^2}$, $K$ denotes the Gauss curvature of the spheres $S$ and 
the \emph{mass aspect function} $\mu$ is defined as
\begin{align*}
  \mu\vcentcolon=-\div\ze-\rho +\frac{1}{2}\hch\c\hchb.
\end{align*} 

\begin{remark}\label{rem:charge-normalization}
The Maxwell constraint equations imply that the electric and magnetic
charge fluxes are constant along the $r'$-foliation of $\Sigma_*$. By
the definition of $Q$,
\[
\overline{\rhoFc^{\Sigma_*}}=0.
\]
After applying a fixed electromagnetic duality rotation, we may assume
without loss of generality that the magnetic charge vanishes, and hence
\[
\overline{{}^\star\rhoF^{\Sigma_*}}=0.
\]
\end{remark}

We divide all the linearized geometrical quantities into two sets,
denoted $\Gag, \Gab$, depending on their expected decay:
\begin{align}
  \Ga_{g}^{\Sigma_*}:=\Big\{ &\trchc^{\Sigma_*}, \;  \hch^{\Sigma_*},  \;   \ze^{\Sigma_*},  \;  \trchbc^{\Sigma_*}, \;  r'\a^{\Sigma_*},\;  r'\b^{\Sigma_*}, \; \bF^{\Sigma_*}, \nonumber\\
                             &\; r' \rhoc^{\Sigma_*}, \;  r' \rhod^{\Sigma_*}, \; \dual\rhoF^{\Sigma_*}, \; \rhoFc^{\Sigma_*}, \; r' \muc^{\Sigma_*},  \;  r'\widecheck{K}^{\Sigma_*} \Big\},\label{eq:defintionofGagforChapter5glsdfiuhgs}\\
  \Gab^{\Sigma_*}=\Big\{ &\eta^{\Sigma_*},\;  \hchb^{\Sigma_*}, \; \widecheck{\omb}^{\Sigma_*}, \; \xib^{\Sigma_*},\; r'\bb^{\Sigma_*},\; \aa^{\Sigma_*},  \; \bbF^{\Sigma_*}, \nonumber \\
                             &\; (r')^{-1}\widecheck{e'_3(r')}^{\Sigma_*} , \; (r')^{-1}\widecheck{e'_3(u')}^{\Sigma_*}, \; (r')^{-1} \widecheck{b_*}^{\Sigma_*}\Big\}.  \label{eq:Definition-Ga_b}
\end{align}

\paragraph{Mass-centered GCM conditions.}

We also define the center-of-mass function on $\Sigma_*$ by
\[
\bm C^{\Sigma_*}
\vcentcolon=
\div^{\Sigma_*}\b^{\Sigma_*}
-\frac{Q}{(r')^2}\div^{\Sigma_*}\bF^{\Sigma_*}
+\frac{2Q}{(r')^3}\rhoFc^{\Sigma_*}.
\]

In addition to the properties of $\Sigma_*$ listed above, we will require that $\Sigma_*$ is an electrovacuum mass-centered GCM hypersurface, as introduced in \cite{fangEinsteinMaxwellEquationsMassCentered2025} and recalled in the following.

\begin{definition}\label{def-mass-cent-GCM-h}
We call $\Sigma_*$ an \emph{electrovacuum mass-centered GCM
hypersurface} if, in addition to the preceding geometric assumptions,
the following conditions hold.

On every leaf of the $r'$-foliation of $\Sigma_*$,
\[
\begin{gathered}
\trchc^{\Sigma_*}=0,
\qquad
\trchbc^{\Sigma_*}
=\underline C_0+\sum_{p=0,+,-}\underline C^{(p)}J^{(p)},\\
\widecheck\mu^{\Sigma_*}
=M_0+\sum_{p=0,+,-}M^{(p)}J^{(p)},\\
\bm C^{\Sigma_*}_{\ell=1}=0,
\qquad
\overline{b_*^{\Sigma_*}}
=-1-\frac{2M}{r'}+\frac{Q^2}{(r')^2},
\qquad
\bigl(\div^{\Sigma_*}\xib^{\Sigma_*}\bigr)_{\ell=1}=0,
\end{gathered}
\]
where $\underline C_0,\underline C^{(p)},M_0,M^{(p)}$ are constant on each
leaf, and hence depend only on the foliation parameter.

On the terminal sphere $S_*$, we require in addition
\[
\trchbc^{\Sigma_*}=0,
\qquad
\int_{S_*}J^{(+)}\bm J^{\Sigma_*}=0,
\qquad
\int_{S_*}J^{(-)}\bm J^{\Sigma_*}=0.
\]
\end{definition}

\paragraph{Bootstrap assumptions.}

Finally, we assume two additional properties on the mass-centered GCM hypersurface $\Sigma_*$: 
\begin{enumerate}
\item We assume that there exist positive small constants $\ep>0$,
  $\dec>0$ and a large enough $N>0$ such that for any element of the
  set $\Ga_b^{\Sigma_*}$ and $\Ga_g^{\Sigma_*}$ the following
  \emph{bootstrap assumptions} hold true on $\Si_*$:
  \begin{align}\label{decayGagGabM3}
\|\Gab^{\Sigma_*}\|^*_{\infty,k}
&\les \frac{\ep}{r'(u')^{1+\dec}},
&&0\leq k\leq N,\nonumber\\
\|\Gag^{\Sigma_*}\|^*_{\infty,k}
&\les \frac{\ep}{(r')^2(u')^{\frac12+\dec}},
&&0\leq k\leq N,\nonumber\\
\|\nab_\nu\Gag^{\Sigma_*}\|^*_{\infty,k-1}
&\les \frac{\ep}{(r')^2(u')^{1+\dec}},
&&1\leq k\leq N,
\end{align}
    where $\| \cdot \|^*_{\infty, k}$ denotes the $L^\infty$ norms on
    $S(u') \subset\Si_*$, i.e.
    $$\|f\|^*_{\infty,k}(u')= \sum_{i=0}^k \|\dk_*^i f\|_{\infty
    }(u'),$$ where $\dk_*$ denotes derivatives tangential to $\Si_*$.

  \item We assume that on $S_*$, the values $r'_{S_*}$ and $u'_{S_*}$ are
    related by the following relation
    \begin{align*}
      r'_{S_*}= \de_*\ep_0^{-1}(u'_{S_*})^{1+\dec},
    \end{align*} 
    where $\de_*>0$, $\ep_0>0$ are positive small constants satisfying $\ep=\ep_0^{\frac 2 3}$. 
    This implies in particular on $\Si_*$ the \emph{dominance condition:} 
    \begin{align}\label{dominanceM3}
      \frac{1}{r'} \lesssim \frac{\ep_0}{(u')^{1+\dec}}.
    \end{align}

\end{enumerate}

\subsubsection{The outgoing principal geodesic structure on $\mathcal M^{(ext)}$}

\paragraph{Outgoing principal geodesic foliation and angular data.}

Let $\Mext$ be a spacetime region equipped with an outgoing principal geodesic
structure
\[
\bigl(r,(e_4,e_3),\O\bigr)
\]
as in \zcref{def:pg-structure}. We assume the following.
\begin{enumerate}
\item There exist coordinates $(u,\theta,\varphi)$ such that
  \[
    \begin{gathered}
      \D_4e_4=0,\qquad e_4(r)=1,\qquad \nab r=0,\\
      \xi^{(ext)}=0,\qquad
      \om^{(ext)}=0,\qquad
      \etab^{(ext)}=-\ze^{(ext)},\\
      e_4(u)=e_4(\theta)=e_4(\varphi)=0.
    \end{gathered}
  \]
  Here and below, the superscript ${}^{(ext)}$ indicates that a
  quantity is computed relative to the outgoing principal geodesic
  frame $(e_3,e_4)$ on $\Mext$.
\item The functions
  \[
    J^{(0)}=\cos\theta,\qquad
    J^{(+)}=\sin\theta\cos\varphi,\qquad
    J^{(-)}=\sin\theta\sin\varphi
  \]
  satisfy $e_4(J^{(p)})=0$, $p=0,+,-$. For a scalar function $f$ on a
  sphere $S(u,r)$, we define its $\ell=1$ coefficients by
  \[
    f_{\ell=1}
    \vcentcolon=
    \left(
      \frac1{|S(u, r)|}\int_{S(u,r)}J^{(p)}f
    \right)_{p=0,+,-}.
  \]
\item 
  Set
  \[
    q\vcentcolon=r+ia\cos\theta.
  \]
  The region $\Mext$ is equipped with complex anti-self-dual
  horizontal $1$-forms $\Jk$, $\Jk_\pm$ satisfying,
  \begin{equation*}
    \begin{split}
      \nab_4\Jk &= -\frac{1}{q}\Jk, \qquad \qquad\qquad \quad \quad  \nab_4\Jk_\pm  = -\frac{1}{q}\Jk_\pm,\\
      \Re(\Jk_+)\c\Re(\Jk)&=-\frac{1}{|q|^2}J^{(-)}, \qquad \quad \Re(\Jk_-)\c\Re(\Jk)=\frac{1}{|q|^2}J^{(+)}.
    \end{split}
  \end{equation*}
  Note that the complex horizontal 1-forms $\Jk$, $\Jk_\pm$ verify
  \begin{equation*}
    \Jk = \frac{1}{|q|}\left(f_0+i\dual f_0\right), \quad \quad \Jk_\pm = \frac{1}{|q|}\left(f_\pm+i\dual f_\pm\right) \mbox{ on }\quad\Si_*.
  \end{equation*}
\end{enumerate}

\paragraph{Initialization from $\Sigma_*$.}

The outgoing principal geodesic structure on $\Mext$ is initialized
from the geometric data on its boundary $\Sigma_*$ as follows.

\begin{enumerate}
\item The parameters $(M,a,Q)$ on $\Mext$ are those associated with
  $\Sigma_*$ in Definition~\ref{def:parameters}.

\item The outgoing principal geodesic coordinates are initialized by
  \[
    r=r',\qquad
    u=u',\qquad
    \theta=\theta',\qquad
    \varphi=\varphi'
    \qquad\text{on }\Sigma_*.
  \]

\item Let $(e'_3,e'_4,e'_1,e'_2)$ denote the null frame on $\Sigma_*$
  and $(e_3,e_4,e_1,e_2)$ the outgoing principal geodesic frame on
  $\Mext$. The outgoing principal geodesic structure is initialized
  from the outgoing principal geodesic-data set
  \[
    \bigl(\Sigma_*,r',(\O',e'_3,e'_4),f'\bigr).
  \]
  More precisely, the two frames are related on $\Sigma_*$ by
  \eqref{eq:changofframedefiningthefrmaeofMext:chap5}, with
  \[
    \lambda'=1,\qquad
    f'=\frac{a}{r'}f_0,\qquad
    \fb'
    =-\frac{\nu(r')-b_*}
    {1-\frac14b_*|f'|^2}\,f',
  \]
  as prescribed by \eqref{eq:frame-transformation-PG}.

  Let $(\lambda,f,\fb)$ denote the coefficients of the inverse
  transformation, from the PG frame to the primed frame on $\Sigma_*$.
  By Lemmas 5.79 and 5.81 of
  \cite{klainermanKerrStabilitySmall2023}, they satisfy
  \begin{equation}\label{lemma:controloffpfbplapchangefrmaePGMexttointegSigmastar:chap5}
    \begin{split}
      \lambda
      &=1+O(r^{-2})+r^{-1}\Ga_b^{\Sigma_*},\\
      f
      &=-\frac{a}{r}
        \Bigl(1+O(r^{-2})+r^{-1}\Ga_b^{\Sigma_*}\Bigr)f_0,\\
      \fb
      &=-\frac{a\Up}{r}
        \Bigl(1+O(r^{-2})+r^{-1}\Ga_b^{\Sigma_*}\Bigr)f_0.
    \end{split}
  \end{equation}

  For later use, set
  \[
    \widetilde{\Ga}_b^{\Sigma_*}
    \vcentcolon=
    \Ga_b^{\Sigma_*}
    \cup
    \left\{
      \widecheck{\nab J^{(0)}},
      \widecheck{\nab J^{(+)}},
      \widecheck{\nab J^{(-)}}
    \right\},
  \]
  where
  \[
    \widecheck{\nab J^{(0)}}
    :=\nab J^{(0)}+\frac1r\dual f_0,\qquad
    \widecheck{\nab J^{(+)}}
    :=\nab J^{(+)}-\frac1r f_+,\qquad
    \widecheck{\nab J^{(-)}}
    :=\nab J^{(-)}-\frac1r f_-.
  \]
  Then
  \[
    \begin{split}
      \div f
      &=r^{-1}\dk_*^{\leq1}\widetilde{\Ga}_b^{\Sigma_*}
        +O(r^{-3}),\\
      \curl f
      &=-\frac{2a\cos\theta}{r^2}
        +r^{-1}\dk_*^{\leq1}\widetilde{\Ga}_b^{\Sigma_*}
        +O(r^{-3}),\\
      \nab\hot f
      &=r^{-1}\dk_*^{\leq1}\widetilde{\Ga}_b^{\Sigma_*}
        +O(r^{-3}),\\
      \nab\lambda
      &=O(r^{-3})
        +r^{-2}\dk_*^{\leq1}\widetilde{\Ga}_b^{\Sigma_*}.
    \end{split}
  \]
  The corresponding estimates for $\fb$ hold with
  $-2a\Up\cos\theta/r^2$ as the leading term in its curl.

\end{enumerate}

\paragraph{Renormalized quantities.}
The mass, angular momentum and charge parameters $(M, a, Q)$ allow to define the linearized quantities of the Ricci, electromagnetic and curvature components on $\Mext$.
\begin{definition}\label{def:Ga_gGa_b}
We define the linearized quantities as follows:
\begin{enumerate}
\item Linearization of Ricci, curvature and electromagnetic components:
  \begin{equation*}
    \begin{split}
      \trXc^{(ext)} &:= \tr X^{(ext)}-\frac{2}{q}, \qquad\,
              \trXbc^{(ext)} := \tr\Xb^{(ext)}+\frac{2q\Delta}{|q|^4}, \\
              \Zc^{(ext)} &:= Z^{(ext)}-\frac{a\ov{q}}{|q|^2}\Jk,\\
      \Hc^{(ext)} &:= H^{(ext)}-\frac{aq}{|q|^2}\Jk,\qquad  \ombc^{(ext)} := \omb^{(ext)}  - \frac{1}{2} \pr_r\left(\frac{\De}{|q|^2} \right), \\
      \Pc^{(ext)} &:= P^{(ext)}+\frac{2M}{q^3} - \frac{2Q^2}{q^3\overline{q}}, \qquad    \PFc^{(ext)} := \PF^{(ext)} - \frac{Q}{\overline{q}^2},
    \end{split}
  \end{equation*}
  where $\Delta= r^2-2Mr+a^2+Q^2$.

\item Linearization of derivatives of $r, q, u$:
  \begin{equation*}
    \begin{split}
      \widecheck{\DD q}^{(ext)} &:=\DD^{(ext)} q+a\Jk, \qquad\quad \widecheck{\DD \ov{q}}^{(ext)} :=\DD^{(ext)} \ov{q}-a\Jk, \\
      \widecheck{e_3(r)}^{(ext)} &:= e^{(ext)}_3(r)+\frac{\Delta}{|q|^2},\\
      \widecheck{\DD u}^{(ext)} &:= \DD^{(ext)} u -a\Jk,\qquad \widecheck{e_3(u)}^{(ext)} := e_3(u)^{(ext)} -\frac{2(r^2+a^2)}{|q|^2}.
    \end{split}
  \end{equation*}

\item Linearization of $\Jk$ and $\Jk_\pm$:
  \begin{equation*}
    \begin{split}
      \widecheck{\ov{\DD}\c\Jk}^{(ext)}& := \ov{\DD}^{(ext)}\c\Jk-\frac{4i(r^2+a^2)\cos\th}{|q|^4}, \qquad \widecheck{\nab_3\Jk}^{(ext)}:=\nab^{(ext)}_3\Jk -\frac{\De q}{|q|^4}\Jk,\\
      \widecheck{\ov{\DD}\c\Jk_\pm}^{(ext)}&:=\ov{\DD}^{(ext)}\c \Jk_\pm+\frac{4}{r^2} J^{(\pm)} \pm \frac{4ia^2\cos\th}{|q|^4}J^{(\mp)}, \\  
      \widecheck{\nab_3 \Jk_\pm }^{(ext)} &:= \nab_3^{(ext)} \Jk_\pm - \frac{\De q}{|q|^4} \, \Jk_{\pm} \pm   \,\frac{2a}{|q|^2}  \Jk_{\mp}. 
    \end{split}
  \end{equation*}

\item Linearization of $\Jp$:
  \begin{equation*}
    \begin{split}
     \widecheck{\DD(\cos\theta)}^{(ext)}
\vcentcolon&=
\DD^{(ext)}(\cos\theta)-i\Jk, \qquad \qquad  \qquad \widecheck{\DD(J^{(\pm)})}^{(ext)}:= \DD^{(ext)}(J^{(\pm)})-\Jk_{\pm},
      \\
      \widecheck{e_3(J^{(+)})}^{(ext)}&:=e_3^{(ext)}(J^{(+)}) + \frac{2a}{|q|^2}J^{(-)}, \qquad
                                \widecheck{e_3(J^{(-)})}^{(ext)}:=e_3^{(ext)}(J^{(-)}) - \frac{2a}{|q|^2}J^{(+)}.
    \end{split}
  \end{equation*}
\end{enumerate}

We divide all the linearized geometrical quantities  into two sets, denoted $\Gag, \Gab$, depending on their expected decay:
  \begin{equation}\label{eq:def-Gag-Mext}
    \begin{split}
      \Ga_g^{(ext)} \vcentcolon= \Bigg\{& \trXc^{(ext)},\quad
              \Xh^{(ext)},\quad
              \Zc^{(ext)},\quad
              \trXbc^{(ext)} , \quad
              r\Pc^{(ext)}, \quad
              rB^{(ext)}, \quad
              rA^{(ext)}, \\
            &\PFc^{(ext)},\quad
                      \BF^{(ext)}
              \Bigg\},
    \end{split}
  \end{equation}
  \begin{equation}
    \begin{split}
      \Ga_{b}^{(ext)}
      \vcentcolon={} \Bigg\{&  \Hc^{(ext)}, \quad \Xbh^{(ext)}, \quad \ombc^{(ext)}, \quad \Xib^{(ext)},\quad  r\Bb^{(ext)}, \quad \Ab^{(ext)},\quad \BBF^{(ext)},\\
                 &r^{-1}\widecheck{e_3(r)}^{(ext)},\quad
\widecheck{\DD u}^{(ext)},\quad
\widecheck{\DD(\cos\theta)}^{(ext)},\quad
r^{-1}\widecheck{e_3(u)}^{(ext)},\quad
e_3^{(ext)}(\cos\theta),\\
&\widecheck{\DD(J^{(\pm)})}^{(ext)},\quad
\widecheck{e_3(J^{(\pm)})}^{(ext)}, \\
                 &r\widecheck{\ov{\DD}\c\Jk}^{(ext)}, \quad r\,\DD^{(ext)}\hot\Jk, \quad r\widecheck{\nab_3\Jk}^{(ext)}, \quad
                   r\widecheck{\ov{\DD}\c\Jk_\pm}^{(ext)}, \quad r\,\DD^{(ext)}\hot\Jk_\pm, \quad r\widecheck{\nab_3\Jk_\pm}^{(ext)} \Bigg\}.    \label{eq:def-Gab-Mext}
    \end{split}
  \end{equation}
  
\end{definition}

\paragraph{Renormalized center of mass.}

We define the following renormalized version of the center-of-mass
function on $\Mext$.
 
\begin{definition}\label{def:ren-center-mass}  
The \emph{renormalized center of mass function $ \widetilde{\bm{C}}$} is defined as 
  \begin{equation*} 
    \widetilde{\bm{C}}
    := r[\ov{\DD}\c]_{ren} \big( r^4\widetilde{\bm{B}} \big) + 4Q\overline{q}^2\PFc,
  \end{equation*}
  where
  \begin{equation*}
    \begin{split}   
      \widetilde{\bm{B}}
      &:= B-\frac{3a}{2}\overline{\Pc}\Jk - \frac{a}{4}\overline{\Jk}\cdot A
        - \frac{Q}{q^2}\left( \BF -a\ov{\PFc} \Jk\right),\\
      [\ov{\DD}\c]_{ren}
      &:= \ov{\DD}\c -\frac{a}{2}\ov{\Jk}\c\nab_4 -\frac{a}{2}\ov{\Jk}\c\nab_3.
    \end{split}
  \end{equation*}
\end{definition}

\paragraph{Bootstrap assumptions.}
We impose bootstrap assumptions on $\Mext$ with the same constants
$\ep$, $\dec$ and $N$ as on $\Sigma_*$.
\begin{enumerate}
    \item       We assume that  for any element of the set $\Ga_b^{(ext)}$ and $\Ga_g^{(ext)}$ the following \emph{bootstrap assumptions} hold true on $\Mext$:
    \begin{align}\label{Ref1-smallk}
\|\Ga_b^{(ext)}\|_{\infty,k}
&\lesssim\frac{\ep}{ru^{1+\dec}},
&&0\leq k\leq N,\nonumber\\
\|\Ga_g^{(ext)}\|_{\infty,k}
&\lesssim
\min\left\{
\frac{\ep}{r^2u^{\frac12+\dec}},
\frac{\ep}{ru^{1+\dec}}
\right\},
&&0\leq k\leq N,\nonumber\\
\|\nab_3\Ga_g^{(ext)}\|_{\infty,k-1}
&\lesssim\frac{\ep}{r^2u^{1+\dec}},
&&1\leq k\leq N,
\end{align}
where $\| \cdot \|_{\infty, k}$ denotes   the $L^\infty$ norms on $S(u,r) \subset\Mext$, i.e. 
\[ \| f\|_{\infty} (u,r):=\| f\|_{L^\infty(S(u,r))}, \qquad \|f\|_{\infty,k}(u, r)= \sum_{i=0}^k \|\dk^i f\|_{\infty }(u, r),\] 
where $\dk=\{ r\nab, r\nab_4, \nab_3\}$ are defined with respect to the
outgoing principal geodesic frame of $\Mext$. We also denote $\dkb=(r\nab) $.

We also assume the following additional \emph{bootstrap assumptions} for some $\delta>0$: 
\begin{align}
  \begin{split}\label{Ref1-smallk:B}
    \|A^{(ext)}, B^{(ext)},r^{-1}\BF^{(ext)}\|_{\infty,k}
    &\les \frac{\ep}{r^{3+\de}u^{1/2}}, \qquad 
      0\leq k\leq N, \\
    r\|\nab_3A^{(ext)}\|_{\infty,k-1}
    &\les \frac{\ep}{r^{3+\de}u^{1/2}},\qquad 
      1\leq k\leq N,
  \end{split}
  \\
  \|A^{(ext)},B^{(ext)},r^{-1}\BF^{(ext)}\|_{\infty,k}
    &\les \frac{\ep}{r^{\frac72+\dec}}, \qquad 
      0\leq k\leq N,
      \label{Ref-bA-7/2}\\
  \|\trXc^{(ext)}\|_{\infty,k}
    &\les \frac{\ep}{r^2u^{1+\dec}}, \qquad
      0\leq k\leq N.
      \label{eq:improvedRef1-trXc}
\end{align}

\item The region $\Mext$ is an \emph{asymptotic region}, in the sense
that
\[
1\leq u\leq u_{S_*},
\qquad
r\geq r_0,
\]
where $u_{S_*}=u'_{S_*}$ is the value of $u$ on the terminal sphere
$S_*$ and $r_0$ is sufficiently large.

\end{enumerate}

\begin{remark}\label{rem:bootstrap-ass-nonl}
The additional bootstrap assumption \eqref{Ref-bA-7/2}
is expected to be needed in the analysis of the nonlinear wave system.
We will recover this improved $r$-decay separately below; it is not
needed to improve the remaining bootstrap assumptions.
\end{remark}

\subsubsection{GCM-admissible asymptotic regions}

We summarize the preceding geometric setup in the following definition.

\begin{definition}\label{definition-far-region}
A spacetime region $\Mext\subset\MM$ is called a
\emph{finite GCM-admissible asymptotic region with parameters
$(M,a,Q)$} if the following conditions hold.
\begin{enumerate}
\item Its boundary $\Sigma_*$ is an electrovacuum mass-centered GCM
hypersurface in the sense of
Definition~\ref{def-mass-cent-GCM-h}, satisfying the dominance
condition \eqref{dominanceM3} with smallness parameter $\ep_0$. The
parameters $(M,a,Q)$ are those associated with $S_*$ in
Definition~\ref{def:parameters}.

\item The region $\Mext$ is endowed with the outgoing principal geodesic structure
\[
\bigl(r,(e_4,e_3),\O\bigr)
\]
initialized from the principal geodesic data set
\[
\bigl(\Sigma_*,r',(\O',e'_3,e'_4),f'\bigr),
\qquad
f'=\frac{a}{r'}f_0,
\]
as described above. Its coordinates satisfy
\[
r=r',\qquad
u=u',\qquad
\theta=\theta',\qquad
\varphi=\varphi'
\qquad\text{on }\Sigma_*.
\]
In particular, every outgoing null generator of $e_4$ in $\Mext$
meets $\Sigma_*$.

\item The region lies in the asymptotic range
\[
1\leq u\leq u_{S_*},
\qquad
r\geq r_0,
\]
where $u_{S_*}=u'_{S_*}$ and $r_0$ is sufficiently large.
\end{enumerate}
\end{definition}


\subsection{Equations and analytic tools in the outgoing principal geodesic frame}

In this subsection, we collect the equations used
in the proof. All quantities are computed relative to the outgoing principal geodesic
frame on $\Mext$, and we omit the superscript ${}^{(ext)}$ throughout.

\subsubsection{Renormalized Einstein--Maxwell equations}


  The following lemma provides the
linearized null structure, Maxwell equations and Bianchi identities in $\Mext$. 

\begin{lemma}
  \label{LEMMA:LINEARIZED-NULLSTR}
  The linearized null structure equations in the $e_4$ direction are
  \begin{align}
    \label{eq:nab4:trXc}
    \nab_4\widecheck{\tr X} +\frac{2}{q}\widecheck{\tr X}
    ={}& \Ga_g\c\Ga_g,\\
        \label{eq:nab4:Xh}
    \nab_4\Xh+\Re\big(\frac 2 q\big)\Xh
    ={}& -A+\Ga_g\c\Ga_g,\\
        \label{eq:nab4:Zc}
    \nab_4\Zc
    + \frac{2}{q}\Zc
    ={}&  - \frac{aq}{|q|^2}\ov{\Jk}\c\widehat{X}
         -B - \frac{Q}{q^2}\BF
         +O(r^{-2})\trXc
         +\Ga_g\c\Ga_g,\\
        \label{eq:nab4:Hc}
    \nab_4\Hc
    +\frac{1}{\ov{q}}\Hc
    ={}& -\frac{1}{\ov{q}}\Zc
         -\frac{ar}{|q|^2}\ov{\Jk}\c\Xh
         -B  - \frac{Q}{q^2}\BF
         +O(r^{-2})\trXc
         +\Ga_b\c\Ga_g,\\
    \label{eq:nab4:trXb}
    \begin{split}
    \nab_4\widecheck{\tr\Xb}
    +\frac{1}{q}\trXbc
    ={}& -\DD\c\ov{\Zc}
         +2\ov{\Pc }+O(r^{-1})\big(\trXc, \widecheck{\DD\c\ov{\Jk}}\big)
         +O(r^{-2})\Zc
         \\
       &
         +O(r^{-3})\widecheck{\DD(\cos\th)}
         +\Ga_b\c\Ga_g,  
    \end{split}
    \\
    \label{eq:nab4:Xbh}
    \begin{split}
    \nab_4\Xbh
    +\frac{1}{q} \Xbh
    ={}& -\frac{1}{2}\DD\hot\Zc +O(r^{-1})\big(\Xh, \DD\hot\Jk\big)
         +O(r^{-2})\Zc  +O(r^{-3})\widecheck{\DD(\cos\th)}
         +\Ga_b\c\Ga_g,  
    \end{split}
    \\
        \label{eq:nab4:ombc}
\nab_4\ombc
    ={}&\Re(\Pc) + O(r^{-2})\big(\Re(\PFc), \Zc, \Hc\big)
         +\Ga_b\c\Ga_g
         ,
    \\
    \label{eq:nab4:Xib}
    \begin{split}
    \nab_4\Xib
    +\frac{1}{q}\Xib
    ={}& O(r^{-1})\dkb^{\leq 1}\ombc
         +O(r^{-2})\big(\Zc, \Hc, \trXbc\big)+O(r^{-3})\widecheck{\DD(\cos\th)}
         +\Ga_b\c(\ombc,\Ga_g).
    \end{split}    
  \end{align}
  The linearized Codazzi for $\Xh$ takes the form
  \begin{equation}
    \label{eq:linearized-Codazzi:Xh}
    \frac{1}{2}\ov{\DD}\c\Xh
    = \frac{1}{\ov{q}}\Zc -B+\frac{Q}{q^2}\BF +O(r^{-1})\dkb^{\leq 1}\trXc+O(r^{-2})\big(\Xh, \Hc, \widecheck{\DD(\cos\th)}\big)
    +\Ga_b\c\Ga_g.
  \end{equation}

  The linearized Maxwell equations in the $e_4$ direction are
  \begin{align}
    \label{eq:linearized-eqns:nab4-BBF}
    \nabla_4\BBF
    + \DD \overline{\PFc}
    ={}& - \frac{1}{q} \BBF 
        +O(r^{-2})\big(\PFc, \Zc\big)
         +O(r^{-3})\widecheck{\DD(\cos\th)}+ \Gamma_g \cdot\Gamma_b,\\
    \label{eq:linearized-eqns:nab4-PFc}
    \nabla_4\PFc
    -\frac{1}{2}\overline{\DD}\cdot\BF
    ={}&   - \frac{2}{\overline{q}}\PFc
         +O(r^{-2})\trXc
         + \trXc\cdot\Gamma_g
         .
  \end{align}
  The linearized Bianchi equations  in the $e_4$ direction  are
  \begin{align}
    \label{eq:M4:linearized-eqns:nab4-B}
    \begin{split}
    \nab_4B
    +\frac{4}{\ov{q}} B
    ={}&  \frac{1}{2}\ov{\DD}\c A
         +\frac{aq}{2|q|^2}\ov{\Jk}\c A
         + \frac{Q}{q^2}\nab_4\BF
         +\Ga_g\c(A, B, r^{-1}\BF),  
    \end{split}
    \\
    \label{eq:M4:linearized-eqns:nab4-P}
    \begin{split}
    \nab_4\Pc
    -\frac{1}{2}\DD\c \ov{B}
    ={}& -\frac{3}{q} \Pc
          -\frac{4}{q}\Re\left(\frac{Q}{q^2}\PFc\right)
         -\frac{a\ov{q}}{2|q|^2}\Jk\c\ov{B}+\frac{1}{2} \frac{Q}{\ov{q}^2}\DD \c \ov{\BF} \\
         &+ \frac{Q}{2\ov{q}^2} \frac{a}{q}\Jk \c \ov{\BF} +  \frac{Q}{q^2} \frac{a}{q}\ov{\Jk}  \c  \BF
         +O(r^{-3})\trXc
         +r^{-1}\Ga_g\c\Ga_g
         + \Ga_b\c A,  
    \end{split}
    \\
    \label{eq:M4:linearized-eqns:nab4-Bb}
    \begin{split}
  \nab_4\Bb+\frac{2}{q}\Bb
  ={}& -    \DD\Pc
       +O(r^{-2})\Pc
       + O(r^{-3})\dkb^{\leq 1}\PFc
       +O(r^{-3})(\BF, \BBF, \Zc)\\
       &
       +O(r^{-4})\widecheck{\DD(\cos\th)}+r^{-1}\Ga_b\c\Ga_g,
    \end{split}    
    \\
    \label{eq:M4:linearized-eqns:nab4-Ab}
      \nab_4\Ab+\frac{1}{\ov{q}}\Ab
  ={}& O(r^{-1})\dkb^{\leq 1}\Bb
       +O(r^{-3})\big(\Xbh, \dk^{\le 1}\BBF\big)
       +\dk^{\le 1}\left( \Ga_g\c\Ga_b \right).
  \end{align}

  Also, in the $e_3$ direction:
  \begin{align}
  \label{eq:nab-3-trXbc}
        \nab_3\trXbc =& O(r^{-1})\big(\dkb^{\leq 1}\Xib,\trXbc,\ombc\big)+O(r^{-2})\big(\widecheck{e_3(r)},e_3(\cos\th)\big) +\Ga_b\c\Ga_b, 
\\
    \label{eq:bianchi:nab-3-A}
    \begin{split}
    \nab_3A
         +(\frac{1}{2}\tr\Xb-4\omb)A ={}&\frac{1}{2}\DD\hot B
    +\frac{1}{2}(Z+4H)\hot B-3\ov{P}\Xh
         \\
         &+ 2\ov{\PF}\big( \frac{1}{4} \DDc \hot \BF-\PF\Xh  \big) + \dk^{\le 1} \Gamma_g\cdot\BF ,
    \end{split}
    \\
    \label{eq:maxwell:nab-3-BF}    
    \begin{split}
    \nab_3\BF
    - \DD\PFc
    ={}& \frac{1}{r}\BF+O(r^{-2})\big(\BF, \PFc, \Hc\big)  +O(r^{-3})\widecheck{\DD(\cos\th)}
         + \Ga_b\c\Ga_g,  
    \end{split}
    \\
    \label{eq:bianchi:nab-3-B}
    \begin{split}
      \nab_3B -\DD\ov{\Pc}
      ={}& \frac{2}{r}B+O(r^{-2})\big( B, \Pc\big)+O(r^{-3})\big(\dkb^{\leq 1} \PFc, \BF, \BBF, \Hc\big)\\
         & +O(r^{-4})\widecheck{\DD(\cos\th)}+r^{-1}\Ga_b\c\Ga_g,
    \end{split}
  \end{align}
\end{lemma}

\begin{proof}
 See Section \ref{appendix: Proof of
    Lemma-ref{LEMMA:LINEARIZED-NULLSTR}}.
\end{proof}


\subsubsection{Auxiliary transport equations}


\begin{lemma}[Auxiliary transport equations]
\label{lem:auxiliary-transport-equations}\label{LEMMA:OTHERLINEARIZEDQUANT}  \label{Lemma:linearizedJk}\label{lemma:linearizationforJ+-}
The following transport equations hold in the outgoing principal geodesic frame.

\begin{enumerate}
\item The renormalized derivatives of the coordinates satisfy
\begin{align}
e_4\bigl(\widecheck{e_3(r)}\bigr)
&=-2\ombc,
\label{eq:nab4-e3r}\\
\nab_4\widecheck{\DD u}
+\frac1q\widecheck{\DD u}
&=
O(r^{-1})(\trXc,\Xh)
+\Ga_b\c\Ga_g,
\label{eq:nab4-Du}\\
e_4\bigl(\widecheck{e_3(u)}\bigr)
&=
O(r^{-1})(\Hc,\Zc)
+O(r^{-2})\widecheck{\DD u}
+\Ga_b\c\Ga_b,
\label{eq:nab4-e3u}\\
\nab_4\widecheck{\DD\cos\theta}
+\frac1q\widecheck{\DD\cos\theta}
&=
\frac{i}{2}\overline{\Jk}\c\Xh
+O(r^{-1})\trXc
+\Ga_b\c\Ga_g,
\label{eq:nab4-Dcostheta}\\
e_4\bigl(e_3(\cos\theta)\bigr)
&=
O(r^{-1})(\Hc,\Zc)
+O(r^{-2})\widecheck{\DD\cos\theta}
+\Ga_b\c\Ga_b.
\label{eq:nab4-e3costheta}
\end{align}

\item Let
\[
\mathcal J\in\{\Jk,\Jk_+,\Jk_-\}.
\]
Then
\begin{align}
\nab_4(\DD\hot\mathcal J)
+\frac2q\DD\hot\mathcal J
&=\mathcal E_{\mathcal J}^{(1)},
\label{eq:nab4-Dhat-J}\\
\nab_4\bigl(\widecheck{\overline{\DD}\c\mathcal J}\bigr)
+\Re\left(\frac2q\right)
 \widecheck{\overline{\DD}\c\mathcal J}
&=\mathcal E_{\mathcal J}^{(1)},
\label{eq:nab4-Ddiv-J}\\
\nab_4\bigl(\widecheck{\nab_3\mathcal J}\bigr)
+\frac1q\widecheck{\nab_3\mathcal J}
&=\mathcal E_{\mathcal J}^{(2)},
\label{eq:nab4-nab3-J}
\end{align}
where
\[
\begin{aligned}
\mathcal E_{\mathcal J}^{(1)}
={}&
O(r^{-1})B
+O(r^{-3})\BF
+O(r^{-2})(\trXc,\Xh,\Zc)
+O(r^{-3})\widecheck{\DD\cos\theta}
+r^{-1}\Ga_b\c\Ga_g,\\
\mathcal E_{\mathcal J}^{(2)}
={}&
O(r^{-3})
 \bigl(\widecheck{e_3(r)},e_3(\cos\theta)\bigr)
+O(r^{-2})
 \bigl(\ombc,\Hc,\Zc,\widecheck{\nab\mathfrak J}\bigr)
+O(r^{-1})\Pc
+r^{-1}\Ga_b\c\Ga_b.
\end{aligned}
\]

\item The renormalized derivatives of the functions \(J^{(\pm)}\)
satisfy
\begin{align}
\nab_4\bigl(\widecheck{\DD J^{(\pm)}}\bigr)
+\frac1q\widecheck{\DD J^{(\pm)}}
&=
O(r^{-1})(\trXc,\Xh)
+\Ga_b\c\Ga_g,
\label{eq:nab4-D-Jpm}\\
\nab_4\bigl(\widecheck{\nab_3J^{(\pm)}}\bigr)
&=
O(r^{-2})\widecheck{\DD J^{(\pm)}}
+O(r^{-1})(\Zc,\Hc)
+\Ga_b\c\Ga_b.
\label{eq:nab4-nab3-Jpm}
\end{align}
\end{enumerate}
\end{lemma}

\begin{proof}
The coordinate equations follow from Lemma 6.16 of
\cite{klainermanKerrStabilitySmall2023}, the equations for
$\Jk,\Jk_\pm$ from Lemma 6.17 of \cite{klainermanKerrStabilitySmall2023}, and those for $J^{(\pm)}$ from
Lemma 6.18 of \cite{klainermanKerrStabilitySmall2023}.
\end{proof}


\subsubsection{The vector field $\mathbf T$ and commutation identities}
\label{subsection:commutationlemmas revisited}


We define in  $\Mext$, the vectorfield $\T$ by, 
\begin{eqnarray}
\label{definition:T-Mext}
\T &:=& \frac{1}{2}\left(e_3+\frac{\Delta}{|q|^2}e_4 -2a\Re(\Jk)^be_b\right).
\end{eqnarray}

 \begin{lemma}
   \label{Lemma:commLieb_Tnab-simb}
   The following holds true:
   \begin{enumerate}
   \item We have
     \begin{equation}
       \label{eq:commLieb_Te_4}
       \Lieb_\T e_4 \in  \Ga_b.
     \end{equation}

   \item For any horizontal $k$-tensor $U$, we have
     \begin{equation}
       \label{eq:commLieb_Tnab}
       \nab_4 (\Lieb_\T U_{A})-\Lieb_\T(\nab_4 U_{A})= r^{-1}\Ga_b\c\dkb U+r^{-1}\dk\Ga_b\c U.
     \end{equation}

   \item For any horizontal $k$-tensor $U$, we have
     \begin{equation}
       \label{eq:commLieb_Tnab2}
       \nab(\Lieb_\T U_{A})-\Lieb_\T(\nab U_{A})= r^{-1} \dkb  \Ga_b \c U.
     \end{equation}
   \end{enumerate}
 \end{lemma}
 \begin{proof} See Lemma 6.23 in \cite{klainermanKerrStabilitySmall2023}.
\end{proof}




\begin{lemma}
  \label{lemma:Leib_T-nab_3U}\label{cor:decompositionofnab3inLiebTnab4andlot}
If $U$ is a horizontal $k$-tensor, we have
\[
\nab_3U
=
2\Lieb_{\T}U
-\frac{\Delta}{|q|^2}\nab_4U
+O(r^{-1})\nab U
+O(r^{-3})U
+\Ga_b\cdot U,
\]
and consequently
\begin{eqnarray}\label{eq:Leib_T-nab_3U:immediateconsequences}
\begin{aligned}
\Lieb_\T U &=  \frac{1}{2}\nab_3 U+O(r^{-1})\dk^{\leq 1}U+\Ga_b\c U,\\
\Lieb^2_\T U&=  \frac{1}{4}\nab_3^2U +O(r^{-1})\dk^{\leq 1}\nab_3U+O(r^{-2})\dk^{\leq 2}U+\dk^{\leq 1}(\Ga_b\c U).
\end{aligned}
\end{eqnarray}
\end{lemma}
\begin{proof} See Lemma 6.24 and Corollary 6.25 in \cite{klainermanKerrStabilitySmall2023}.
\end{proof}

Finally, we collect the following commutators identities. 
\begin{lemma}[Weighted commutation identities]
\label{lem:weighted-angular-commutators}
For a complex scalar $F$,
\[
[\nab_4,q\DD]F
=\Ga_g\cdot\dkb F.
\]
For an anti-self-dual horizontal $k$-tensor $U$,
\[
[\nab_4,q\DD]U
=O(r^{-2})U+\Ga_g\cdot\dkb^{\leq1}U.
\]
If $U$ is an anti-self-dual horizontal $k$-tensor with $k=1,2$, then
\[
[\nab_4,\bar q\,\bar\DD\cdot]U
=-\frac{ka}{\bar q}\bar\Jk\cdot U
+\Ga_g\cdot\dkb^{\leq1}U.
\]
\end{lemma}


\subsubsection{The associated integrable frame and elliptic estimates}


Denote  $(e_1', e_2')$ the orthonormal basis of $\O$ adapted to the spheres $S(u,r) \subset \Mext$. 
We will repeatedly make use of the following lemma, which allows
us to transform between the prime and un-prime frames at the cost of
only $\Lieb_{\T}$ derivatives. 

\begin{lemma}\label{lem:frame-derivative-comparison}\label{cor:formuallikningnabprimeandnabintransfoformula:bis}
For every horizontal tensor $U$,
\[
\nab' U
=
\bigl(1+O(r^{-2})\bigr)\nab U
+O(r^{-1})\Lieb_{\T}U
+O(r^{-3})U
+r^{-1}\Ga_b\cdot\dk^{\leq1}U.
\]
Equivalently,
\[
\DD' U
=
\DD U
+O(r^{-1})\Lieb_{\T}U
+O(r^{-3})\dkb^{\leq1}U
+r^{-1}\Ga_b\cdot\dk^{\leq1}U.
\]
\end{lemma}
\begin{proof} See Corollary 6.30 in \cite{klainermanKerrStabilitySmall2023}.
\end{proof}

We will use the integrable frame associated to the principal geodesic structure to perform elliptic estimates on $\Mext$. Here we recall the following Hodge elliptic estimates on the spheres $S(u,r)$.

\begin{lemma}
  \label{Lemma:Hodge-estimateDDs_2} 
  For any sphere $S=S(u, r) \subset\MMext$ we have:
  \begin{enumerate}
    \item  If $U$ is a complex scalar function,
  \begin{equation}  \label{eq:2D-hodge-Mext:scalar}
    \norm*{(\dkb')^{\le k+1}U}_{L^2(S)}
    \lesssim r\norm*{(\dkb')^{\le k} \DD'U}_{L^2(S)}
    + r \Big|U_{\ell=0}\Big|.
  \end{equation}
    
  \item If $U$ is an anti-self-dual  1-form
    \begin{equation}
      \label{eq:Hodge-estimateDDs_2:1-form:ell=1}
      \|(\dkb' )^{\le k+1}  U \|_{L^2 (S)} \lesssim r  \|(\dkb')^{\le k} ( \DD' \hot U)\|_{L^2 (S)}+ r^2  \Big| \big(\ov{ \DD'} \c  U\big)_{\ell=1}  \Big|.
    \end{equation}

  \item If $U$ is an anti-self-dual  1-form, for $k \geq 1$
    \begin{equation}
      \label{eq:Hodge-estimateDDs_2:1-form}
      \|(\dkb' )^{\le k+1}  U \|_{L^2 (S)} \lesssim r^2  \|(\dkb')^{\le k-1}\DD'(\ov{\DD'}\c U)\|_{L^2 (S)}.
    \end{equation}

  \item If $U$ is an anti-self-dual  symmetric traceless 2-tensor
    \begin{equation}
      \label{eq:Hodge-estimateDDs_2:2-tensor}
      \|(\dkb' )^{\le k+1}  U \|_{L^2 (S)} \lesssim r\|(\dkb')^{\le k}(\ov{\DD'}\c U)\|_{L^2 (S)}.
    \end{equation}
  \end{enumerate}
\end{lemma}

\begin{proof} See Corollary 6.39 in \cite{klainermanKerrStabilitySmall2023}.
\end{proof}


\subsection{Transport and integration lemmas}


In this section, we recall some transport lemmas that we will use
repeatedly. The transport lemmas are proven in Section 6.4.1 of
\cite{klainermanKerrStabilitySmall2023}, but we review the statements
here.

For fixed $u$, we denote by
\[
r_*(u)\vcentcolon=c_*-u
\]
the value of $r$ at which the outgoing null hypersurface
$\{u=\mathrm{const}\}$ meets $\Sigma_*$. This should not be confused
with the value $r_{S_*}$ of $r$ on the terminal sphere $S_*$.

\begin{lemma}[Transport estimate]\label{Lemma:TransportMext}
Let $U$ and $F$ be anti-self-dual horizontal $m$-tensors, including
the case $m=0$, and let $c\in\mathbb R$. Suppose that either
\begin{equation}
  \label{eq:maintransportMext}
  \nab_4U+\frac cqU=F, 
\end{equation}
or
\begin{equation}
  \label{eq:maintransportMext2}
  \nab_4U+\Re\left(\frac cq\right)U=F.
\end{equation}
Then, for every $k\geq0$, fixed $1\leq u\leq u_{S_*}$, and
$r_0\leq r\leq r_*(u)$,
\[
r^c\|U\|_{\infty,k}(u,r)
\lesssim
r_*(u)^c\|U\|_{\infty,k}\bigl(u,r_*(u)\bigr)
+\int_r^{r_*(u)}
\lambda^c\|F\|_{\infty,k}(u,\lambda)\,d\lambda.
\]
\end{lemma}

\begin{proof}
See Lemma 6.4.1 and Proposition 6.4.2 of
\cite{klainermanKerrStabilitySmall2023}.
\end{proof}

\begin{lemma}\label{cor:e4derivativeofintegralonS}
Let $h$ be a scalar function on $\Mext$. Then
\[
e_4\left(\int_{S(u,r)}h\right)
=
\int_{S(u,r)}\frac{e_4(\Si^Kh)}{\Si^K}
+\mathcal R[h],
\]
where
\[
|\mathcal R[h]|
\lesssim
\frac{\ep}{u^{1+\dec}}
\|h\|_{\infty}.
\]
\end{lemma}
\begin{proof}
The identity follows from Corollary 6.32 of
\cite{klainermanKerrStabilitySmall2023}; i.e.
\[
e_4\left(\int_{S(u,r)}h\right)
=
\int_{S(u,r)}
\left[
\frac{e_4(\Si^Kh)}{\Si^K}
+r^2\bigl(\trXc+\Ga_b\c\Ga_b\bigr) h
\right].
\]
The estimate then follows from
\eqref{Ref1-smallk} and \eqref{eq:improvedRef1-trXc}.
\end{proof}

\begin{lemma}[Backward Gronwall inequality]
\label{lemma:gronwall}
Let $0<r_0<R$, let $C>0$, and let
$f,A:[r_0,R]\to[0,\infty)$ be measurable. Assume that, for every
$r\in[r_0,R]$,
\[
f(r)\leq A(r)+C\int_r^R s^{-3}f(s)\,ds.
\]
Then
\[
f(r)
\leq
A(r)
+Ce^{\frac{C}{2r^2}}
\int_r^R s^{-3}A(s)\,ds.
\]
\end{lemma}

\begin{proof}
Set $F(r):=\int_r^R s^{-3}f(s)\,ds$.
Then $F(R)=0$ and, for almost every $r\in[r_0,R]$,
\[
F'(r)=-r^{-3}f(r)
\geq-r^{-3}A(r)-Cr^{-3}F(r).
\]
Therefore,
\[
F'(r)+Cr^{-3}F(r)\geq-r^{-3}A(r).
\]
Multiplying by an integrating factor and integrating backward from
$R$ to $r$ yields
\[
F(r)
\leq
\int_r^R
s^{-3}
\exp\left(
C\int_r^s\lambda^{-3}\,d\lambda
\right)
A(s)\,ds.
\]
Since
\[
\int_r^s\lambda^{-3}\,d\lambda
=\frac{1}{2r^2}-\frac{1}{2s^2}
\leq\frac{1}{2r^2},
\]
we obtain
\[
F(r)
\leq
e^{\frac{C}{2r^2}}
\int_r^R s^{-3}A(s)\,ds.
\]
Substituting this estimate into the original bound, we obtain the stated estimate.
\end{proof}



\subsection{Norms for the seed data}

The estimates in $\Mext$ will be expressed in terms of gauge-invariant
seed quantities on the final hypersurface $\Sigma_*$ and in the rest of $\Mext$. We
separate these seed quantities from the bootstrap norms of the full
geometry.

\subsubsection{Norms on $\Sigma_*$}

Define the following gauge invariant quantities, constituting the seed data on $\Sigma_*$:
\begin{align*}
  \mathfrak{f}^{\Sigma_*}&\vcentcolon=- \nab^{\Sigma_*} \hot \bF^{\Sigma_*} +\rhoF^{\Sigma_*} \chih^{\Sigma_*}, 
  \\
  \mathfrak{b}^{\Sigma_*}&\vcentcolon=2\rhoF^{\Sigma_*}  \b^{\Sigma_*}-3\rho^{\Sigma_*}\bF^{\Sigma_*}, \qquad \underline{\mathfrak{b}}^{\Sigma_*}\vcentcolon=2\rhoF^{\Sigma_*}\bb^{\Sigma_*}-3\rho^{\Sigma_*}\bbF^{\Sigma_*} .
\end{align*}
Moreover, the following schematic expressions are also allowed in the seed data norms:
\begin{align*}
  \pf^{\Sigma_*}
  ={}& -2r^3{\dds}^{\Sigma_*}_1(\rho^{\Sigma_*}, \dual\rho^{\Sigma_*})
       +3r^2{\dds_1}^{\Sigma_*}(\rhoF^{\Sigma_*},\dual \rhoF^{\Sigma_*}) + O(r^{-2})
         + \dk^{\leq 1}\Ga_b       
         + r^2\dk^{\le 1}(\Gamma_b\cdot\Gamma_g),  \\
  \qf^{\Sigma_*} ={}&  r^3{\dds}^{\Sigma_*}_2{\dds}^{\Sigma_*}_1(\rhoF^{\Sigma_*}, -\rhodF^{\Sigma_*})
                + O(r^{-2})
         + \dk^{\leq 2}\Ga_b       
         + r^2\dk^{\le 2}(\Gamma_b\cdot\Gamma_g).
\end{align*}

We first define the norms of the seed data along the final hypersurface $\Sigma_*$ as $\mathcal F_*^k$ and $\mathcal G_*^k$.
Recall that $r_*(u)=c_*-u$ denotes the $r$-value of $\Sigma_*$ at fixed
$u$.

\begin{definition}
  We define the following norms on $\Sigma_*$:
  \begin{align*}
    \mathcal{F}_*^k
    \vcentcolon={}&\int_{\Sigma_* } \Big( u^{2+2\dec}    |\dk^{\leq k}_*\aa^{\Sigma_*}|^2+r^6u^{2+2\dec}    |\dk^{ \leq k+1}_*\underline{\mathfrak{b}}^{\Sigma_*}|^2+ u^{2+2\dec}|\dk_*^{\leq k-1}\nab_3\qf^{\Sigma_*}|^2+|\dk_*^{\leq k}\qf^{\Sigma_*}|^2 \Big) d\mu_{\Sigma_*}, \\
    \mathscr{E}_*^k\vcentcolon={}&\sqrt{\mathcal{F}^k_*+\ep_0^2},
    \end{align*}
    and
    \begin{align*}
    \mathcal{G}_*^k(u)
    \vcentcolon={}& \bigg[r\|\a^{\Sigma_*}\|^*_{\infty,k}+r\|\mathfrak{f}^{\Sigma_*}\|^*_{\infty,k}+ r^3\|\mathfrak{b}^{\Sigma_*}\|^*_{\infty,k+1}+ r^{-1}\|\qk^{\Sigma_*}\|^*_{\infty, k}+r^{-1}\|\pf^{\Sigma_*}\|^*_{\infty, \max\{k,3\}}\bigg](u,r_*(u)).
  \end{align*}
\end{definition}

According to the bootstrap assumptions \eqref{decayGagGabM3} and the dominance condition \eqref{dominanceM3} on $\Sigma_*$ we have for every $\tilde{k}$
\begin{align}\label{eq:relation-Gk-EEk}
    \mathcal{G}_*^k(u)\les \frac{\ep}{r_*(u)^2u^{\frac1 2 +\dec}} \les \frac{\ep_0}{r_*(u)u^{\frac 3 2 +2\dec}} \les \frac{\mathscr{E}^{\tilde{k}}_*}{r_*(u)u^{1+\dec}}.
\end{align}

\begin{remark}\label{rem:decay-gauge-invariant}

 In the context of the nonlinear stability of charged black holes, we expect to obtain control of the seed data quantities through the analysis of the hyperbolic system of PDEs they satisfy, and in particular obtain for $\de_{extra}>\dec$,
\begin{align}\label{eq:bounds-EE-0-gauge-inv}
\mathcal{F}^k_*\les \ep_0^2, \qquad \mathscr{E}_*^k \les \ep_0, \qquad 
    \mathcal{G}^k_*(u)\les\frac{\ep_0}{r_*(u)^2u^{\frac 1 2 +\de_{extra}}}.
\end{align} 

\end{remark}

\subsubsection{Norms on $\Mext$}

Define the following gauge invariant quantities, constituting the seed data on $\Mext$:
  \begin{align}
 \mathfrak{F}^{(ext)}&\vcentcolon=  -\frac{1}{2} \DDc^{(ext)} \hot \BF^{(ext)}-\frac 3 2 H^{(ext)} \hot \BF^{(ext)} +\PF^{(ext)}\Xh^{(ext)}, \nonumber
 \\
       \mathfrak{B}^{(ext)}&\vcentcolon= 2\PF^{(ext)} B^{(ext)} - 3\ov{P}^{(ext)} \BF^{(ext)}, \label{eq:definition-mathfrak-B}
       \\
\mathfrak{X}^{(ext)}&\vcentcolon=\nab_4^{(ext)}\BF^{(ext)}+\frac 3 2 \ov{\tr X}^{(ext)} \BBF^{(ext)}. \nonumber
\end{align}
In particular,
\begin{align}   \label{eq:M4:remarkable-transport}
\mathfrak{X}^{(ext)}&\vcentcolon=\nab_4\BF^{(ext)}+\frac{3}{\ov{q}} \BF^{(ext)}+\Gag^{(ext)} \c \BF^{(ext)}.
\end{align}

We define the norms of the seed data on $\Mext$ as $\MextGaugeInvAss^k$ and $\IntGaugeInvAss{p}{k}$.

\begin{definition}
    We define the following norms on $\Mext$:
    \begin{equation}
   \label{eq:M4:gauge-invariant-control}
  \begin{split}
    \MextGaugeInvAss^k(u,r)
    \vcentcolon={}&r\|A^{(ext)}\|_{\infty,k} + r^2\norm*{\nabla_3A^{(ext)}}_{\infty, k-1} + r^3\norm*{\nabla_3^2A^{(ext)}}_{\infty, k-2}\\
    &+r\|\mathfrak{F}^{(ext)}\|_{\infty,k}
 + r^3\|\mathfrak{B}^{(ext)}\|_{\infty,k+1}+ r^4\|\nab_3\mathfrak{B}^{(ext)}\|_{\infty,k}\\
 &+ r \|\mathfrak{X}^{(ext)}\|_{\infty, k} + r^2\norm*{\nabla_3\mathfrak{X}^{(ext)}}_{\infty, k-1}+ r^3\norm*{\nabla_3^2\mathfrak{X}^{(ext)}}_{\infty, k-2}     
                    ,\\
    \IntGaugeInvAss{p}{k}(u,r)
    \vcentcolon={}& \int_r^{r_*(u)}\lambda^p\MextGaugeInvAss^k(u,\lambda) d\lambda.
  \end{split}
\end{equation}
\end{definition}
Since $\MextGaugeInvAss^k\geq0$, the function
$r\mapsto\mathcal G_p^k(u,r)$ is nonincreasing. Consequently,
\begin{align}\label{eq:bound-lambda-2-G-p}
\int_r^{r_*(u)}
\lambda^{-2}\mathcal G_p^k(u,\lambda)\,d\lambda
\leq
\mathcal G_p^k(u,r)
\int_r^{r_*(u)}\lambda^{-2}\,d\lambda \lesssim r^{-1}\mathcal G_p^k(u,r).
\end{align}
Moreover, for $a>-1$, Tonelli's theorem gives
\begin{align}\label{eq:bounds-integrals-GG}
\int_r^{r_*(u)}
\lambda^a\mathcal G_p^k(u,\lambda)\,d\lambda
\lesssim_a
\mathcal G_{a+p+1}^k(u,r),
\end{align}
provided that the norm on the right-hand side is defined.

For $p\leq q$, the definition of the integrated gauge-invariant norms
and the nonnegativity of $\MextGaugeInvAss^k$ imply
\begin{align}
\mathcal G_p^k(u,r)
&=
\int_r^{r_*(u)}
\lambda^p\MextGaugeInvAss^k(u,\lambda)\,d\lambda\le
r^{p-q}
\int_r^{r_*(u)}
\lambda^q\MextGaugeInvAss^j(u,\lambda)\,d\lambda
=
r^{p-q}\mathcal G_q^j(u,r).
\label{eq:comparison-Gp-Gq}
\end{align}


\begin{remark}

 In the context of the nonlinear stability of charged black holes, we expect to obtain control of the seed data quantities through the analysis of the hyperbolic system of PDEs they satisfy, and in particular obtain for $\de_{extra}>\dec$,
    \begin{align}\label{eq:bound-G-k-ext}
\MextGaugeInvAss^k(u, r) \les \min \{ \frac{\ep_0}{r^{2+\dee-\dec} u^{\frac12 +\dec}},  \frac{\ep_0}{r^{1+\dee-\dec} u^{1 +\dec}}\}.
    \end{align}
\end{remark}

In the following we also denote
\begin{equation*}
  \begin{split}
    \mathscr{E}_0^k := \sup_{\Mext}\sum_{i+j\le k}\sum_{\phi_m\in \Gamma_g^{(ext)}, \psi_{\ell}\in \Gamma_b^{(ext)}}
    &\left(\abs*{r^2u^{\frac{1}{2}+\dec}\dk^{i}\phi_1}
      + \abs*{ru^{1+\dec}\dk^{i}\phi_2}
      + \abs*{ru^{1+\dec}\dk^i\psi_1}\right)\\
    &\times  \left(\abs*{r^2u^{\frac{1}{2}+\dec}\dk^j\phi_3}
      + \abs*{ru^{1+\dec}\dk^j\phi_4}
      +\abs*{ru^{1+\dec}\dk^j\psi_2 }\right).
  \end{split}  
\end{equation*}
By the bootstrap assumptions \eqref{Ref1-smallk} on $\Mext$ we have
\begin{align*}
    \mathscr{E}_0^k \les \ep^2 < \ep_0.
\end{align*}

\subsection{Statement of the main theorem}

We are now ready to state the precise version of the main theorem. 

\begin{theorem}\label{final-theorem}
Let $\Mext\subset\MM$ be a finite GCM-admissible asymptotic region
with parameters $(M,a,Q)$ in the sense of
Definition~\ref{definition-far-region}, solving the Einstein–Maxwell equations \eqref{eq:EM}. Assume further that
\begin{enumerate}
    \item on $\Sigma_*$, the bootstrap assumptions \eqref{decayGagGabM3} hold for $k \leq N$,  and $\mathcal{F}^k_*  \;\les\; \ep^2$ for $k\le  N$,
    \item On $\Mext$, the bootstrap assumptions
\eqref{Ref1-smallk}--\eqref{eq:improvedRef1-trXc} hold for
$k\leq N$.
\end{enumerate}
Then, for every $3\leq k\leq N-21$, the following estimates hold on
$\Mext$:
\begin{align*}
\|\Ga_b^{(ext)}\|_{\infty,k}
\lesssim{}&
\MextGaugeInvAss^{k+5}+
r^{-1}\mathcal G_0^{k+11}
+\frac{\mathscr E_*^N+\mathscr E_0^{k+10}}
       {ru^{1+\dec}},
\\
\|\Ga_g^{(ext)}\|_{\infty,k}
\lesssim{}&
\min\Bigg\{
\MextGaugeInvAss^{k+6}
+r^{-1}\mathcal G_0^{k+9}
+\frac{\mathscr E_*^N+\mathscr E_0^{k+8}}
       {ru^{1+\dec}},
\\
&\hspace{1.7cm}
\frac{r_*(u)\mathcal G_*^{k}}{r}
+\frac{r_*(u)^2\mathcal G_*^{k+2}}{r^2}
+\MextGaugeInvAss^{k+4}+
r^{-2}\mathcal G_1^{k+8}
+\frac{\mathscr E_*^N+\mathscr E_0^{k+8}}
       {r^2u^{\frac12+\dec}}
\Bigg\}.
\end{align*}
Moreover, for every $3\leq k\leq N-21$,
\[
\|\nab_3\Ga_g^{(ext)}\|_{\infty,k-1}
\lesssim
r^{-1}\MextGaugeInvAss^{k+6}
+r^{-2}\mathcal G_0^{k+11}
+\frac{\mathscr E_*^N+\mathscr E_0^{k+10}}
       {r^2u^{1+\dec}}.
\]
Finally, for $3\leq k\leq N-21$,
\begin{align*}
  \|B,r^{-1}\BF\|_{\infty,k}
&\lesssim
r\|\nab_3A\|_{\infty,k+1}
+\|A\|_{\infty,k+1}+
r^2\|\mathfrak B\|_{\infty,k+2} \\
&+\frac{r_*^2\mathcal G_*^{k+1}}{r^4}
+r^{-2}\MextGaugeInvAss^{k+4}
+r^{-4}\mathcal G_1^{k+8}
+\frac{\mathscr E_*^N+\mathscr E_0^{k+7}}
{r^{\frac 7 2 +\de}u^{\frac 1 2+\dec}},  
\end{align*}
and
\[
\|\trXc^{(ext)}\|_{\infty,k}
\lesssim
\frac{\mathscr E_*^N+\mathscr E_0^k}
     {r^2u^{1+\dec}}.
\]

The corresponding estimates for $0\leq k\leq2$ follow from the case
$k=3$ by monotonicity of the norms in the regularity index.
\end{theorem}

If bounds for the gauge invariant norms are proved independently, then \zcref{final-theorem} implies that the bootstrap assumptions can be improved, by replacing $\varepsilon$ by $\varepsilon_0$.

\begin{corollary}\label{main-corollary}
Assume, in addition, that the bounds
\eqref{eq:bounds-EE-0-gauge-inv} and
\eqref{eq:bound-G-k-ext} hold, and fix
\[
0<\delta<\min\{\dec,\dee-\dec\}.
\]
For every $0\leq k\leq N-21$,
\[
\|\Ga_b^{(ext)}\|_{\infty,k}
\lesssim\frac{\ep_0}{ru^{1+\dec}},
\qquad
\|\Ga_g^{(ext)}\|_{\infty,k}
\lesssim
\min\left\{
\frac{\ep_0}{ru^{1+\dec}},
\frac{\ep_0}{r^2u^{\frac12+\dec}}
\right\},
\]
and, for every $1\leq k\leq N-21$,
\[
\|\nab_3\Ga_g^{(ext)}\|_{\infty,k-1}
\lesssim\frac{\ep_0}{r^2u^{1+\dec}}.
\]
Moreover,
\[
\|B,r^{-1}\BF\|_{\infty,k}
\lesssim
\frac{\ep_0}{r^{3+\delta}u^{\frac12+\dec}},
\qquad
\|\trXc^{(ext)}\|_{\infty,k}
\lesssim
\frac{\ep_0}{r^2u^{1+\dec}},
\]
therefore improving the bootstrap assumptions \eqref{Ref1-smallk}, \eqref{Ref1-smallk:B} and \eqref{eq:improvedRef1-trXc} for $k \leq N-21$.

If in addition 
\begin{align}
    r\|\nab_3A\|_{\infty,k+1}
+\|A\|_{\infty,k+1}+
r^2\|\mathfrak B\|_{\infty,k+2} \leq \frac{\ep_0}{r^{\frac 7 2 +\de}},
\end{align}
then 
\[
\|B,r^{-1}\BF\|_{\infty,k}
\lesssim
\frac{\ep_0}{r^{\frac 72 +\delta}},
\]
therefore improving the bootstrap assumption \eqref{Ref-bA-7/2} for $k \leq N-21$.
\end{corollary}
\begin{proof}
Observe that if  bounds in \eqref{eq:bound-G-k-ext} hold true, then for $p \leq 0$,
\begin{align*}
\mathcal G_p^k(u,r)
&=
\int_r^{r_*(u)}
\lambda^p\MextGaugeInvAss^k(u,\lambda)\,d\lambda\\
&\lesssim
\int_r^\infty
\min\left\{
\frac{\ep_0}
{\lambda^{2-p+\dee-\dec}u^{\frac12+\dec}},
\frac{\ep_0}
{\lambda^{1-p+\dee-\dec}u^{1+\dec}}
\right\}d\lambda \\
     &\les \min \{ \frac{\ep_0}{r^{1-p+\dee-\dec} u^{\frac12 +\dec}},  \frac{\ep_0}{r^{-p+\dee-\dec} u^{1 +\dec}}\}  .
    \end{align*}
   For $p=1$
    \begin{align*}
     \IntGaugeInvAss{1}{k}(u,r)   & \les \int_r^{\infty}\min \{ \frac{\ep_0}{\lambda^{1+\dee-\dec} u^{\frac12 +\dec}},  \frac{\ep_0}{\lambda^{\dee-\dec} u^{1 +\dec}}\} d\lambda \les  \frac{\ep_0}{r^{\dee-\dec} u^{\frac12 +\dec}}.
    \end{align*}
Plugging those bounds in Theorem \ref{final-theorem}, and recalling that
    \begin{align*}
            \|A\|_{\infty, k} + r\|\nab_3 A\|_{\infty, k-1} &\les r^{-1}\MextGaugeInvAss^{k} \les \frac{\ep_0}{r^{3+\dee-\dec} u^{\frac12 +\dec}},
    \end{align*}
    we obtain the stated bounds.
\end{proof}

The remainder of the paper is devoted to the proof of
Theorem~\ref{final-theorem}.


\section{Estimates on \texorpdfstring{$\Sigma_*$}{} in the outgoing principal geodesic frame}
\label{sec:decayestimatesPGframeonSigmastar}

In this section, we transfer the estimates obtained in
\cite{fangEinsteinMaxwellEquationsMassCentered2025} for the integrable
frame on $\Sigma_*$ to the outgoing principal geodesic frame of $\Mext$ restricted to
$\Sigma_*$.

\subsection{Estimates inherited from the mass-centered GCM hypersurface}

We first collect the estimates on $\Sigma_*$ obtained in
\cite{fangEinsteinMaxwellEquationsMassCentered2025} that will be used
below.

\begin{proposition}[Estimates on $\Sigma_*$]
\label{prop:M3-inputs}
  Let $\Sigma_* \subset \MM$ be an electrovacuum mass-centered GCM hypersurface, satisfying the dominance condition \zcref{dominanceM3}, in a spacetime $\MM$ solving the Einstein–Maxwell equations \zcref{eq:EM}. Assume further that the bootstrap assumptions \zcref{decayGagGabM3} hold for $\Gag^{\Sigma_*}$ and $\Gab^{\Sigma_*}$, and that for all $k \leq N$ one has
  \[
    \mathcal{F}^k_* \;\les\; \ep^2.
  \]
  Then, for
$0\leq k\leq N-12$,
\begin{align}
\|\Ga_b^{\Sigma_*}\|^*_{\infty,k}
&\lesssim
\frac{\mathscr E_*^N}{ru^{1+\dec}},
\nonumber\\
\|\Ga_g^{\Sigma_*}\|^*_{\infty,k}
&\lesssim
\mathcal G_*^k
+\frac{\mathscr E_*^N}{r^2u^{1+\dec}},
\label{eq:M3-basic-Sigma}\\
\|\nab_\nu\Ga_g^{\Sigma_*}\|^*_{\infty,k-1}
&\lesssim
\frac{\mathscr E_*^N}{r^2u^{1+\dec}},
\nonumber
\end{align}
where the last estimate is understood for $k\geq1$. Moreover,
\begin{align}
\big|\dk_*^{\leq k}\trchbc^{\Sigma_*}\big|
+r\big|\dk_*^{\leq k}\muc^{\Sigma_*}\big|
&\lesssim
\frac{\ep_0}{r^2u^{1+\dec}},
\nonumber\\
r\big|\dk_*^{\leq k-1}\nab_\nu\b^{\Sigma_*}\big|
+\big|\dk_*^{\leq k-1}\nab_\nu\bF^{\Sigma_*}\big|
&\lesssim
r^{-1}\mathcal G_*^k
+\frac{\mathscr E_*^N}{r^3u^{1+\dec}},
\label{eq:M3-improved-Sigma}\\
r\big|\dk_*^{\leq k-2}\nab_\nu^2\b^{\Sigma_*}\big|
+\big|\dk_*^{\leq k-2}\nab_\nu^2\bF^{\Sigma_*}\big|
&\lesssim
\frac{\mathscr E_*^N}{r^3u^{1+\dec}},
\nonumber
\end{align}
where the last two estimates are understood for $k\geq1$ and $k\geq2$,
respectively.

Recall
\[
\widetilde{\Ga}_b^{\Sigma_*}
:=
\Ga_b^{\Sigma_*}
\cup
\left\{
\widecheck{\nab J^{(0)}},
\widecheck{\nab J^{(+)}},
\widecheck{\nab J^{(-)}}
\right\}.
\]
Then
\begin{equation}\label{eq:M3-tilde-Gamma-b}
\|\dk_*^{\leq k}\widetilde{\Ga}_b^{\Sigma_*}\|^*_\infty
\lesssim
\mathcal G_*^k
+\frac{\mathscr E_*^N}{ru^{1+\dec}},
\end{equation}
and, for $p=0,+,-$,
\begin{align}
\left|
\left(\triangle^{\Sigma_*}+\frac{2}{r^2}\right)J^{(p)}
\right|
&\lesssim
r^{-1}\mathcal G_*^0
+\frac{\mathscr E_*^N}{r^3u^{1+\dec}},
\nonumber\\
\left|
{\dds_2}^{\Sigma_*}{\dds_1}^{\Sigma_*}J^{(p)}
\right|
&\lesssim
r^{-1}\mathcal G_*^1
+\frac{\mathscr E_*^N}{r^3u^{1+\dec}}.
\label{eq:M3-angular-Sigma}
\end{align}

The required $\ell=1$ curvature estimates are
\begin{align}
r\left|\widehat{\rho}^{\Sigma_*}_{\ell=1}\right|
&\lesssim
\frac{\ep_0}{r^2u^{1+2\dec}},
\nonumber\\
\left|\dual\widehat{\rho}^{\Sigma_*}_{\ell=1,\pm}\right|
+
\left|
\dual\widehat{\rho}^{\Sigma_*}_{\ell=1,0}
-\frac{2aM}{r^4}
\right|
&\lesssim
\frac{\ep_0}{r^3u^{2+2\dec}}.
\label{eq:M3-curvature-ell1}
\end{align}
Finally,
\begin{equation}\label{eq:M3-center-angular}
\left|
\left(
(\bm C^{\Sigma_*},\bm J^{\Sigma_*})
-\frac{3aM}{r^4}\ddd_1^{\Sigma_*}f_0
\right)_{\ell=1}
\right|
\lesssim
\frac{\mathscr E_*^N}{r^5u^{1+\dec}}.
\end{equation}
\end{proposition}
Here \eqref{eq:M3-basic-Sigma}--\eqref{eq:M3-improved-Sigma},
\eqref{eq:M3-tilde-Gamma-b}--\eqref{eq:M3-angular-Sigma},
\eqref{eq:M3-curvature-ell1}, and
\eqref{eq:M3-center-angular} follow respectively from Theorem~4.3,
Corollary~4.9, Propositions~3.4 and~4.8, and Corollary~4.10 of
\cite{fangEinsteinMaxwellEquationsMassCentered2025}.

\subsection{Boundary estimates in the outgoing principal geodesic frame}
\label{sec:boundary-estimates-PG-frame}

The estimates recalled above are expressed in terms of the integrable
frame on $\Sigma_*$. We now transfer them to the outgoing principal geodesic frame of
$\Mext$, restricted to $\Sigma_*$. The main result of this section is
the following.

\begin{proposition}[Boundary estimates in the outgoing principal geodesic frame]
\label{prop:improvedesitmatesfortemporalframeofMextonSigmastar}
Assume the hypotheses of \zcref{prop:M3-inputs}.
Then the following estimates hold on $\Sigma_*$.

For every $0\leq k\leq N-12$,
\begin{align}
\|\Ga_b^{(ext)}\|_{\infty,k}
&\lesssim
\frac{\mathscr E_*^N}{ru^{1+\dec}},
\label{eq:control-Gab-Sigma-PG}\\
\|\Ga_g^{(ext)}\|_{\infty,k}
&\lesssim
\mathcal G_*^k
+\frac{\mathscr E_*^N}{r^2u^{1+\dec}},
\label{eq:control-Gag-Sigma-PG}\\
\|\trXc^{(ext)}\|_{\infty,k}
&\lesssim
\frac{\mathscr E_*^N}{r^2u^{1+\dec}},
\label{eq:improvedesitmatesfortemporalframeofMextonSigmastar:trXc}\\
\bigl\|
\ov{\DD}^{(ext)}\c\Zc^{(ext)}
+2\ov{\Pc}^{(ext)}
\bigr\|_{\infty,k}
&\lesssim
\frac{\mathscr E_*^N}{r^3u^{1+\dec}}.
\label{eq:control-MU-ren-sigma}
\end{align}

For every $1\leq k\leq N-12$,
\begin{align}
\|\nab_3\Ga_g^{(ext)}\|_{\infty,k-1}
&\lesssim
\frac{\mathscr E_*^N}{r^2u^{1+\dec}},
\label{eq:control-nab-3-Gag}\\
r\|\Lieb_\T\b^{(ext)}\|_{\infty,k-1}
+\|\Lieb_\T\bF^{(ext)}\|_{\infty,k-1}
&\lesssim
r^{-1}\mathcal G_*^k
+\frac{\mathscr E_*^N}{r^3u^{1+\dec}}.
\label{eq:improved-lieb-1-b-bf}
\end{align}

For every $2\leq k\leq N-12$,
\begin{equation}
r\|\Lieb_\T^2\b^{(ext)}\|_{\infty,k-2}
+\|\Lieb_\T^2\bF^{(ext)}\|_{\infty,k-2}
\lesssim
\frac{\mathscr E_*^N}{r^3u^{1+\dec}}.
\label{eq:improved-lieb-2-b-bf}
\end{equation}

Finally, the following $\ell=1$ estimates hold:
\begin{equation}
\left|\widetilde{\bm C}^{(ext)}_{\ell=1}\right|
+r^5
\left|
\left[
\ov{\DD}^{\Sigma_*}\c
\Lieb_{\T^{(ext)}}B^{(ext)}
\right]_{\ell=1}
\right|
\lesssim
\frac{\mathscr E_*^N}{u^{1+\dec}}.
\label{eq:control-CC-LLT}
\end{equation}
\end{proposition}

\subsection{Proof of
\zcref{prop:improvedesitmatesfortemporalframeofMextonSigmastar}}

\begin{proof}
We divide the proof into four steps. We first transfer the basic
estimates from the integrable frame on $\Sigma_*$ to the outgoing principal geodesic
frame. We then derive the estimates for the first and second
$\T$-derivatives of $\b^{(ext)}$ and $\bF^{(ext)}$. The last two steps
establish the estimates involving the renormalized mass aspect and the
$\ell=1$ center-of-mass quantity.

\paragraph{Step 1: Basic estimates in the outgoing principal geodesic frame.}

By the initialization of the principal geodesic structure on
$\Sigma_*$,
\[
e_4(r)=1,\qquad
e_4(u)=e_4(\theta)=e_4(\varphi)=0,
\qquad
\nab r=0.
\]
The frame-transformation formulas and the estimates for
$\widetilde{\Ga}_b^{\Sigma_*}$ in
\zcref{eq:M3-tilde-Gamma-b} give, for $0\leq k\leq N-12$,
\begin{align*}
&\left|\dk_*^{\leq k}\widecheck{\DD(\cos\theta)}\right|
+\left|\dk_*^{\leq k}\widecheck{\DD u}\right|
+\left|\dk_*^{\leq k}\widecheck{\DD J^{(\pm)}}\right|
\nonumber\\
&\quad
+\left|\dk_*^{\leq k}e_3(\cos\theta)\right|
+\left|\dk_*^{\leq k}\widecheck{e_3(J^{(\pm)})}\right|
+\left|\dk_*^{\leq k}
       \bigl(r^{-1}\widecheck{e_3(r)}\bigr)\right|
+\left|\dk_*^{\leq k}
       \bigl(r^{-1}\widecheck{e_3(u)}\bigr)\right|
\nonumber\\
&\hspace{5cm}\lesssim
\mathcal G_*^k+\frac{\mathscr E_*^N}{ru^{1+\dec}}.
\end{align*}
Indeed, the frame transformation yields schematically
\[
\begin{gathered}
e_3(\cos\theta)
=r^{-1}\widetilde{\Ga}_b^{\Sigma_*},\\
\widecheck{e_3(r)},\
\widecheck{e_3(u)},\
\widecheck{e_3(J^{(\pm)})}
=O(r^{-2})+r^{-1}\widetilde{\Ga}_b^{\Sigma_*},\\
\widecheck{\nab(\cos\theta)},\
\widecheck{\nab J^{(\pm)}}
=O(r^{-3})+\widetilde{\Ga}_b^{\Sigma_*},
\qquad
\widecheck{\nab u}
=O(r^{-3})+r^{-2}\widetilde{\Ga}_b^{\Sigma_*}.
\end{gathered}
\]
The claimed bounds then follow from
\zcref{eq:M3-tilde-Gamma-b}, \zcref{eq:relation-Gk-EEk}, and the
dominance condition \zcref{dominanceM3}.

We next transform the Ricci coefficients. The geometric
transformation formulas of Proposition 2.12 in
\cite{klainermanKerrStabilitySmall2023}, together with the estimates
for the frame coefficients in
\zcref{lemma:controloffpfbplapchangefrmaePGMexttointegSigmastar:chap5},
give schematically
\begin{align*}
\bigl(\chibh^{(ext)},\xib^{(ext)},\ombc^{(ext)},
       \widecheck\eta^{(ext)}\bigr)
&=O(r^{-3})+\Ga_g^{(ext)}+r^{-1}\Ga_b^{(ext)}
 +\dk_*^{\leq1}\widetilde{\Ga}_b^{\Sigma_*},\\
\bigl(\chih^{(ext)},\trchbc^{(ext)},
       \widecheck{\atrchb}^{(ext)},\widecheck\ze^{(ext)}\bigr)
&=O(r^{-3})+\Ga_g^{\Sigma_*}
 +r^{-1}\Ga_g^{(ext)}+r^{-2}\Ga_b^{(ext)}
 +r^{-1}\dk_*^{\leq1}\widetilde{\Ga}_b^{\Sigma_*},\\
\bigl(\trchc^{(ext)},\widecheck{\atrch}^{(ext)}\bigr)
&=O(r^{-3})+\trchc^{\Sigma_*}
 +r^{-1}\Ga_g^{(ext)}+r^{-2}\Ga_b^{(ext)}
 +r^{-1}\dk_*^{\leq1}\widetilde{\Ga}_b^{\Sigma_*}.
\end{align*}
Here and below the same schematic identities hold after applying the
allowed number of commutations.

Using the bootstrap assumptions in $\Mext$, the estimates
\zcref{eq:M3-basic-Sigma} and \zcref{eq:M3-tilde-Gamma-b}, the GCM
condition $\trchc^{\Sigma_*}=0$, and the dominance condition, we obtain
\begin{align*}
\left|
\dk_*^{\leq k}
\bigl(\chibh^{(ext)},\xib^{(ext)},\ombc^{(ext)},
      \widecheck\eta^{(ext)}\bigr)
\right|
&\lesssim
\frac{\mathscr E_*^N}{ru^{1+\dec}},\\
\left|
\dk_*^{\leq k}
\bigl(\chih^{(ext)},\trchbc^{(ext)},
      \widecheck{\atrchb}^{(ext)},\widecheck\ze^{(ext)}\bigr)
\right|
&\lesssim
\mathcal G_*^k+\frac{\mathscr E_*^N}{r^2u^{1+\dec}},\\
\left|
\dk_*^{\leq k}
\bigl(\trchc^{(ext)},\widecheck{\atrch}^{(ext)}\bigr)
\right|
&\lesssim
\frac{\mathscr E_*^N}{r^2u^{1+\dec}}.
\end{align*}

Similarly, the normal-derivative estimate in
\zcref{eq:M3-basic-Sigma} gives, for $1\leq k\leq N-12$,
\begin{equation*}
\left|
\dk_*^{\leq k-1}\nab_\nu
\bigl(\chih^{(ext)},\trchbc^{(ext)},
      \widecheck{\atrchb}^{(ext)},\widecheck\ze^{(ext)}\bigr)
\right|
\lesssim
\frac{\mathscr E_*^N}{r^2u^{1+\dec}}.
\end{equation*}

We now consider the Maxwell components. The Maxwell
frame-transformation formulas give
\begin{align*}
\bF^{\Sigma_*}
={}&\bF^{(ext)}
-\frac{a}{r}f_0
 \left(\frac{Q}{r^2}+\widecheck{\rhoF}^{(ext)}\right)
+\frac{a}{r}\dual f_0\,\widecheck{\rhodF}^{(ext)}\\
&\quad
+O(r^{-2})\bbF^{(ext)}
+O(r^{-2})\Ga_g^{(ext)}
+O(r^{-4}),\\
\bbF^{\Sigma_*}
={}&\bbF^{(ext)}
+O(r^{-3})+O(r^{-1})\Ga_g^{(ext)}
+r^{-2}\Ga_b^{\Sigma_*},\\
\widecheck{\rhoF}^{\Sigma_*}
={}&\widecheck{\rhoF}^{(ext)}
+O(r^{-1})\Ga_g^{(ext)}
+O(r^{-1})\bbF^{(ext)},\\
\widecheck{\rhodF}^{\Sigma_*}
={}&\widecheck{\rhodF}^{(ext)}
+O(r^{-1})\Ga_g^{(ext)}
+O(r^{-1})\bbF^{(ext)}.
\end{align*}
Consequently,
\begin{align}
\left|\dk_*^{\leq k}\bbF^{(ext)}\right|
&\lesssim
\frac{\mathscr E_*^N}{ru^{1+\dec}},\label{eq:bbF:sigma}\\
\left|
\dk_*^{\leq k}
\bigl(\widecheck{\rhoF}^{(ext)},
      \widecheck{\rhodF}^{(ext)}\bigr)
\right|
&\lesssim
\mathcal G_*^k+\frac{\mathscr E_*^N}{r^2u^{1+\dec}},\label{eq:Maxwell-good-boundary}\\
\left|
\dk_*^{\leq k-1}\nab_\nu
\bigl(\widecheck{\rhoF}^{(ext)},
      \widecheck{\rhodF}^{(ext)}\bigr)
\right|
&\lesssim
\frac{\mathscr E_*^N}{r^2u^{1+\dec}}.\label{eq:Maxwell-nu-boundary}
\end{align}
Recalling from \zcref{rem:charge-normalization} that 
$\overline{\widecheck{\rhoF}^{\Sigma_*}}=0$, from the transformation formula for $\widecheck{\rhoF}$, using \zcref{eq:bbF:sigma} and the dominance condition, we obtain the following improved bound for the $\ell=0$ mode:
\begin{align}\label{eq:bound-rhoF-l=0-ext}
  | \widecheck{\rhoF}^{(ext)}_{\ell=0}  |\lesssim \frac{\mathscr E_*^N}{r^2u^{1+\dec}}.
\end{align}

Solving the first transformation formula for $\bF^{(ext)}$ gives the
more precise relation
\begin{align}
\bF^{(ext)}
={}&\bF^{\Sigma_*}
+\frac{aQ}{r^3}f_0
+\frac{a}{r}
 \left(
 f_0\,\widecheck{\rhoF}^{(ext)}
 -\dual f_0\,\widecheck{\rhodF}^{(ext)}
 \right)
+\mbox{Err}_{\bF},
\label{eq:transfor-bF'}
\end{align}
where, for $0\leq k\leq N-12$,
\begin{equation*}
\left|\dk_*^{\leq k}\mbox{Err}_{\bF}\right|
\lesssim
\frac{\mathscr E_*^N}{r^3u^{1+\dec}}.
\end{equation*}
We next derive the improved normal-derivative estimates for
$\bF^{(ext)}$. Differentiating \zcref{eq:transfor-bF'} along $\nu$,
and using
\[
\nab_\nu f_0=0,
\qquad
\nu(r)=-2+r\Ga_b^{\Sigma_*},
\]
we obtain, for $1\leq k\leq N-12$,
\begin{align*}
\left|
\dk_*^{\leq k-1}\nab_\nu\bF^{(ext)}
\right|
\lesssim{}&
\left|
\dk_*^{\leq k-1}\nab_\nu\bF^{\Sigma_*}
\right|+
r^{-1}
\left|
\dk_*^{\leq k}
\bigl(
\widecheck{\rhoF}^{(ext)},
\widecheck{\rhodF}^{(ext)}
\bigr)
\right|
+\frac{\mathscr E_*^N}{r^3u^{1+\dec}}.
\end{align*}
Similarly, for $2\leq k\leq N-12$,
\begin{align*}
\left|
\dk_*^{\leq k-2}\nab_\nu^2\bF^{(ext)}
\right|
\lesssim{}&
\left|
\dk_*^{\leq k-2}\nab_\nu^2\bF^{\Sigma_*}
\right|+
r^{-1}
\left|
\dk_*^{\leq k-1}\nab_\nu
\bigl(
\widecheck{\rhoF}^{(ext)},
\widecheck{\rhodF}^{(ext)}
\bigr)
\right|
+\frac{\mathscr E_*^N}{r^3u^{1+\dec}}.
\end{align*}
Therefore, by \zcref{eq:M3-improved-Sigma, eq:Maxwell-good-boundary, eq:Maxwell-nu-boundary},
\begin{align*}
\left|
\dk_*^{\leq k-1}\nab_\nu\bF^{(ext)}
\right|
&\lesssim
r^{-1}\mathcal G_*^k
+\frac{\mathscr E_*^N}{r^3u^{1+\dec}},
\qquad 1\leq k\leq N-12,\\
\left|
\dk_*^{\leq k-2}\nab_\nu^2\bF^{(ext)}
\right|
&\lesssim
\frac{\mathscr E_*^N}{r^3u^{1+\dec}},
\qquad 2\leq k\leq N-12.
\end{align*}

The curvature transformations are algebraic and are therefore the
same as in the vacuum case; the background terms are now evaluated
using the Kerr--Newman asymptotics. They give
\begin{align}
\left|\dk_*^{\leq k}\bb^{(ext)}\right|
&\lesssim
\frac{\mathscr E_*^N}{r^2u^{1+\dec}}, \nonumber\\
\left|
\dk_*^{\leq k}
\bigl(\rhoc^{(ext)},\widecheck{\rhod}^{(ext)}\bigr)
\right|
&\lesssim
r^{-1}\mathcal G_*^k
+\frac{\mathscr E_*^N}{r^3u^{1+\dec}},
\label{eq:curvature-middle-boundary}\\
\left|
\dk_*^{\leq k-1}\nab_\nu
\bigl(\rhoc^{(ext)},\widecheck{\rhod}^{(ext)}\bigr)
\right|
&\lesssim
\frac{\mathscr E_*^N}{r^3u^{1+\dec}},
\label{eq:curvature-nu-boundary}\\
\|\aa^{(ext)}\|_{\infty,k}
&\lesssim
\frac{\mathscr E_*^N}{ru^{1+\dec}}, \nonumber\\
\|\a^{(ext)}\|_{\infty,k}
&\lesssim
r^{-1}\mathcal G_*^k
+\frac{\mathscr E_*^N}{r^3u^{1+\dec}}. \nonumber
\end{align}
We shall also use the more precise transformation
\begin{align}
\b^{(ext)}
={}&\b^{\Sigma_*}-\frac{3aM}{r^4}f_0
+\frac{3a}{2r}
 \left(
 \rhoc^{(ext)}f_0
 +\widecheck{\rhod}^{(ext)}\dual f_0
 \right)
+\frac{a}{2r}f_0\c\a^{(ext)}
+\mbox{Err}_{\b},
\label{eq:transform-beta-boundary}
\end{align}
where
\begin{equation}
\left|\dk_*^{\leq k}\mbox{Err}_{\b}\right|
\lesssim
\frac{\mathscr E_*^N}{r^4u^{1+\dec}}.
\label{eq:error-transform-beta}
\end{equation}
Differentiating \zcref{eq:transform-beta-boundary} along $\nu$ and
using the improved estimates for $\nab_\nu\b^{\Sigma_*}$ and
$\nab_\nu^2\b^{\Sigma_*}$ in \zcref{eq:M3-improved-Sigma}, together
with \zcref{eq:curvature-middle-boundary} and
\zcref{eq:curvature-nu-boundary}, gives the corresponding first- and
second-normal-derivative estimates for $\b^{(ext)}$.
Combining the preceding estimates for $\b^{(ext)}$ and
$\bF^{(ext)}$, we obtain
\begin{align}
r\left|
\dk_*^{\leq k-1}\nab_\nu\b^{(ext)}
\right|
+
\left|
\dk_*^{\leq k-1}\nab_\nu\bF^{(ext)}
\right|
&\lesssim
r^{-1}\mathcal G_*^k
+\frac{\mathscr E_*^N}{r^3u^{1+\dec}},
\label{eq:improved-nab-nu-beta-betaF}\\
r\left|
\dk_*^{\leq k-2}\nab_\nu^2\b^{(ext)}
\right|
+
\left|
\dk_*^{\leq k-2}\nab_\nu^2\bF^{(ext)}
\right|
&\lesssim
\frac{\mathscr E_*^N}{r^3u^{1+\dec}}.
\label{eq:improved-nab2-nu-beta-betaF}
\end{align}
Combining the preceding estimates, we first obtain the bounds involving
derivatives tangent to $\Sigma_*$:
\begin{align}\label{eq:basic-PG-tangential}
  \begin{split}
    \|\Ga_b^{(ext)}\|^*_{\infty,k}
    \lesssim
    \frac{\mathscr E_*^N}{ru^{1+\dec}},\qquad
    \|\Ga_g^{(ext)}\|^*_{\infty,k}
    \lesssim
    \mathcal G_*^k
    +\frac{\mathscr E_*^N}{r^2u^{1+\dec}},\quad
    \|\trXc^{(ext)}\|^*_{\infty,k}
    \lesssim
    \frac{\mathscr E_*^N}{r^2u^{1+\dec}}.
  \end{split}
\end{align}

It remains to pass from the tangential derivatives $\dk_*$ to the derivatives $\dk$. The
commuted null structure equations, Maxwell equations and Bianchi
identities express the $e_4$-derivatives of the corresponding
components in terms of angular derivatives and lower-order terms
already controlled by
\zcref{eq:basic-PG-tangential}.
Moreover, the frame transformation implies schematically, for every
horizontal tensor $U$ restricted to $\Sigma_*$,
\[
\nab_3U
=
\nab_\nu U
+r^{-1}\dk_*^{\leq1}U
+\left(O(r^{-2})+\Ga_b^{(ext)}\right)\c U.
\]
The estimates for $\nab_\nu\Ga_g^{(ext)}$ established above therefore
give
\[
\|\nab_3\Ga_g^{(ext)}\|_{\infty,k-1}
\lesssim
\frac{\mathscr E_*^N}{r^2u^{1+\dec}}.
\]
Commuting these identities and arguing inductively on the number of
$e_3$- and $e_4$-derivatives yields
\begin{align*}
\|\Ga_b^{(ext)}\|_{\infty,k}
&\lesssim
\frac{\mathscr E_*^N}{ru^{1+\dec}},\qquad
\|\Ga_g^{(ext)}\|_{\infty,k}
\lesssim
\mathcal G_*^k
+\frac{\mathscr E_*^N}{r^2u^{1+\dec}},\qquad
\|\trXc^{(ext)}\|_{\infty,k}
\lesssim
\frac{\mathscr E_*^N}{r^2u^{1+\dec}},
\end{align*}
for $0\leq k\leq N-12$, together with
\[
\|\nab_3\Ga_g^{(ext)}\|_{\infty,k-1}
\lesssim
\frac{\mathscr E_*^N}{r^2u^{1+\dec}},
\qquad
1\leq k\leq N-12.
\]
This proves \zcref{eq:control-Gab-Sigma-PG, eq:control-Gag-Sigma-PG, eq:improvedesitmatesfortemporalframeofMextonSigmastar:trXc}.

\paragraph{Step 2: $\T$-derivatives of $\b^{(ext)}$ and
$\bF^{(ext)}$.}
 On $\Sigma_*$,
the frame transformation gives
\[
\nab_3U
=
\nab_\nu U
+O(r^{-1})\dk_*^{\leq1}U
+\left(O(r^{-2})+\Ga_b^{(ext)}\right)\c U
\]
for every horizontal tensor $U$. Applying this identity to
$\b^{(ext)}$ and $\bF^{(ext)}$, using
\zcref{eq:improved-nab-nu-beta-betaF}, and then commuting the Maxwell
and Bianchi equations as in Step 1, we obtain the full estimates
\begin{align}
r\|\nab_3\b^{(ext)}\|_{\infty,k-1}
+\|\nab_3\bF^{(ext)}\|_{\infty,k-1}
&\lesssim
r^{-1}\mathcal G_*^k
+\frac{\mathscr E_*^N}{r^3u^{1+\dec}},
\label{eq:improved-nab3-beta-betaF}
\end{align}
for $1\leq k\leq N-12$.

Similarly, the comparison of the second derivatives,
\begin{align*}
\nab_3^2U
={}&
\nab_\nu^2U
+O(r^{-1})\dk_*^{\leq1}\nab_\nu U
+O(r^{-2})\dk_*^{\leq2}U
+\dk_*^{\leq1}
 \left[
 \left(O(r^{-2})+\Ga_b^{(ext)}\right)\c U
 \right],
\end{align*}
together with \eqref{eq:improved-nab2-nu-beta-betaF}, gives
\begin{align}
r\|\nab_3^2\b^{(ext)}\|_{\infty,k-2}
+\|\nab_3^2\bF^{(ext)}\|_{\infty,k-2}
&\lesssim
\frac{\mathscr E_*^N}{r^3u^{1+\dec}},
\label{eq:improved-nab3-2-beta-betaF}
\end{align}
for $2\leq k\leq N-12$. Here the terms involving
$r^{-2}\mathcal G_*^k$ are absorbed using
\zcref{eq:relation-Gk-EEk}.

We now use the identities recalled in
\zcref{eq:Leib_T-nab_3U:immediateconsequences}:
\begin{align*}
\Lieb_\T U
&=
\frac12\nab_3U
+O(r^{-1})\dk^{\leq1}U
+\Ga_b^{(ext)}\c U,\\
\Lieb_\T^2U
&=
\frac14\nab_3^2U
+O(r^{-1})\dk^{\leq1}\nab_3U
+O(r^{-2})\dk^{\leq2}U
+\dk^{\leq1}\bigl(\Ga_b^{(ext)}\c U\bigr).
\end{align*}

Applying the first identity to $\b^{(ext)}$ and $\bF^{(ext)}$, and
using \zcref{eq:improved-nab3-beta-betaF} together with the full
estimates of Step 1, and applying the second identity and using
\zcref{eq:improved-nab3-2-beta-betaF, eq:improved-nab3-beta-betaF}, and the estimates of Step 1, we
obtain
\begin{align*}
r\|\Lieb_\T\b^{(ext)}\|_{\infty,k-1}
+\|\Lieb_\T\bF^{(ext)}\|_{\infty,k-1}
&\lesssim
r^{-1}\mathcal G_*^k
+\frac{\mathscr E_*^N}{r^3u^{1+\dec}},\\
r\|\Lieb_\T^2\b^{(ext)}\|_{\infty,k-2}
+\|\Lieb_\T^2\bF^{(ext)}\|_{\infty,k-2}
&\lesssim
\frac{\mathscr E_*^N}{r^3u^{1+\dec}}.
\end{align*}
This proves \zcref{eq:improved-lieb-1-b-bf, eq:improved-lieb-2-b-bf}.

\paragraph{Step 3: The renormalized mass aspect.}

We first compare the horizontal divergence operators. The frame transformation gives
\begin{align*}
\ov{\DD}^{(ext)}\c\Zc^{(ext)}
={}&
\ov{\DD}^{\Sigma_*}\c\Zc^{(ext)}
+O(r^{-1})\nab_3^{(ext)}\Zc^{(ext)}
+O(r^{-1})\nab_4^{(ext)}\Zc^{(ext)}\\
&\quad
+\left(O(r^{-2})+r^{-1}\Ga_b^{(ext)}\right)
 \c\Zc^{(ext)}.
\end{align*}
Using the comparison between $\nab_3$ and $\nab_\nu$, together with
the null structure equation for $\nab_4\Zc^{(ext)}$, we infer
\begin{align}
\ov{\DD}^{(ext)}\c\Zc^{(ext)}
={}&
\ov{\DD}^{\Sigma_*}\c\Zc^{(ext)}
+O(r^{-1})\nab_\nu\Zc^{(ext)}
+r^{-2}\dk^{\leq1}\Ga_g^{(ext)}.
\label{eq:div-Z-frame-comparison}
\end{align}
Here and below the schematic notation includes terms with better decay
and quadratic terms controlled by the estimates of Step 1.

The transformation formulas for $\Zc$ and $\ov{\Pc}$ give
\begin{align}
\Zc^{(ext)}
={}&
Z^{\Sigma_*}
+O(r^{-1})
 \bigl(\ombc^{(ext)},\chibh^{(ext)}\bigr)
+r^{-1}\Ga_g^{(ext)}
+O(r^{-3})
+r^{-1}\dk_*^{\leq1}
 \widetilde{\Ga}_b^{\Sigma_*},
\label{eq:transform-Z-boundary}\\
\ov{\Pc}^{(ext)}
={}&
\rhoc^{\Sigma_*}-i\rhod^{\Sigma_*}
+O(r^{-4})
+r^{-2}\Ga_g^{(ext)}
+O(r^{-1})\bb^{(ext)}
+O(r^{-2})\aa^{(ext)}.
\label{eq:transform-Pbar-boundary}
\end{align}
Substituting \zcref{eq:transform-Z-boundary, eq:transform-Pbar-boundary} into
\zcref{eq:div-Z-frame-comparison}, we obtain
\begin{align*}
  \ov{\DD}^{(ext)}\c\Zc^{(ext)}
    +2\ov{\Pc}^{(ext)}
  ={}&
       \ov{\DD}^{\Sigma_*}\c Z^{\Sigma_*}
       +2\bigl(\rhoc^{\Sigma_*}-i\rhod^{\Sigma_*}\bigr)
       +O(r^{-4})
       \nonumber\\
  &\quad
    +O(r^{-2})\dk_*^{\leq1}
    \bigl(\ombc^{(ext)},\chibh^{(ext)}\bigr)
    +O(r^{-1})\bb^{(ext)}
    +O(r^{-2})\aa^{(ext)}
    \nonumber\\
  &\quad
    +r^{-2}\dk_*^{\leq2}
    \widetilde{\Ga}_b^{\Sigma_*}
    +O(r^{-1})\nab_\nu\Zc^{(ext)}
    +r^{-2}\dk^{\leq1}\Ga_g^{(ext)}.
\end{align*}

Using the estimates established in Step 1, together with
\zcref{eq:M3-tilde-Gamma-b, eq:relation-Gk-EEk}, and the
dominance condition, we deduce, for $0\leq k\leq N-12$,
\begin{align*}
&\left|
\dk_*^{\leq k}
\left(
\ov{\DD}^{(ext)}\c\Zc^{(ext)}
+2\ov{\Pc}^{(ext)}
\right)
\right|\lesssim
\left|
\dk_*^{\leq k}
\left(
\ov{\DD}^{\Sigma_*}\c Z^{\Sigma_*}
+2\bigl(\rhoc^{\Sigma_*}-i\rhod^{\Sigma_*}\bigr)
\right)
\right|
+\frac{\mathscr E_*^N}{r^3u^{1+\dec}}.
\end{align*}

It remains to estimate the leading term on the right-hand side. By the
definition of the mass aspect function and the corresponding curl
identity for $\ze^{\Sigma_*}$,
\begin{align*}
\ov{\DD}^{\Sigma_*}\c Z^{\Sigma_*}
+2\bigl(\rhoc^{\Sigma_*}-i\rhod^{\Sigma_*}\bigr)
&=
2\bigl(
\div^{\Sigma_*}\ze^{\Sigma_*}
+\rhoc^{\Sigma_*}
\bigr)
+2i\bigl(
\curl^{\Sigma_*}\ze^{\Sigma_*}
-\rhod^{\Sigma_*}
\bigr)
\nonumber\\
&=
-2\muc^{\Sigma_*}
+\Ga_b^{\Sigma_*}\c\Ga_g^{\Sigma_*}.
\end{align*}
The improved estimate for $\muc^{\Sigma_*}$ in
\zcref{eq:M3-improved-Sigma}, the basic estimates
\zcref{eq:M3-basic-Sigma}, and the dominance condition therefore imply
\begin{equation*}
\left|
\dk_*^{\leq k}
\left(
\ov{\DD}^{(ext)}\c\Zc^{(ext)}
+2\ov{\Pc}^{(ext)}
\right)
\right|
\lesssim
\frac{\mathscr E_*^N}{r^3u^{1+\dec}}.
\end{equation*}

This is initially an estimate with derivatives tangent to $\Sigma_*$.
The commuted null structure and Bianchi equations, together with the
full estimates established in Step 1, supply the remaining $e_3$- and
$e_4$-derivatives. Arguing inductively on their number yields
\[
\left\|
\ov{\DD}^{(ext)}\c\Zc^{(ext)}
+2\ov{\Pc}^{(ext)}
\right\|_{\infty,k}
\lesssim
\frac{\mathscr E_*^N}{r^3u^{1+\dec}}.
\]
This proves \zcref{eq:control-MU-ren-sigma}.

\paragraph{Step 4: The $\ell=1$ center-of-mass estimates.}

We first estimate $\widetilde{\bm C}^{(ext)}_{\ell=1}$. Recall that
\[
(\bm C^{\Sigma_*},\bm J^{\Sigma_*})
:=
\ddd_1^{\Sigma_*}\b^{\Sigma_*}
-\frac{Q}{r^2}\ddd_1^{\Sigma_*}\bF^{\Sigma_*}
+\frac{2Q}{r^3}
 \bigl(\rhoFc^{\Sigma_*},\dual\rhoF^{\Sigma_*}\bigr).
\]

Define the real horizontal $1$-form
\begin{align*}
\bm b^{(ext)}
:={}&
\b^{(ext)}
-\frac{3a}{2r}
 \left(
 \rhoc^{(ext)}f_0
 +\widecheck{\rhod}^{(ext)}\dual f_0
 \right)
-\frac{a}{2r}\a^{(ext)}\c f_0\\
&\quad
-\frac{Q}{r^2}
 \left[
 \bF^{(ext)}
 -\frac{a}{r}
  \left(
  \widecheck{\rhoF}^{(ext)}f_0
  -\widecheck{\rhodF}^{(ext)}\dual f_0
  \right)
 \right].
\end{align*}
Using \zcref{eq:transfor-bF', eq:transform-beta-boundary}, as well as the frame comparison for
the middle Maxwell components, we obtain
\begin{align*}
\ddd_1^{\Sigma_*}\bm b^{(ext)}
+\frac{2Q}{r^3}
 \bigl(\rhoFc^{(ext)},\dual\rhoF^{(ext)}\bigr)
=
(\bm C^{\Sigma_*},\bm J^{\Sigma_*})
-\frac{3aM}{r^4}\ddd_1^{\Sigma_*}f_0
+O\left(\frac{\mathscr E_*^N}{r^5u^{1+\dec}}\right).
\end{align*}
It follows from \zcref{eq:M3-center-angular} that
\begin{equation}
\left|
\left[
\ddd_1^{\Sigma_*}\bm b^{(ext)}
+\frac{2Q}{r^3}
 \bigl(\rhoFc^{(ext)},\dual\rhoF^{(ext)}\bigr)
\right]_{\ell=1}
\right|
\lesssim
\frac{\mathscr E_*^N}{r^5u^{1+\dec}}.
\label{eq:bound-I}
\end{equation}

By the definition of $\Jk$ in terms of $f_0$ and the asymptotic
identity $|q|=r(1+O(r^{-2}))$, the renormalized quantity
$\widetilde{\bm B}^{(ext)}$ satisfies
\begin{align*}
\widetilde{\bm B}^{(ext)}
:={}&
B^{(ext)}
-\frac{3a}{2}\ov{\Pc}^{(ext)}\Jk
-\frac{a}{4}\ov{\Jk}\c A^{(ext)}
-\frac{Q}{q^2}
 \left(
 \BF^{(ext)}-a\ov{\PFc}^{(ext)}\Jk
 \right)\\
={}&
\bm b^{(ext)}+i\dual\bm b^{(ext)}
+r^{-3}\Ga_g^{(ext)}.
\end{align*}
Therefore,
\begin{align*}
&\ov{\DD}^{\Sigma_*}\c\widetilde{\bm B}^{(ext)}
+\frac{4Q\ov q^{\,2}}{r^5}\PFc^{(ext)}\\
&\qquad
=
2\left(
\div^{\Sigma_*}\bm b^{(ext)}
+\frac{2Q}{r^3}\rhoFc^{(ext)}
\right)
+2i\left(
\curl^{\Sigma_*}\bm b^{(ext)}
+\frac{2Q}{r^3}\dual\rhoF^{(ext)}
\right)
+r^{-4}\dk^{\leq1}\Ga_g^{(ext)}.
\end{align*}
Using \zcref{eq:bound-I}, the basic estimates proved in Step 1, and
\zcref{eq:relation-Gk-EEk}, we obtain
\begin{equation}
\left|
\left[
\ov{\DD}^{\Sigma_*}\c\widetilde{\bm B}^{(ext)}
+\frac{4Q\ov q^{\,2}}{r^5}\PFc^{(ext)}
\right]_{\ell=1}
\right|
\lesssim
\frac{\mathscr E_*^N}{r^5u^{1+\dec}}.
\label{eq:bound-DD-B'-improved}
\end{equation}

The renormalized operator in \zcref{def:ren-center-mass} satisfies
\[
\DD_{\mathrm{ren}}^{(ext)}
=
\bigl(1+O(r^{-2})\bigr)\DD^{\Sigma_*}
+O(r^{-2})\nab_4^{(ext)}
+O(r^{-2})\nab_3^{(ext)}
+O(r^{-3}).
\]
Consequently, using the Bianchi equation for $\nab_3B^{(ext)}$ and the
basic estimates from Step 1,
\[
\left|
[\ov{\DD}\c]_{\mathrm{ren}}^{(ext)}
 \c\widetilde{\bm B}^{(ext)}
-\ov{\DD}^{\Sigma_*}\c\widetilde{\bm B}^{(ext)}
\right|
\lesssim
\frac{\mathscr E_*^N}{r^5u^{1+\dec}}.
\]
Together with \zcref{eq:bound-DD-B'-improved} and the definition of
$\widetilde{\bm C}^{(ext)}$, this yields
\begin{equation}
\left|\widetilde{\bm C}^{(ext)}_{\ell=1}\right|
\lesssim
\frac{\mathscr E_*^N}{u^{1+\dec}}.
\label{eq:bound-Ctilde-Sigma}
\end{equation}

It remains to estimate
$\ov{\DD}^{\Sigma_*}\c\Lieb_{\T^{(ext)}}B^{(ext)}$. From the projected
Lie derivative formula and the Bianchi identities, we obtain
\begin{align*}
2\Lieb_{\T^{(ext)}}B^{(ext)}
={}&
\DD^{\Sigma_*}\ov{\Pc}^{(ext)}
-\frac{2}{r}\widetilde{\bm B}^{(ext)}
+\frac12\ov{\DD}^{\Sigma_*}\c A^{(ext)}
+r^{-3}\dk^{\leq1}\Ga_b^{(ext)}
+r^{-1}\Ga_g^{(ext)}\c\Ga_b^{(ext)}.
\end{align*}
Applying $\ov{\DD}^{\Sigma_*}\c$ gives
\begin{align*}
  \ov{\DD}^{\Sigma_*}\c
  \Lieb_{\T^{(ext)}}B^{(ext)}
  ={}& \triangle^{\Sigma_*}
       \bigl(\rhoc^{\Sigma_*}-i\rhod^{\Sigma_*}\bigr)
       -\frac1r
       \left[
       \ov{\DD}^{\Sigma_*}\c\widetilde{\bm B}^{(ext)}
       +\frac{4Q\ov q^{\,2}}{r^5}\PFc^{(ext)}
       \right]\\
     & +\frac14
       \ov{\DD}^{\Sigma_*}\c
       \ov{\DD}^{\Sigma_*}\c A^{(ext)}
       +r^{-4}\dk^{\leq2}\Ga_b^{(ext)}
       +r^{-2}\dk^{\leq1}
       \bigl(\Ga_g^{(ext)}\c\Ga_b^{(ext)}\bigr).
\end{align*}
Projecting onto the $\ell=1$ modes and integrating by parts, the
estimates \zcref{eq:M3-curvature-ell1, eq:M3-angular-Sigma} give
\begin{align*}
  \left|
  \left[
  \ov{\DD}^{\Sigma_*}\c
  \Lieb_{\T^{(ext)}}B^{(ext)}
  \right]_{\ell=1}
  \right|
  \lesssim{}& \frac1r
              \left|
              \left[
              \ov{\DD}^{\Sigma_*}\c\widetilde{\bm B}^{(ext)}
              +\frac{4Q\ov q^{\,2}}{r^5}\PFc^{(ext)}
              \right]_{\ell=1}
              \right|
              +\frac{2}{r^2}
              \left(
              |\rhoc^{\Sigma_*}_{\ell=1}|
              +|\rhod^{\Sigma_*}_{\ell=1}|
              \right)\\
            &+\bigl(|\rhoc^{\Sigma_*}|+|\rhod^{\Sigma_*}|\bigr)
              \left|
              \left(\triangle^{\Sigma_*}+\frac{2}{r^2}\right)J^{(p)}
              \right|
              + |A^{(ext)}|
              \left|
              {\dds_2}^{\Sigma_*}{\dds_1}^{\Sigma_*}J^{(p)}
              \right|\\
            &+ r^{-4}|\dk^{\leq2}\Ga_b^{(ext)}|
              +r^{-2}
              \left|
              \dk^{\leq1}
              \bigl(\Ga_g^{(ext)}\c\Ga_b^{(ext)}\bigr)
              \right|.
\end{align*}
Using \zcref{eq:M3-angular-Sigma, eq:bound-DD-B'-improved}, the basic estimates established
in Step 1, the bootstrap bound for $A^{(ext)}$, and the dominance
condition, we conclude that
\begin{equation}
\left|
\left[
\ov{\DD}^{\Sigma_*}\c
\Lieb_{\T^{(ext)}}B^{(ext)}
\right]_{\ell=1}
\right|
\lesssim
\frac{\mathscr E_*^N}{r^5u^{1+\dec}}.
\label{eq:bound-LieT-B-Sigma}
\end{equation}
Combining \zcref{eq:bound-Ctilde-Sigma, eq:bound-LieT-B-Sigma} proves
\eqref{eq:control-CC-LLT} and completes the proof.
\end{proof}

\section{The renormalized quantities}
\label{sec:renormalized-quantities}


In this section, we introduce several renormalized quantities. These
renormalized quantities feature transport equations that can directly
be integrated to infer decay in
$\Mext$. In what follows we will omit the superscript ${}^{(ext)}$ in all relevant quantities.


\subsection{Transport equations for the renormalized quantities}


We introduce the following renormalized quantities:
\begin{align}
  \label{eq:renormalized-qtys:def}
  \begin{split}
    [\Hc]_{ren}
    :={}& \frac{1}{\ov{q}}\left(
          \ov{q}\Hc -q\Zc
          +\frac{1}{3}\left(-\ov{q}^2+|q|^2\right)B          
          +\frac{a}{2}(q-\ov{q})\ov{\Jk}\c\Xh\right),\\
    [\widecheck{\DD\cos\th}] _{ren}
    :={}& \frac{1}{q}\left(q\widecheck{\DD\cos\th} +\frac{i}{2}|q|^2\ov{\Jk}\c\Xh\right),\\
\ov{q}q^2[\Mc]_{ren}
\vcentcolon={}&
\ov{q}\,\ov{\DD}\c
\left(
  q^2\Zc
  -\frac{a}{2}q(q+\ov{q})\ov{\Jk}\c\Xh
\right)
-aq^2\ov{\Jk}\c\Zc+\frac{a^2}{2}q(q+\ov{q})
  \ov{\Jk}\c\ov{\Jk}\c\Xh
\\
&+2\ov{q}^3\ov{\Pc}
  -4Qq\ov{\PFc}
  -4Q\frac{\ov{q}^2}{q}\PFc
\\
&+\frac{(\ov{q}-q)(q+2\ov{q})}{3\ov{q}^3}
  \left(\ov{q}\,\ov{\DD}-a\ov{\Jk}\right)\c
  \left(\ov{q}^4 B-\frac{3Q\ov{q}^3}{q}\BF\right)
\\
&+Q\left(\frac{1}{|q|^2}-\frac{q+\ov{q}}{\ov{q}^3}\right)
  \left(\ov{q}\,\ov{\DD}-a\ov{\Jk}\right)\c
  \left(\ov{q}^3\BF\right)-\frac{Q}{q^2}
  \left(q\DD-a\Jk\right)\c
  \left(q^3\ov{\BF}\right)
\\
&+\left(
  -\frac{1}{\ov{q}^2}
  -\frac{10(q-\ov{q})}{3\ov{q}^3}
  -\frac{(q-\ov{q})^2}{\ov{q}^4}
  \right)
  \left(
  a\ov{q}^5\ov{\Jk}\c B
  -\frac{3aQ\ov{q}^4}{q}\ov{\Jk}\c\BF
  \right)
\\
&+aQ\left(
  \frac{2\ov{q}^2}{q}-3(q+\ov{q})
  \right)\ov{\Jk}\c\BF
  -2aQq\Jk\c\ov{\BF}.
  \end{split}
\end{align}

\begin{remark}
  Note that, in the particular case $a= Q=0$, $[\Mc]_{ren}$ reduces, modulo a factor of $-2$,
  to the linearized mass aspect function $\muc=- \div\ze
  -\rhoc$. 
\end{remark}

\begin{proposition}
  \label{PROP: EQFORRENORMALIZED.QUANTITIES}
  We have
  \begin{align}
  \label{eq:M4:renormalized-qtys:Hren-transport-eqn}
  \nab_4\left(\ov{q}[\Hc]_{ren} \right)
  &=  O(r^{-1})\trXc+O(1)\dkb^{\leq 1}(A, \mathfrak{X})+r\Ga_b\c\Ga_g,\\
  \label{eq:M4:renormalized-qtys:DDcosren-transport-eqn}
  \nab_4\left(q [\widecheck{\DD\cos\th}]_{ren}  \right)
  &= O(1)\trXc+O(r)A+r\Ga_b\c\Ga_g,\\
  \label{eq:M4:renormalized-qtys:Mren-transport-eqn}
  \nab_4\left(\ov{q} q^2 [\Mc]_{ren}\right)
  &=   O(1)\dkb^{\leq 1}\trXc+O(r)\dkb^{\leq 2}(A, \mathfrak{X})+r^2\dkb^{\leq 1}(\Ga_g\c\Ga_g)+r^3\Ga_b\c(A,B,r^{-1}\BF).
\end{align}

\end{proposition}
\begin{proof}
See Appendix~\ref{app:proof-renormalized-transport}.
\end{proof}

\subsection{Estimates for \texorpdfstring{$\trXc$}{tr X} and the
  renormalized quantities}\label{sec:estimate-trXc-renorm}

In this section, we prove estimates for $\trXc$ and the renormalized quantities, whose
transport equations in $\nabla_4$ can be directly integrated.


\subsubsection{Estimates for \texorpdfstring{$\trXc$}{tr X}}


\begin{lemma}
  \label{lemma:firstcontroloftrXbcinMext}
  We have for $k \leq N-12$
  \begin{equation}
    \label{eq:trXc:decay-estimate}
   \|\trXc  \|_{\infty, k}
    \lesssim  \frac{\mathscr{E}_*^N+\mathscr{E}_0^k}{r^2u^{1+\dec}}.
  \end{equation}
\end{lemma}

\begin{proof}
  We  apply \zcref{Lemma:TransportMext} to equation \zcref{eq:nab4:trXc} 
  and derive, for all $r_0\leq r\leq r_*(u)$ at fixed $u$, with $1\leq u \leq u_*$,
  \begin{equation*}
    r^2\|\trXc  \|_{\infty, k}(u, r)
    \les r_*^2\| \trXc \|_{\infty, k}(u, r_*)
    +\int_r^{r_*} \la^2\| \Ga_g\c \Ga_g \|_{\infty, k}(u, \la) d\la.
  \end{equation*}
  Recall from \zcref{eq:improvedesitmatesfortemporalframeofMextonSigmastar:trXc} in
  \zcref{prop:improvedesitmatesfortemporalframeofMextonSigmastar}
  that for $k\le N-12$,
  \begin{equation*}
     \|\trXc\|_{\infty, k}(u, r_*)   \les\frac{\mathscr{E}_*^N}{r_*^2u^{1+\dec}}.
  \end{equation*}
On the other hand, in view of the bootstrap assumptions in \zcref{Ref1-smallk} for $\Ga_g$, we have
\begin{align*}
 \int_r^{r_*} \lambda^2  \| \Ga_g \c \Ga_g \|_{\infty, k}(u, \lambda) d\lambda &\les \int_r^{r_*} \lambda^2 \frac{\mathscr{E}_0^k}{\lambda ^4u^{1 + 2\dec}} d\lambda  \les \frac{\mathscr{E}_0^k}{u^{1 + 2\dec}}.
\end{align*}
  Thus, 
  we deduce for all $k \leq N-12$
    \begin{equation*}
    r^2\|\trXc  \|_{\infty, k}(u, r)
    \les \frac{\mathscr{E}_*^N}{u^{1+\dec}}
    +\frac{\mathscr{E}_0^k}{u^{1 + 2\dec}} \les \frac{\mathscr{E}_*^N+\mathscr{E}_0^k}{u^{1+\dec}},
  \end{equation*}
as stated.
\end{proof}

\subsubsection{Estimates for the renormalized quantities}

We now integrate the transport equations \zcref{PROP: EQFORRENORMALIZED.QUANTITIES}, using the
estimate for $\trXc$ in
\zcref{lemma:firstcontroloftrXbcinMext}.

\begin{proposition}[Integrated estimates for the renormalized quantities]
\label{prop:integrated-renormalized-quantities}
For $k\leq N-12$, we have
\[
\begin{aligned}
r\big\|[\Hc]_{\mathrm{ren}}\big\|_{\infty,k}
&\lesssim
\mathcal G_{-1}^{k+1}
+\frac{\mathscr E_*^N+\mathscr E_0^k}{u^{1+\dec}},\\
r\big\|[\widecheck{\DD\cos\th}]_{\mathrm{ren}}\big\|_{\infty,k}
&\lesssim
\mathcal G_0^k
+\frac{\mathscr E_*^N+\mathscr E_0^k}{u^{1+\dec}}.
\end{aligned}
\]
Moreover, for $k\leq N-13$,
\[
r^3\big\|[\Mc]_{\mathrm{ren}}\big\|_{\infty,k}
\lesssim
\mathcal G_0^{k+2}
+\frac{\mathscr E_*^N+\mathscr E_0^{k+1}}{u^{1+\dec}}.
\]

Consequently, on $\Mext$,
\begin{equation}
\label{eq:improvmentwithGoodtermsinMext:2}
\begin{aligned}
\Hc
={}&
\Zc+O(r^{-1})\Zc+O(1)B+O(r^{-2})\Xh
+r^{-1}\mathcal G_{-1}^{1}
+\frac{\mathscr E_*^N+\mathscr E_0^0}{ru^{1+\dec}},
\\
\widecheck{\DD\cos\th}
={}&
-\frac{i}{2}r\,\overline{\Jk}\c\Xh+O(r^{-1})\Xh
+r^{-1}\mathcal G_0^0
+\frac{\mathscr E_*^N+\mathscr E_0^0}{ru^{1+\dec}},
\\
r^3\overline{\DD}\c\Zc
={}&
-2r^3\overline{\Pc}
+8Qr\Re(\PFc)
+O(r)\Zc
+O(r)\dkb^{\leq1}\Xh
+O(r^2)\Pc
+O(1)\PFc
\\
&\quad
+O(r^2)\dkb^{\leq1}B
+O(r)\dkb^{\leq1}\BF
+\mathcal G_0^2
+\frac{\mathscr E_*^N+\mathscr E_0^1}{u^{1+\dec}}.
\end{aligned}
\end{equation}
\end{proposition}

\begin{proof}
Set
\[
U_H:=\bar q[\Hc]_{\mathrm{ren}},
\qquad
U_J:=q[\widecheck{\DD\cos\th}]_{\mathrm{ren}},
\qquad
U_M:=\bar q q^2[\Mc]_{\mathrm{ren}}.
\]
By \zcref{PROP: EQFORRENORMALIZED.QUANTITIES},
\[
\nab_4U_H=F_H,\qquad
\nab_4U_J=F_J,\qquad
\nab_4U_M=F_M,
\]
where
\begin{align*}
F_H
={}&
O(r^{-1})\trXc
+O(1)\dkb^{\leq1}(A,\mathfrak X)
+r\Ga_b\c\Ga_g,
\\
F_J
={}&
O(1)\trXc
+O(r)A
+r\Ga_b\c\Ga_g,
\\
F_M
={}&
O(1)\dkb^{\leq1}\trXc
+O(r)\dkb^{\leq2}(A,\mathfrak X)
+r^2\dkb^{\leq1}(\Ga_g\c\Ga_g)
+r^3\Ga_b\c A.
\end{align*}

Since $|q|\simeq r$, \zcref{Lemma:TransportMext}, applied with
$c=0$, gives
\begin{align*}
r\big\|[\Hc]_{\mathrm{ren}}\big\|_{\infty,k}(u,r)
&\lesssim
r_*\big\|[\Hc]_{\mathrm{ren}}\big\|_{\infty,k}(u,r_*)
+\int_r^{r_*}\|F_H\|_{\infty,k}(u,\lambda)\,d\lambda,
\\
r\big\|[\widecheck{\DD\cos\th}]_{\mathrm{ren}}\big\|_{\infty,k}(u,r)
&\lesssim
r_*\big\|[\widecheck{\DD\cos\th}]_{\mathrm{ren}}\big\|_{\infty,k}(u,r_*)
+\int_r^{r_*}\|F_J\|_{\infty,k}(u,\lambda)\,d\lambda,
\\
r^3\big\|[\Mc]_{\mathrm{ren}}\big\|_{\infty,k}(u,r)
&\lesssim
r_*^3\big\|[\Mc]_{\mathrm{ren}}\big\|_{\infty,k}(u,r_*)
+\int_r^{r_*}\|F_M\|_{\infty,k}(u,\lambda)\,d\lambda.
\end{align*}

The definitions of the renormalized quantities give schematically on
$\Sigma_*$,
\[
[\Hc]_{\mathrm{ren}}\in\Ga_g+\Ga_b,
\qquad
[\widecheck{\DD\cos\th}]_{\mathrm{ren}}
\in\Ga_g+r_*^{-1}\Ga_b, \qquad r_*^3[\Mc]_{\mathrm{ren}}
=
r_*^3\bigl(\overline{\DD}\c\Zc+2\overline{\Pc}\bigr)
+r_*\Ga_g.
\]
Hence 
\zcref{prop:improvedesitmatesfortemporalframeofMextonSigmastar},
the estimate \zcref{eq:control-MU-ren-sigma}, and
\zcref{eq:relation-Gk-EEk} imply
\begin{align*}
r_*\big\|[\Hc]_{\mathrm{ren}}\big\|_{\infty,k}(u,r_*)
+r_*\big\|[\widecheck{\DD\cos\th}]_{\mathrm{ren}}\big\|_{\infty,k}(u,r_*)+r_*^3\big\|[\Mc]_{\mathrm{ren}}\big\|_{\infty,k}(u,r_*)
\lesssim
\frac{\mathscr E_*^N}{u^{1+\dec}}.
\end{align*}

Using \zcref{lemma:firstcontroloftrXbcinMext}, the definition
\zcref{eq:M4:gauge-invariant-control}, and the bootstrap assumptions,
we have
\begin{align*}
\|F_H\|_{\infty,k}(u,\lambda)
\lesssim{}&
\frac{\mathscr E_*^N+\mathscr E_0^k}
{\lambda^3u^{1+\dec}}
+\lambda^{-1}\MextGaugeInvAss^{k+1}(u,\lambda)
+\frac{\mathscr E_0^k}
{\lambda^2u^{\frac32+2\dec}},
\\
\|F_J\|_{\infty,k}(u,\lambda)
\lesssim{}&
\frac{\mathscr E_*^N+\mathscr E_0^k}
{\lambda^2u^{1+\dec}}
+\MextGaugeInvAss^k(u,\lambda)
+\frac{\mathscr E_0^k}
{\lambda^2u^{\frac32+2\dec}},
\\
\|F_M\|_{\infty,k}(u,\lambda)
\lesssim{}&
\frac{\mathscr E_*^N+\mathscr E_0^{k+1}}
{\lambda^2u^{1+\dec}}
+\MextGaugeInvAss^{k+2}(u,\lambda)
+\frac{\mathscr E_0^{k+1}}
{\lambda^2u^{1+2\dec}}
+\frac{\ep^2}
{\lambda^{1+\dec}u^{\frac32+\dec}}.
\end{align*}
Here the last term follows from the improved bootstrap estimate for
$A$ in \zcref{Ref1-smallk:B}. Integrating in $\lambda$, and recalling
the definition of $\mathcal G_p^k$, we obtain
\begin{align*}
\int_r^{r_*}\|F_H\|_{\infty,k}\,d\lambda
&\lesssim
\mathcal G_{-1}^{k+1}
+\frac{\mathscr E_*^N+\mathscr E_0^k}
{ru^{1+\dec}},
\\
\int_r^{r_*}\|F_J\|_{\infty,k}\,d\lambda
&\lesssim
\mathcal G_0^k
+\frac{\mathscr E_*^N+\mathscr E_0^k}
{ru^{1+\dec}},
\\
\int_r^{r_*}\|F_M\|_{\infty,k}\,d\lambda
&\lesssim
\mathcal G_0^{k+2}
+\frac{\mathscr E_*^N+\mathscr E_0^{k+1}}
{u^{1+\dec}}.
\end{align*}
Combining the preceding transport, boundary, and source estimates
proves the three integrated bounds in the statement.

Finally, we solve the definitions in
\zcref{eq:renormalized-qtys:def} for $\Hc$,
$\widecheck{\DD\cos\th}$, and
$r^3\overline{\DD}\c\Zc$. Using
\[
q=r+O(1),\qquad
\bar q=r+O(1),\qquad
q-\bar q=O(1),
\]
together with the estimates just proved, gives
\zcref{eq:improvmentwithGoodtermsinMext:2}.
\end{proof}

\subsection{Transport equations for the $\ell=1$ center-of-mass modes}
Recall that in \zcref{def:ren-center-mass} we introduced the renormalized center of mass function $ \widetilde{\bm{C}}$. 
Its transport equation plays a fundamental role in the hierarchy of estimates.

Define 
\begin{equation}\label{eq:hp-Aux:def}
h^{(p)}
\vcentcolon=
\int_{S(r,u)}
\frac{J^{(p)}}{\Si^K}\widetilde{\bm C},
\qquad p=0,+,-.
\end{equation}
 The goal of this subsection is to prove the
following proposition.

\begin{proposition}
\label{Proposition:Identity.ell=1Div B}
The quantities $h^{(p)}$, $p=0,+,-$, satisfy
\begin{align*}
|e_4(h^{(0)})|
&\lesssim
\frac{r^2\ep}{u^{\frac12+\dec}}
\left|
\dk^{\leq1}
\bigl(A,B,r^{-1}\Pc,r^{-2}\BF,r^{-2}\PFc\bigr)
\right|
+\mathcal E,\\
\left|
e_4(h^{(\pm)})
\mp\frac{a}{r^2}h^{(\mp)}
\right|
&\lesssim
\frac{r^2\ep}{u^{\frac12+\dec}}
\left|
\dk^{\leq1}
\bigl(A,B,r^{-1}\Pc,r^{-2}\BF,r^{-2}\PFc\bigr)
\right|
+\mathcal E,
\end{align*}
where
\begin{align}\label{eq:MAINPOINTWISE-ELL=1B:err}
\begin{split}
    \mathcal E
\lesssim{}&
|\dk^{\leq1}\Xh|
+r|\dk^{\leq2}B|
+r^2|\dk^{\leq1}\nab_3B|
+r|\dk^{\leq2}\Pc|\\
&+
|\dk^{\leq2}\BF|
+r|\dk^{\leq1}\nab_3\BF|
+|\dk^{\leq2}\PFc|
+|\dk^{\leq1}\trXc|\\
&+
r^2|\dk^{\leq1}\nab_3A|
+r|\dk^{\leq2}A|
+r^4|\dk^{\leq1}(\Ga_g\c(B,A))|\\
&+
r^4|\dk^{\leq1}(\Ga_b\c\nab_3A)|
+r^2|\dk^{\leq2}(\Ga_g\c\Ga_g)|.
\end{split}
\end{align}
\end{proposition}

The proof of \zcref{Proposition:Identity.ell=1Div B} is
based on the following identity.
\begin{lemma}
  \label{LE:MAINPOINTWISE-ELL=1B}
  The following identity holds true:
  \begin{equation*}
    \Big(\nab_4-a\Re(\Jk)^b\nab_b\Big)      \widetilde{\bm{C}}
    = \frac{r^5}{2}\ov{\DD}'\c\ov{\DD}'\c\Big( A  -a(\Jk\hot B)\Big) +\mathcal E,
  \end{equation*}
  where the $\DD'$ is taken with respect to the integrable frame
  $(e_1', e_2')$, and where $\mathcal E$ satisfies the bound \eqref{eq:MAINPOINTWISE-ELL=1B:err}.
  \end{lemma}
\begin{proof}
  See \zcref{section:ProofLemma-mainpointwise-ell=1B}. 
\end{proof}

\begin{proposition}\label{PROP:CONTROLOFDDPRIMEHOTDDPRIMEJONMEXT}
For $p=0,+,-$, the angular functions $J^{(p)}$ satisfy on $\Mext$
\[
  |\DD'\hot\DD' J^{(p)}|
  \lesssim 
 \frac{\varepsilon}{r^3u^{\frac 12+\dec}} +\frac{1}{r^4}.
\]
\end{proposition}
\begin{proof}
Using \zcref{eq:M3-angular-Sigma} as initial data and integrating
\[
\nab_4(\DD\hot\DD J^{(p)})
+\frac{2}{q}\DD\hot\DD J^{(p)}
=
r^{-2}\dk^{\leq1}\Ga_g,
\]
we obtain
\[
|\DD\hot\DD J^{(p)}|
\lesssim
r^{-1}\mathcal G_*^1
+\frac{\ep}{r^3u^{\frac12+\dec}}.
\]
The frame comparison
\[
\nab'\hot\nab'J^{(p)}
=
\nab\hot\nab J^{(p)}
+O(r^{-4})
+r^{-2}\dk^{\leq1}\Ga_b
\]
and \zcref{eq:relation-Gk-EEk} then yield
\[
|\DD'\hot\DD'J^{(p)}|
\lesssim
\frac{\ep}{r^3u^{\frac12+\dec}}
+\frac1{r^4}.
\]
\end{proof}

We are now ready to prove \zcref{Proposition:Identity.ell=1Div B}.

\begin{proof}[Proof of
  \zcref{Proposition:Identity.ell=1Div B}]

  Set
  \[
    \mathcal Q
    :=
    \left|
      \dk^{\leq1}
      \bigl(A,B,r^{-1}\Pc,r^{-2}\BF,r^{-2}\PFc\bigr)
    \right|,
    \qquad
    \mathcal A
    :=
    A-a(\Jk\hot B).
  \]

  Fix $p\in\{0,+,-\}$. Applying
\zcref{cor:e4derivativeofintegralonS} to the scalar function $h^{(p)}
  :=
  \frac{J^{(p)}}{\Si^K}\widetilde{\bm C}$,
  we obtain
  \begin{align*}
    e_4(h^{(p)})
    ={}&
      \int_{S(r,u)}
      \frac{
      e_4\left(J^{(p)}\widetilde{\bm C}
      \right)
      }{\Si^K}
      +
      \int_{S(r,u)}
      O\left(\frac{\ep}{u^{1+\dec}}\right)
      \frac{J^{(p)}}{\Si^K}\widetilde{\bm C}\\
    ={}&
      \int_{S(r,u)}
      \frac{J^{(p)}}{\Si^K}
      \nab_4\widetilde{\bm C}
      +\mathcal R_p\\
    ={}&
         \int_{S(r,u)}
         \frac{J^{(p)}}{\Si^K}
         \left(
         \nab_4-a\Re(\Jk)^b\nab_b
         \right)\widetilde{\bm C}
         +a\int_{S(r,u)}
         \frac{J^{(p)}}{\Si^K}
         \Re(\Jk)^b\nab_b\widetilde{\bm C}
         +\mathcal R_p,
  \end{align*}
  where we used $e_4(J^{(p)})=0$, and where
  \begin{align}
    |\mathcal R_p|
    &\lesssim
      \frac{\ep}{u^{1+\dec}}
      \int_{S(r,u)}
      \left|
      \frac{J^{(p)}}{\Si^K}\widetilde{\bm C}
      \right|
      \nonumber\\
    &\lesssim
      \frac{r^2\ep}{u^{1+\dec}}
      \left|
      \dk^{\leq1}
      \bigl(
      B,r^{-1}\Pc,r^{-1}A,r^{-2}\BF,r^{-2}\PFc
      \bigr)
      \right|\lesssim
      \frac{r^2\ep}{u^{\frac12+\dec}}\mathcal Q.
      \label{eq:center-mass-sphere-error}
  \end{align}
  In the last two inequalities we used $J^{(p)}=O(1)$,
  $\Si^K\simeq r^2$, the definition of
  $\widetilde{\bm C}$.

  Applying \zcref{LE:MAINPOINTWISE-ELL=1B},
  we obtain
  \begin{align*}
    e_4(h^{(p)})
    ={}&
         \frac{r^5}{2}
         \int_{S(r,u)}
         \frac{J^{(p)}}{\Si^K}
         \ov{\DD}'\c\ov{\DD}'\c\mathcal A
         +a\int_{S(r,u)}
         \frac{J^{(p)}}{\Si^K}
         \Re(\Jk)^b\nab_b\widetilde{\bm C}
         +\int_{S(r,u)}
         \frac{J^{(p)}}{\Si^K}\err
         +\mathcal R_p\\
    ={}&
         \frac{r^5}{2}
         \int_{S(r,u)}
         \frac{J^{(p)}}{\Si^K}
         \ov{\DD}'\c\ov{\DD}'\c\mathcal A
         +a\int_{S(r,u)}
         \frac{J^{(p)}}{\Si^K}
         \Re(\Jk)^b\nab_b\widetilde{\bm C}
         +\mathfrak R_p,
  \end{align*}
  since $J^{(p)}=O(1)$, $\Si^K\simeq r^2$, and therefore
  \begin{equation}
    |\mathfrak R_p| \leq \left|
      \int_{S(r,u)}
      \frac{J^{(p)}}{\Si^K}\err
    \right|+\mathcal R_p
    \lesssim
    \frac{r^2\ep}{u^{\frac12+\dec}}\mathcal Q
    +\mathcal E.
    \label{eq:center-mass-remainder}
  \end{equation}

  We first estimate the double-divergence term. Set
  \[
    I_p
    :=
    \frac{r^5}{2}
    \int_{S(r,u)}
    \frac{J^{(p)}}{\Si^K}
    \ov{\DD}'\c\ov{\DD}'\c\mathcal A.
  \]
  Since $\frac1{\Si^K}
  =
  \frac1{r^2}+O(r^{-4})$
  we have
  \[
    I_p
    =
    \frac{r^3}{2}
    \int_{S(r,u)}
    J^{(p)}
    \ov{\DD}'\c\ov{\DD}'\c\mathcal A
    +\operatorname{Err}_{p}^{\mathrm{weight}},
  \]
  where, after integrating by parts,
  \[
    \left|\operatorname{Err}_{p}^{\mathrm{weight}}\right|
    \lesssim\mathcal E.
  \]
  Integrating by parts twice gives
  \[
    I_p
    =
    \frac{r^3}{4}
    \int_{S(r,u)}
    \mathcal A\c
    \bigl(
    \ov{\DD}'\hot\ov{\DD}'J^{(p)}
    \bigr)
    +\operatorname{Err}_{p}^{\mathrm{weight}}.
  \]
  Consequently, since $|S(r,u)|\simeq r^2$ and $J^{(p)}$ is real,
  \begin{align*}
    |I_p|
    &\lesssim
      r^5
      \|\mathcal A\|_{L^\infty(S)}
      \|\DD'\hot\DD'J^{(p)}\|_{L^\infty(S)}
      +\mathcal E\\
    &\lesssim
      \left(
      \frac{\ep r^2}{u^{\frac12+\dec}}+r
      \right)
      \|\mathcal A\|_{L^\infty(S)}
      +\mathcal E,
  \end{align*}
  where in the last inequality we used
\zcref{PROP:CONTROLOFDDPRIMEHOTDDPRIMEJONMEXT}.
  Finally,
  \[
    \|\mathcal A\|_{L^\infty(S)}
    \lesssim\mathcal Q,
    \qquad
    r\|\mathcal A\|_{L^\infty(S)}
    \lesssim\mathcal E,
  \]
  and hence
  \begin{equation}
    |I_p|
    \lesssim
    \frac{r^2\ep}{u^{\frac12+\dec}}\mathcal Q
    +\mathcal E.
    \label{eq:center-mass-double-divergence}
  \end{equation}

  It remains to analyze the second term. The comparison between the two
  horizontal derivatives gives
  \[
    \nab
    =
    \nab'
    +O(r^{-1})\nab_3
    +O(r^{-2})\dk^{\leq1}
    +r^{-1}\Ga_b \c \dk^{\leq1}.
  \]
  Using this identity, integrating by parts with respect to $\nab'$, and
  then comparing $\div'$ with $\div$, we obtain
  \begin{align}
    &a\int_{S(r,u)}
      \frac{J^{(p)}}{\Si^K}
      \Re(\Jk)^b\nab_b\widetilde{\bm C}=
      -\frac{a}{r^2}
      \int_{S(r,u)}
      \Re(\Jk)^b\nab_bJ^{(p)}
      \,\widetilde{\bm C}
      +\mathfrak R_p.
      \label{eq:center-mass-drift}
  \end{align}
  Here we used
  \[
    \div\Re(\Jk)=r^{-1}\Ga_b,
    \qquad
    \nab_3\Jk
    =r^{-1}\Ga_b+O(r^{-1})\Jk,
  \]
  together with the corresponding estimates for
  $e_3(J^{(\pm)})$; all the resulting terms are bounded by
  \zcref{eq:center-mass-remainder}.

  Using, see Lemma 6.3.6 in \cite{klainermanKerrStabilitySmall2023}, that 
  \begin{align}\label{computationofRealpartofJknabJp}
    \begin{split}
      \Re(\Jk)^b\nab_b(J^{(0)})  = r^{-1}\Ga_b,\qquad
      \Re(\Jk)^b\nab_b(J^{(\pm)}) = \mp\frac{1}{r^2}J^{(\mp)}+O(r^{-4})+r^{-1}\Ga_b,
    \end{split}
  \end{align}
  we conclude that
  \begin{align*}
    a\int_{S(r,u)}
    \frac{J^{(0)}}{\Si^K}
    \Re(\Jk)^b\nab_b\widetilde{\bm C}
    =\mathfrak R_0,\qquad
    a\int_{S(r,u)}
    \frac{J^{(\pm)}}{\Si^K}
    \Re(\Jk)^b\nab_b\widetilde{\bm C}
    =
    \pm\frac{a}{r^2}h^{(\mp)}
    +\mathfrak R_\pm,
  \end{align*}
  where
  \begin{equation*}
    \left|\mathfrak R_{p}\right|
    \lesssim
    \frac{r^2\ep}{u^{\frac12+\dec}}\mathcal Q+\mathcal E,
    \qquad p=0,+,-.
  \end{equation*}

  Substituting these estimates and
  \zcref{eq:center-mass-double-divergence} into
  the above gives
  \begin{align*}
    |e_4(h^{(0)})|
    \lesssim
    \frac{r^2\ep}{u^{\frac12+\dec}}\mathcal Q+\mathcal E,\qquad
    \left|
    e_4(h^{(\pm)})
    \mp\frac{a}{r^2}h^{(\mp)}
    \right|
    \lesssim
    \frac{r^2\ep}{u^{\frac12+\dec}}\mathcal Q+\mathcal E,
  \end{align*}
  as desired.
\end{proof}

 \section{Conditional and unconditional $u^{-1-\dec}$ decay for some quantities}\label{sec:time-integrable-decay}

The goal of this section is to prove the following proposition, which
provides time-integrable estimates for most of the remaining geometric,
curvature, and electromagnetic quantities. 

\begin{proposition}
\label{Prop:estimatesforBPXhZcHc}
We have on $\Mext$, for every $3\leq k\leq N-19$, the following
estimates.

\smallskip
\noindent\emph{Estimates for the $\Gag$ quantities.}
We have
\begin{align}
\label{eq:Prop.estimatesforBPXhZcHc1}
\begin{split}
r|\dk^{\leq k+1}B|
+|\dk^{\leq k+1}(\BF,\Xh,\Zc)|
+r|\dk^{\leq k}\Pc|\lesssim{}&
\MextGaugeInvAss^{k+5}
+r^{-2}\mathcal G_0^{k+9}
+\frac{\mathscr E_*^N+\mathscr E_0^{k+8}}
       {r^2u^{1+\dec}},
\end{split}
\\
\label{eq:Prop-estimatesforBPXhZcHc-PFc}
\begin{split}
|\dk^{\leq k+1}\PFc|
\lesssim{}&
\MextGaugeInvAss^{k+6}
+r^{-2}\mathcal G_0^{k+8}
+\frac{\mathscr E_*^N+\mathscr E_0^{k+7}}
       {r^{1+\de}u^{1+\dec}}.
\end{split}
\end{align}
Moreover, their incoming derivatives satisfy
\begin{equation}
\label{eq:Prop.estimatesforBPXhZcHc2}
\begin{split}
&r\left(
 |\dk^{\leq k}\nab_3B|
 +|\dk^{\leq k-1}\nab_3\Pc|
\right)
+
|\dk^{\leq k}\nab_3(\BF,\Xh,\Zc,\PFc)|\\
&\qquad\lesssim
r^{-1}\MextGaugeInvAss^{k+6}
+r^{-2}\mathcal G_0^{k+9}
+\frac{\mathscr E_*^N+\mathscr E_0^{k+8}}
       {r^2u^{1+\dec}}.
\end{split}
\end{equation}

\smallskip
\noindent\emph{Estimates for the $\Gab$ quantities.}
We have
\begin{align}
\label{eq:Prop-estimatesforBPXhZcHc-BBF}
|\dk^{\leq k}\BBF|
\lesssim{}&
r^{-1}\mathcal G_0^{k+8}
+\frac{\mathscr E_*^N+\mathscr E_0^{k+7}}
       {ru^{1+\dec}},
\\
\label{eq:Prop-estimatesforBPXhZcHc-H-DDcosth}
\begin{split}
|\dk^{\leq k+1}\Hc|
+|\dk^{\leq k+1}\widecheck{\DD\cos\th}|\lesssim{}&
\MextGaugeInvAss^{k+5}
+r^{-1}\mathcal G_0^{k+9}
+\frac{\mathscr E_*^N+\mathscr E_0^{k+8}}
       {ru^{1+\dec}}.
\end{split}
\end{align}
\end{proposition}

The corresponding estimates at lower regularity, $0\leq k\leq2$,
follow from the case $k=3$ by monotonicity of the norms in the
regularity index.


To organize the proof, we introduce the collection
\[
\ImprovedQty
\vcentcolon=
\left\{
\Xh,
\Zc,
r\Pc,
rB,
\PFc,
\BF
\right\}.
\]

The proof of
\zcref{Prop:estimatesforBPXhZcHc} is divided into the
following steps.

\begin{enumerate}
\item
We first estimate the relevant first and second $\T$-derivatives of
the quantities in $\ImprovedQty$; see
\zcref{sec:control-Lieb-T}. More precisely, we control
$\Lieb_\T\Xh$, the first $\T$-derivatives of
$B,\BF,\Pc,\PFc,\Zc$, and the second $\T$-derivatives needed later in
the argument. These estimates are obtained by commuting the
corresponding $\nab_4$ transport equations with $\Lieb_\T$ and
integrating backward from $\Sigma_*$. They will subsequently be used
to control the errors arising from changes of frame and to recover
$\nab_3$ derivatives through the relation between $\Lieb_\T$ and
$\nab_3$.

\item
We next derive elliptic identities on the spheres for
$\Xh$, $B$, $\PFc$, and $\Pc$. Combining these identities with the
Hodge estimates gives angular control of the quantities in
$\ImprovedQty$. At this stage the resulting estimates remain
conditional on the three quantities
\[
(\ov\DD\c B)_{\ell=1},
\qquad
(\PFc)_{\ell=0},
\qquad
\BBF.
\]
Here $(\ov\DD\c B)_{\ell=1}$ is the center-of-mass mode,
$(\PFc)_{\ell=0}$ is the charge mode, and $\BBF$ is the incoming
electromagnetic radiation component.

\item
Using the relevant null structure, Maxwell, and Bianchi equations, we
then upgrade the angular estimates to estimates involving all derivatives. In particular, the $\nab_4$ derivatives are
controlled directly by the outgoing transport equations, while the
$\nab_3$ derivatives are recovered from the previously established
$\Lieb_\T$ estimates. This gives the estimates for
$\ImprovedQty$, $\Hc$, and $\widecheck{\DD\cos\th}$, still conditional
on the three quantities displayed above.

\item
It remains to remove this conditional dependence. We first use the
$\nab_4$ transport equations for $\PFc$ and $\BBF$ to control the
charge mode $(\PFc)_{\ell=0}$ and the incoming radiation $\BBF$ in
terms of the center-of-mass mode $(\ov\DD\c B)_{\ell=1}$. We then
derive a coupled transport system for the three $\ell=1$ components
of the renormalized center-of-mass quantity. Substitution of the
charge and radiation estimates produces an integral inequality with
kernel $r^{-3}$, which is closed by the backward Gronwall inequality
of \zcref{lemma:gronwall}. Substituting the resulting
center-of-mass estimate into the preceding conditional bounds
completes the proof of
\zcref{Prop:estimatesforBPXhZcHc}.
\end{enumerate}


\subsection{Estimates for \texorpdfstring{$\Lieb_\T$}{} derivatives of \texorpdfstring{$\ImprovedQty$}{} quantities}\label{sec:control-Lieb-T}


Here we obtain decay for $\Lieb_\T$ derivatives of the quantities in $\ImprovedQty$. Even though such quantities have transport equations which can not be directly integrated, some of their $\Lieb_\T$ commuted version can be integrated. Combining with elliptic estimates, this recovers control of the $\Lieb_\T$ derivatives of  $\ImprovedQty$.

\subsubsection{Estimates for
\texorpdfstring{$\Lieb_\T\Xh$, $\Lieb_\T^2\BF$ and
$\Lieb_\T^2B$}{commuted quantities}}

We first estimate the $\T$-derivatives that satisfy directly
integrable transport equations.

\begin{lemma}
\label{lem:LieT-X-B-BF}
For $2\leq k\leq N-12$, we have
\begin{align}
r^2\|\Lieb_\T\Xh\|_{\infty,k-1}
+r^3\|\Lieb_\T^2\BF\|_{\infty,k-2}
&\lesssim
\mathcal G_0^k
+\frac{\mathscr E_*^N+\mathscr E_0^k}{u^{1+\dec}},
\label{eq:bound-LL-2-BF}\\
r^4\|\Lieb_\T^2B\|_{\infty,k-2}
&\lesssim
\mathcal G_0^{k+1}
+\frac{\mathscr E_*^N+\mathscr E_0^k}{u^{1+\dec}}.
\label{eq:bound-LL-2-B}
\end{align}
\end{lemma}

\begin{proof}

Commuting \zcref{eq:nab4:Xh} once with $\Lieb_\T$, using
\zcref{Lemma:commLieb_Tnab-simb}, gives
\[
\nab_4\Lieb_\T\Xh
+\Re\left(\frac2q\right)\Lieb_\T\Xh
=F_X,
\qquad
F_X:=-\Lieb_\T A+\dk^{\leq1}(\Ga_g\c\Ga_g).
\]
Similarly, commuting \zcref{eq:M4:remarkable-transport} twice gives
\[
\nab_4\Lieb_\T^2\BF
+\frac3{\bar q}\Lieb_\T^2\BF
=F_F,
\qquad
F_F:=
\Lieb_\T^2\mathfrak X
+\dk^{\leq2}(\Ga_g\c\BF).
\]

To obtain the equation for $\Lieb_\T^2B$, we first combine
\zcref{eq:M4:linearized-eqns:nab4-B} with
\zcref{eq:M4:remarkable-transport}:
\begin{equation}
\nab_4B+\frac4{\bar q}B
=
\frac12\overline{\DD}\c A
+\frac{aq}{2|q|^2}\overline{\Jk}\c A
+\frac{Q}{q^2}\mathfrak X
-\frac{3Q}{q^2\bar q}\BF
+\Ga_g\c(A,B,r^{-1}\BF).
\label{eq:modified-nab-4-B}
\end{equation}
Commuting this equation twice with $\Lieb_\T$ yields
\[
\nab_4\Lieb_\T^2B+\frac4{\bar q}\Lieb_\T^2B=F_B,
\]
where, schematically,
\[
\begin{aligned}
F_B
={}&
\frac12\overline{\DD}\c\Lieb_\T^2A
+O(r^{-2})\Lieb_\T^2(A,\mathfrak X)
+O(r^{-3})\Lieb_\T^2\BF
+\dk^{\leq2}\bigl(\Ga_g\c(A,B,r^{-1}\BF)\bigr).
\end{aligned}
\]

Applying \zcref{Lemma:TransportMext} to the preceding three
equations gives
\begin{align*}
r^2\|\Lieb_\T\Xh\|_{\infty,k-1}(u,r)
&\lesssim
r_*^2\|\Lieb_\T\Xh\|_{\infty,k-1}(u,r_*)
+\int_r^{r_*}\lambda^2
\|F_X\|_{\infty,k-1}(u,\lambda)\,d\lambda,\\
r^3\|\Lieb_\T^2\BF\|_{\infty,k-2}(u,r)
&\lesssim
r_*^3\|\Lieb_\T^2\BF\|_{\infty,k-2}(u,r_*)
+\int_r^{r_*}\lambda^3
\|F_F\|_{\infty,k-2}(u,\lambda)\,d\lambda,\\
r^4\|\Lieb_\T^2B\|_{\infty,k-2}(u,r)
&\lesssim
r_*^4\|\Lieb_\T^2B\|_{\infty,k-2}(u,r_*)
+\int_r^{r_*}\lambda^4
\|F_B\|_{\infty,k-2}(u,\lambda)\,d\lambda.
\end{align*}

For the first boundary term, we use
\zcref{eq:Leib_T-nab_3U:immediateconsequences, eq:control-nab-3-Gag, eq:relation-Gk-EEk}.
For the other two, we use \zcref{eq:improved-lieb-2-b-bf}.
We obtain, for $2\leq k\leq N-12$,
\begin{align*}
&r_*^2\|\Lieb_\T\Xh\|_{\infty,k-1}(u,r_*)
+r_*^3\|\Lieb_\T^2\BF\|_{\infty,k-2}(u,r_*)
+r_*^4\|\Lieb_\T^2B\|_{\infty,k-2}(u,r_*)
\lesssim
\frac{\mathscr E_*^N}{u^{1+\dec}}.
\end{align*}

To estimate the integrals of the source terms, 
we use the identities
\zcref{eq:Leib_T-nab_3U:immediateconsequences}.
The definition of $\MextGaugeInvAss^k$, the bootstrap assumptions,
and the estimate \zcref{Ref1-smallk:B} then give
\begin{align*}
\int_r^{r_*}\lambda^2
\|F_X\|_{\infty,k-1}\,d\lambda
&\lesssim
\int_r^{r_*}\MextGaugeInvAss^k(u,\lambda)\,d\lambda
+\frac{\mathscr E_0^k}{ru^{1+2\dec}}\lesssim
\mathcal G_0^k(u,r)
+\frac{\mathscr E_0^k}{ru^{1+2\dec}},
\\
\int_r^{r_*}\lambda^3
\|F_F\|_{\infty,k-2}\,d\lambda
&\lesssim
\int_r^{r_*}\MextGaugeInvAss^k(u,\lambda)\,d\lambda
+\frac{\mathscr E_0^k}{u^{1+\dec}}\lesssim
\mathcal G_0^k(u,r)
+\frac{\mathscr E_0^k}{u^{1+\dec}}.
\end{align*}
Combining these inequalities with the corresponding boundary
estimates proves \zcref{eq:bound-LL-2-BF}.

It remains to estimate $F_B$. Using the same identities, the
definition of $\MextGaugeInvAss^{k+1}$, and
\zcref{eq:bound-LL-2-BF}, we obtain
\begin{align*}
\int_r^{r_*}\lambda^4
\|F_B\|_{\infty,k-2}\,d\lambda
\lesssim{}&
\int_r^{r_*}\MextGaugeInvAss^{k+1}(u,\lambda)\,d\lambda+
\int_r^{r_*}\left(
\lambda^{-2}\mathcal G_0^k(u,\lambda)
+\frac{\mathscr E_*^N+\mathscr E_0^k}
{\lambda^2u^{1+\dec}}
\right)d\lambda\\
&+
\int_r^{r_*}
\frac{\ep^2}{\lambda^{1+\dec}u^{1+\dec}}\,d\lambda
+\frac{\mathscr E_0^k}{u^{1+\dec}}\\
\lesssim{}&
\mathcal G_0^{k+1}(u,r)
+\mathcal G_{-2}^k(u,r)
+\frac{\mathscr E_*^N+\mathscr E_0^k}
{u^{1+\dec}}.
\end{align*}
Since $r\geq r_0\geq1$,
\[
\mathcal G_{-2}^k(u,r)
\lesssim
\mathcal G_0^k(u,r)
\leq
\mathcal G_0^{k+1}(u,r).
\]
Together with the boundary estimate for $\Lieb_\T^2B$, this proves
\zcref{eq:bound-LL-2-B} and completes the proof.
\end{proof}

\subsubsection{Estimates for $\Lieb_\T\BF$ and $\Lieb_\T B$}

We next combine elliptic estimates on the spheres with transport along
$e_4$ to control $\Lieb_\T B$ and $\Lieb_\T\BF$.

\begin{lemma}
\label{lemma:M4:LieT-B-and-BF-estimate}
For $1\leq k\leq N-15$, we have
\begin{align}
\|\Lieb_\T B\|_{\infty,k}(u,r)
\lesssim{}&
r^{-3}\MextGaugeInvAss^{k+3}
+r^{-4}\mathcal G_0^{k+4}
+\frac{\mathscr E_*^N+\mathscr E_0^{k+3}}
{r^4u^{1+\dec}},
\label{eq:M4:LieT-B-improvement}\\
\|\Lieb_\T\BF\|_{\infty,k}(u,r)
\lesssim{}&
r^{-1}\MextGaugeInvAss^{k+3}
+r^{-3}\mathcal G_0^{k+4}
+\frac{\mathscr E_*^N+\mathscr E_0^{k+3}}
{r^{2+\delta}u^{1+\dec}}.
\label{eq:LieT-BF-improv}
\end{align}
By monotonicity of the norms, the estimates at $k=1$ also imply
\begin{align*}
\|\Lieb_\T B\|_{\infty,0}
&\lesssim
r^{-3}\MextGaugeInvAss^4
+r^{-4}\mathcal G_0^5
+\frac{\mathscr E_*^N+\mathscr E_0^4}
{r^4u^{1+\dec}},\\
\|\Lieb_\T\BF\|_{\infty,0}
&\lesssim
r^{-1}\MextGaugeInvAss^4
+r^{-3}\mathcal G_0^5
+\frac{\mathscr E_*^N+\mathscr E_0^4}
{r^{2+\delta_r}u^{1+\dec}}.
\end{align*}
\end{lemma}

\begin{proof}
We divide the proof into four steps.

\paragraph{Step 1: Relating $\Lieb_\T\BF$ and $\Lieb_\T B$.}

Recall from \zcref{eq:definition-mathfrak-B} that
\[
\mathfrak B=2\PF B-3\ov P\,\BF.
\]
Commuting this identity with $\Lieb_\T$, using the asymptotics of
$P$ and $\PF$, we
obtain schematically
\[
\Lieb_\T\mathfrak B
=O(r^{-2})\Lieb_\T B+O(r^{-3})\Lieb_\T\BF
+\dk^{\leq1}\bigl(\Ga_g\c(B,r^{-1}\BF)\bigr).
\]
Consequently, applying
\zcref{eq:Leib_T-nab_3U:immediateconsequences} to $\mathfrak B$, and using the definition of $\MextGaugeInvAss^k$ and the
bootstrap assumptions \zcref{Ref1-smallk:B}, we have
\begin{equation*}
\|\Lieb_\T\BF\|_{\infty,k}
\lesssim
r\|\Lieb_\T B\|_{\infty,k}
+r^{-1}\MextGaugeInvAss^k
+\frac{\mathscr E_0^{k+1}}
{r^{2+\delta}u^{1+\dec}}.
\end{equation*}
It therefore remains to estimate $\Lieb_\T B$.

\paragraph{Step 2: Elliptic reduction to the $\ell=1$ divergence.}

Commuting \zcref{eq:bianchi:nab-3-A} with $\Lieb_\T$ and using
\zcref{Lemma:commLieb_Tnab-simb}, we obtain
\begin{align*}
\DD\hot\Lieb_\T B
={}&O(r^{-2})\Lieb_\T B
+O(r^{-3})\dkb^{\leq1}\Lieb_\T\BF
+2\nab_3^2A
+O(r^{-1})\dk^{\leq1}\nab_3A\\
&+O(r^{-2})\dk^{\leq1}A
+O(r^{-3})\Lieb_\T\Xh
+\dk^{\leq2}(\Ga_g\c\Gag).
\end{align*}
Using Step~1 and the comparison between the horizontal structures in \zcref{lem:frame-derivative-comparison},
this becomes
\begin{align*}
\DD'\hot\Lieb_\T B
={}&O(r^{-1})\Lieb_\T^2B
+O(r^{-2})(\dkb')^{\leq1}\Lieb_\T B
+\nab_3^2A
+O(r^{-1})\dk^{\leq1}\nab_3A\\
&+O(r^{-2})\dk^{\leq1}A
+O(r^{-3})\Lieb_\T\Xh
+\dk^{\leq2}(\Ga_g\c\Gag)
+r^{-4}\MextGaugeInvAss^1
+\frac{\mathscr E_0^2}{r^{5+\delta}u^{1+\dec}}.
\end{align*}

To estimate $k$ angular derivatives in $L^\infty(S)$, we apply the
Hodge estimate \zcref{eq:Hodge-estimateDDs_2:1-form:ell=1} one order higher and control $k+2$ angular derivatives
in $L^2(S)$. Using \zcref{eq:bound-LL-2-BF, eq:bound-LL-2-B}, the definition of
$\MextGaugeInvAss^{k+3}$, and the bootstrap assumptions, we obtain
\begin{align*}
\|(\dkb')^{\leq k+2}\Lieb_\T B\|_{L^2(S)}
\lesssim{}&
O(r^{-1})\|(\dkb')^{\leq k+2}\Lieb_\T B\|_{L^2(S)}
+r^2\left|(\ov{\DD'}\c\Lieb_\T B)_{\ell=1}\right|\\
&+r^{-2}\MextGaugeInvAss^{k+3}
+r^{-4}\mathcal G_0^{k+4}
+\frac{\mathscr E_*^N+\mathscr E_0^{k+3}}
{r^3u^{1+\dec}}.
\end{align*}
For $r_0$ sufficiently large, the first term on the right is absorbed
into the left. The comparison of $\dkb'$ with $\dkb$ of  \zcref{lem:frame-derivative-comparison}, followed by the
scale-invariant Sobolev inequality on $S(u,r)$, then gives
\begin{equation*}
\|\dkb^{\leq k}\Lieb_\T B\|_{L^\infty(S)}
\lesssim
r\left|(\ov\DD\c\Lieb_\T B)_{\ell=1}\right|
+r^{-3}\MextGaugeInvAss^{k+3}
+r^{-5}\mathcal G_0^{k+4}
+\frac{\mathscr E_*^N+\mathscr E_0^{k+3}}
{r^4u^{1+\dec}}.
\end{equation*}

\paragraph{Step 3: Transport of the $\ell=1$ divergence.}

For $p=0,+,-$, set
\[
I_p(u,r)
:=\int_{S(u,r)}
\frac{J^{(p)}}{\Si^K}\,
\ov q\,\ov\DD\c\bigl(\ov q^{4}\Lieb_\T B\bigr).
\]
Commuting \zcref{eq:modified-nab-4-B} with $\Lieb_\T$ yields
\begin{align*}
  \nab_4\Lieb_\T B+\frac4{\ov q}\Lieb_\T B
  ={}&\frac12\ov\DD\c\Lieb_\T A
       +\frac{aq}{2|q|^2}\ov\Jk\c\Lieb_\T A
       +\frac Q{q^2}\Lieb_\T\mathfrak X
       -\frac{3Q}{q^2\ov q}\Lieb_\T\BF
       +\dk^{\leq1}\bigl(\Ga_g\c(A,B,r^{-1}\BF)\bigr).
\end{align*}
Multiplying by $\ov q^4$ and using $e_4(q)=1$, we first rewrite this
as
\begin{align*}
  \nab_4\bigl(\ov q^4\Lieb_\T B\bigr)
  ={}&\frac{\ov q^4}{2}\ov\DD\c\Lieb_\T A
       +O(r^2)\nab_3(A,\mathfrak X)
       +O(r)\dk^{\leq1}(A,\mathfrak X)\\
     &+O(r)\Lieb_\T\BF
       +r^4\dk^{\leq1}
       \bigl(\Ga_g\c(A,B,r^{-1}\BF)\bigr).
\end{align*}
Commuting with $\ov q\,\ov\DD$, and using $e_4(J^{(p)})=0$, gives
\begin{align*}
  \nab_4\left[
  \ov q\,\ov\DD\c
  \bigl(\ov q^4\Lieb_\T B\bigr)J^{(p)}
  \right]={}& O(r^2)\dkb^{\leq1}\Lieb_\T B
              + \frac{r^5}{2}
              \bigl(\ov\DD\c\ov\DD\c\Lieb_\T A\bigr)J^{(p)}
              +O(r^2)\dkb^{\leq1}\nab_3(A,\mathfrak X)\\
            &+O(r)\dk^{\leq2}(A,\mathfrak X)
              +O(r)\dk^{\leq1}\Lieb_\T\BF
              +r^4\dk^{\leq2}
              \bigl(\Ga_g\c(A,B,r^{-1}\BF)\bigr).
\end{align*}

\zcref{cor:e4derivativeofintegralonS} therefore yields
\begin{align*}
e_4I_p
={}&\int_{S(u,r)}\frac{J^{(p)}}{\Si^K}
\nab_4\left[
\ov q\,\ov\DD\c
\bigl(\ov q^4\Lieb_\T B\bigr)
\right]+\mathcal R_p,
\end{align*}
where the error in differentiating the sphere integral is itself
integrated over $S(u,r)$ and satisfies
\begin{equation*}
|\mathcal R_p|
\lesssim
\frac{\ep}{u^{1+\dec}}
\int_{S(u,r)}\frac1{\Si^K}
\left|
\ov q\,\ov\DD\c
\bigl(\ov q^4\Lieb_\T B\bigr)
\right|
\lesssim
\frac{r^2\ep}{u^{1+\dec}}
\|\dkb^{\leq1}\Lieb_\T B\|_{L^\infty(S)}.
\end{equation*}

It remains to treat the double-divergence term. Using $\Si^K=r^2+O(1)$, comparing $\DD$ with $\DD'$, and
integrating by parts twice, we obtain
\begin{align*}
\frac{r^5}{2}
\int_{S(u,r)}\frac{J^{(p)}}{\Si^K}
\ov\DD\c\ov\DD\c\Lieb_\T A={}&
\frac{r^3}{2}
\int_{S(u,r)}
\Lieb_\T A\c
\bigl(\ov{\DD'}\hot\ov{\DD'}J^{(p)}\bigr)\\
&+
O(r^3)\|\dk^{\leq1}\nab_3^2A\|_{L^\infty(S)}
+O(r^2)\|\dk^{\leq2}\nab_3A\|_{L^\infty(S)}
+O(r)\|\dk^{\leq3}A\|_{L^\infty(S)}\\
&+
O(r^4)
\left\|
\dk^{\leq3}\bigl(\Ga_g\c(A,\nab_3A)\bigr)
\right\|_{L^\infty(S)}.
\end{align*}
\zcref{PROP:CONTROLOFDDPRIMEHOTDDPRIMEJONMEXT}
implies
\begin{equation*}
\left|
\frac{r^3}{2}
\int_{S(u,r)}
\Lieb_\T A\c
\bigl(\ov{\DD'}\hot\ov{\DD'}J^{(p)}\bigr)
\right|
\lesssim
\left(
\frac{\ep r^2}{u^{\frac12+\dec}}+r
\right)
\|\Lieb_\T A\|_{L^\infty(S)}.
\end{equation*}
Collecting the preceding identities, including the errors produced by
the comparison of $\DD$ and $\DD'$, gives
\begin{align*}
|e_4I_p|
\lesssim{}&
r^2\|\dk^{\leq1}\Lieb_\T B\|_{L^\infty(S)}
+r^3\|\dk^{\leq1}\nab_3^2A\|_{L^\infty(S)}\\
&+r^2\|\dk^{\leq2}\nab_3(A,\mathfrak X)\|_{L^\infty(S)}
+r\|\dk^{\leq3}(A,\mathfrak X)\|_{L^\infty(S)}\\
&+r\|\dk^{\leq1}\Lieb_\T\BF\|_{L^\infty(S)}
+\frac{\ep r^2}{u^{\frac12+\dec}}
 \|\Lieb_\T A\|_{L^\infty(S)}\\
&+r^4\left\|
\dk^{\leq3}\bigl(\Ga_g\c(A,B,r^{-1}\BF)\bigr)
\right\|_{L^\infty(S)}.
\end{align*}
Finally, Step~1, the definition of $\MextGaugeInvAss^3$, and the
bootstrap assumptions imply
\begin{equation*}
|e_4I_p|
\lesssim
r^2\|\dk^{\leq1}\Lieb_\T B\|_{L^\infty(S)}
+\MextGaugeInvAss^3
+\frac{\mathscr E_0^3}
{r^{1+\delta}u^{1+\dec}}.
\end{equation*}

On the other hand, the definition of $I_p$ gives
\begin{equation*}
I_p
=r^5(\ov\DD\c\Lieb_\T B)_{\ell=1,p}
+O(r^3)\dkb^{\leq1}\Lieb_\T B.
\end{equation*}
Applying the estimate of Step~2 with $k=1$ and absorbing the resulting
$O(r^{-1})\|\dkb^{\leq1}\Lieb_\T B\|_{L^\infty}$ term, we find
\begin{equation*}
r^2\|\dkb^{\leq1}\Lieb_\T B\|_{L^\infty(S)}
\lesssim
r^{-2}|I_p|
+r^{-1}\MextGaugeInvAss^4
+r^{-3}\mathcal G_0^5
+\frac{\mathscr E_*^N+\mathscr E_0^4}
{r^2u^{1+\dec}}.
\end{equation*}
Consequently,
\begin{equation*}
|e_4I_p|
\lesssim
r^{-2}|I_p|
+\MextGaugeInvAss^4
+r^{-2}\mathcal G_0^5
+\frac{\mathscr E_*^N+\mathscr E_0^4}
{r^{1+\delta}u^{1+\dec}}.
\end{equation*}
Integrating backward from $r_*(u)$ to $r$ and applying the backward
Gronwall inequality, we obtain
\begin{equation*}
|I_p(u,r)|
\lesssim
|I_p(u,r_*)|
+\mathcal G_0^5(u,r)
+\frac{\mathscr E_*^N+\mathscr E_0^4}{u^{1+\dec}}.
\end{equation*}
At the terminal sphere, Proposition
\ref{prop:improvedesitmatesfortemporalframeofMextonSigmastar} gives
\[
|I_p(u,r_*)|
\lesssim
r_*(u)\mathcal G_*^2(u)
+\frac{\mathscr E_*^N}{u^{1+\dec}}.
\]
By \eqref{eq:relation-Gk-EEk}, the first term on the right is bounded
by the second. We therefore conclude that
\begin{equation*}
\left|(\ov\DD\c\Lieb_\T B)_{\ell=1}\right|
\lesssim
r^{-2}\|\dkb^{\leq1}\Lieb_\T B\|_{L^\infty(S)}
+r^{-5}\mathcal G_0^5
+\frac{\mathscr E_*^N+\mathscr E_0^4}
{r^5u^{1+\dec}}.
\end{equation*}

\paragraph{Step 4: Conclusion.}

Substituting the preceding $\ell=1$ estimate into the elliptic bound
of Step~2 gives, for $1\leq k\leq N-15$,
\begin{align*}
\|\dkb^{\leq k}\Lieb_\T B\|_{L^\infty(S)}
\lesssim{}&
r^{-1}\|\dkb^{\leq1}\Lieb_\T B\|_{L^\infty(S)}
+r^{-3}\MextGaugeInvAss^{k+3}+r^{-4}\mathcal G_0^{k+4}
+\frac{\mathscr E_*^N+\mathscr E_0^{k+3}}
{r^4u^{1+\dec}}.
\end{align*}
Since $k\geq1$ and $r\geq r_0$, the first term on the right is
absorbed for $r_0$ sufficiently large. The estimate for
$\Lieb_\T^2B$ in \eqref{eq:bound-LL-2-B}, together with the commuted
transport equation above, supplies the $\Lieb_\T$- and $\nab_4$-
derivatives. Since $e_3$ is spanned by $\T,e_4,e_1,e_2$, this proves
\eqref{eq:M4:LieT-B-improvement}.

Finally, Step~1 and \eqref{eq:M4:LieT-B-improvement} imply
\begin{align*}
\|\Lieb_\T\BF\|_{\infty,k}
\lesssim{}&
r^{-1}\MextGaugeInvAss^{k+3}
+r^{-3}\mathcal G_0^{k+4}
+\frac{\mathscr E_*^N+\mathscr E_0^{k+3}}
{r^{2+\delta}u^{1+\dec}},
\end{align*}
which is \eqref{eq:LieT-BF-improv}.
\end{proof}

\subsubsection{Estimates for the remaining quantities}

We conclude by estimating the Lie derivatives of the remaining
quantities $\PFc$, $\Pc$, and $\Zc$.

\begin{lemma}
For $1\leq k\leq N-15$, we have
\begin{align}
r^2\|\Lieb_\T\PFc\|_{\infty,k-1}
+r^3\|\Lieb_\T\Pc\|_{\infty,k-1}
\lesssim{}&
\mathcal G_0^{k+4}
+\frac{\mathscr E_*^N+\mathscr E_0^{k+3}}
{u^{1+\dec}}.
\label{eq:M4:LiebT-P-PF-estimate}
\end{align}
Moreover, for $1\leq k\leq N-14$,
\begin{align}
r^2\|\Lieb_\T\Zc\|_{\infty,k-1}
\lesssim{}&
\mathcal G_0^{k+3}
+\frac{\mathscr E_*^N+\mathscr E_0^{k+2}}
{u^{1+\dec}}.
\label{eq:M4:LiebT-Z-estimate}
\end{align}
\end{lemma}

\begin{proof}
We first record the three commuted transport equations. Commuting
\eqref{eq:linearized-eqns:nab4-PFc},
\eqref{eq:M4:linearized-eqns:nab4-P}, and
\eqref{eq:nab4:Zc} with $\Lieb_\T$, and using
Lemma~\ref{Lemma:commLieb_Tnab-simb}, gives
\begin{align*}
  \nab_4\Lieb_\T\PFc
  +\frac2{\ov q}\Lieb_\T\PFc
  ={}&F_{\PFc},\\
  \nab_4\Lieb_\T\Pc
  +\frac3q\Lieb_\T\Pc
  ={}&F_{\Pc},\\
  \nab_4\Lieb_\T\Zc
  +\frac2q\Lieb_\T\Zc
  ={}&F_{\Zc},
\end{align*}
where
\begin{align*}
F_{\PFc}
:={}&
\frac12\ov\DD\c\Lieb_\T\BF
+O(r^{-2})\dk^{\leq1}\trXc
+\dk^{\leq1}(\Ga_g\c\Gag),\\
F_{\Pc}
:={}&
\frac12\DD\c\Lieb_\T\ov B
+\frac12\frac Q{\ov q^2}
 \DD\c\Lieb_\T\ov\BF
+O(r^{-2})\Lieb_\T\ov B
+O(r^{-4})\Lieb_\T\BF\\
&+O(r^{-3})\Lieb_\T\PFc
+O(r^{-3})\dk^{\leq1}\trXc
+r^{-1}\dk^{\leq1}(\Ga_g\c\Ga_g)
+\dk^{\leq1}(\Ga_b\c A),\\
F_{\Zc}
:={}&
O(r^{-2})\Lieb_\T\Xh
+\Lieb_\T B
+O(r^{-2})\dk^{\leq1}\trXc
+O(r^{-2})\Lieb_\T\BF
+\dk^{\leq1}(\Ga_g\c\Ga_g).
\end{align*}

Applying Lemma~\ref{Lemma:TransportMext} to the three equations at
fixed $u$, we obtain
\begin{align*}
r^2\|\Lieb_\T\PFc\|_{\infty,k-1}(u,r)
\lesssim{}&
r_*^2\|\Lieb_\T\PFc\|_{\infty,k-1}(u,r_*)
+\int_r^{r_*}\lambda^2
 \|F_{\PFc}\|_{\infty,k-1}(u,\lambda)\,d\lambda,\\
r^3\|\Lieb_\T\Pc\|_{\infty,k-1}(u,r)
\lesssim{}&
r_*^3\|\Lieb_\T\Pc\|_{\infty,k-1}(u,r_*)
+\int_r^{r_*}\lambda^3
 \|F_{\Pc}\|_{\infty,k-1}(u,\lambda)\,d\lambda,\\
r^2\|\Lieb_\T\Zc\|_{\infty,k-1}(u,r)
\lesssim{}&
r_*^2\|\Lieb_\T\Zc\|_{\infty,k-1}(u,r_*)
+\int_r^{r_*}\lambda^2
 \|F_{\Zc}\|_{\infty,k-1}(u,\lambda)\,d\lambda.
\end{align*}
By Proposition
\ref{prop:improvedesitmatesfortemporalframeofMextonSigmastar} and
\eqref{eq:Leib_T-nab_3U:immediateconsequences}, the three boundary
terms satisfy
\begin{equation*}
r_*^2\|\Lieb_\T\PFc\|_{\infty,k-1}(u,r_*)
+r_*^3\|\Lieb_\T\Pc\|_{\infty,k-1}(u,r_*)
+r_*^2\|\Lieb_\T\Zc\|_{\infty,k-1}(u,r_*)
\lesssim
\frac{\mathscr E_*^N}{u^{1+\dec}}.
\end{equation*}

It remains to estimate the source integrals. First,
\eqref{eq:LieT-BF-improv}, the estimate for $\trXc$ from
Lemma~\ref{lemma:firstcontroloftrXbcinMext}, and the bootstrap
assumptions give
\begin{align*}
\lambda^2\|F_{\PFc}\|_{\infty,k-1}
\lesssim{}&
\MextGaugeInvAss^{k+3}(u,\lambda)
+\lambda^{-2}\mathcal G_0^{k+4}(u,\lambda)+\frac{\mathscr E_*^N+\mathscr E_0^{k+3}}
{\lambda^{1+\delta}u^{1+\dec}}.
\end{align*}
Consequently, using the definition of $\mathcal G_0$ and
\eqref{eq:bound-lambda-2-G-p},
\begin{equation*}
\int_r^{r_*}\lambda^2
\|F_{\PFc}\|_{\infty,k-1}\,d\lambda
\lesssim
\mathcal G_0^{k+4}
+\frac{\mathscr E_*^N+\mathscr E_0^{k+3}}
{u^{1+\dec}}.
\end{equation*}
Together with the boundary estimate, this proves
 the estimate for $\Lieb_\T\PFc$.

We next use \zcref{eq:M4:LieT-B-improvement, eq:LieT-BF-improv}, and the estimate just obtained for
$\Lieb_\T\PFc$. The definition of $F_{\Pc}$ and the bootstrap
assumptions imply
\begin{align*}
\lambda^3\|F_{\Pc}\|_{\infty,k-1}
\lesssim{}&
\lambda^{-1}\MextGaugeInvAss^{k+3}(u,\lambda)
+\lambda^{-2}\mathcal G_0^{k+4}(u,\lambda)+\frac{\mathscr E_*^N+\mathscr E_0^{k+3}}
{\lambda^{1+\delta}u^{1+\dec}}.
\end{align*}
Therefore,
\begin{equation*}
\int_r^{r_*}\lambda^3
\|F_{\Pc}\|_{\infty,k-1}\,d\lambda
\lesssim
\mathcal G_{-1}^{k+3}
+\mathcal G_0^{k+4}
+\frac{\mathscr E_*^N+\mathscr E_0^{k+3}}
{u^{1+\dec}}.
\end{equation*}
Using \zcref{eq:comparison-Gp-Gq} to bound $\mathcal G _{-1}^{k+3} \leq r^{-1} \mathcal{G}_0^{k+3}$, we prove the estimate for $\Lieb_\T\Pc$.

Finally, \zcref{eq:bound-LL-2-BF,eq:M4:LieT-B-improvement,eq:LieT-BF-improv}, and the bootstrap assumptions yield
\begin{align*}
\lambda^2\|F_{\Zc}\|_{\infty,k-1}
\lesssim{}&
\lambda^{-1}\MextGaugeInvAss^{k+2}(u,\lambda)
+\lambda^{-2}\mathcal G_0^{k+3}(u,\lambda)+\frac{\mathscr E_*^N+\mathscr E_0^{k+2}}
{\lambda^{1+\delta}u^{1+\dec}}.
\end{align*}
Hence
\begin{equation*}
\int_r^{r_*}\lambda^2
\|F_{\Zc}\|_{\infty,k-1}\,d\lambda
\lesssim
\mathcal G_{-1}^{k+2}
+\mathcal G_0^{k+3}
+\frac{\mathscr E_*^N+\mathscr E_0^{k+2}}
{u^{1+\dec}}.
\end{equation*}
Together with the boundary estimate, this proves
 the estimate for $\Lieb_\T\Zc$, and concludes the proof.
\end{proof}

\subsection{Conditional estimates of \texorpdfstring{$\ImprovedQty$, $\Hc$, and $\widecheck{\DD\cos\th}$}{improved and renormalized quantities}}


The goal of this subsection is to prove the following proposition.
\begin{proposition}
\label{prop:firstcontrolofBPcXhZcHcDDcosth}

On $\Mext$, for every $1\leq k\leq N-17$, we have
\begin{align}
& r\Big(
 |\dk^{\leq k+1}B|
 +|\dk^{\leq k}\Pc|
 \Big)
 +|\dk^{\leq k+1}(\BF,\Xh,\Zc)|
\nonumber\\
&\qquad\lesssim
 r^2\left|(\ov\DD\c B)_{\ell=1}\right|
 +r^{-1}|(\PFc)_{\ell=0}|
 +r^{-1}|\dkb^{\leq k+1}\BBF|
\nonumber\\
&\qquad\quad
 +\MextGaugeInvAss^{k+5}
 +r^{-2}\mathcal G_0^{k+7}
 +\frac{\mathscr E_*^N+\mathscr E_0^{k+6}}
        {r^2u^{1+\dec}}.
\label{eq-prop:firstcontrolofBPcXhZcHcDDcosth1}
\end{align}
Moreover,
\begin{align}
&|\dk^{\leq k+1}\Hc|
 +|\dk^{\leq k+1}\widecheck{\DD(\cos\th)}|
\nonumber\\
&\qquad\lesssim
 r^2\left|(\ov\DD\c B)_{\ell=1}\right|
 +r^{-1}|(\PFc)_{\ell=0}|
 +r^{-1}|\dkb^{\leq k+1}\BBF|
\nonumber\\
&\qquad\quad
 +\MextGaugeInvAss^{k+5}
 +r^{-1}\mathcal G_0^{k+7}
 +\frac{\mathscr E_*^N+\mathscr E_0^{k+6}}
        {ru^{1+\dec}}.
\label{eq-prop:firstcontrolofBPcXhZcHcDDcosth2}
\end{align}

Finally, for every $1\leq k\leq N-18$, we have
\begin{align}
|\dk^{\leq k+1}\PFc|
\lesssim{}&
 r^2\left|(\ov\DD\c B)_{\ell=1}\right|
 +|(\PFc)_{\ell=0}|
 +r^{-2}|\dkb^{\leq k}\BBF|
\nonumber\\
&+\MextGaugeInvAss^{k+6}
 +r^{-2}\mathcal G_0^{k+8}
 +\frac{\mathscr E_*^N+\mathscr E_0^{k+7}}
        {r^{1+\de}u^{1+\dec}}.
\label{eq:control-dk-PFc}
\end{align}
\end{proposition}

\begin{remark}
The estimates \eqref{eq-prop:firstcontrolofBPcXhZcHcDDcosth1} and \eqref{eq:control-dk-PFc} above improve the radial decay of these quantities
relative to the bootstrap assumptions for $\Ga_g$. Indeed, if
\[
\MextGaugeInvAss\lesssim r^{-1-\dec}u^{-1-\dec},
\]
they yield an additional $r^{-\dec}$ gain. This improvement is crucial
in the proof of \zcref{Proposition:remaining.estimatesMext}, where these
quantities occur as source terms in the $\nabla_4$ transport equations:
without this additional radial decay, the corresponding sources would
not be integrable along the outgoing direction.
\end{remark}

We will divide the proof, first tackling the angular derivatives and
then the $e_3,e_4$ derivatives.

\subsubsection{Angular derivatives of \texorpdfstring{$\ImprovedQty$}{improved quantities}}

We first collect the elliptic equations we have for $B$, $\Pc$, $\PFc$,
and $\widehat{X}$.

\begin{lemma}
\label{lemma:M4:elliptic-eqns-for-improvement}
On $\Mext$, we have
\begin{align}
\begin{split}
\ov\DD\c\Xh
={}&
\frac2r\Zc-2B
+O(r^{-2})(\Zc,\Xh)
+O(r^{-1})B\\
&+r^{-2}\MextGaugeInvAss^0+r^{-3}\mathcal G_0^0+
r^{-3}\mathcal G_{-1}^1
+\frac{\mathscr E_*^N+\mathscr E_0^1}
{r^3u^{1+\dec}}.
\end{split}
\label{eq:M4:elliptic-eqns-for-improvement:X-hat}
\\
\DD\hot B
={}&
O(r^{-2})\dkb^{\leq1}B
+O(r^{-3})\Xh
+r^{-2}\MextGaugeInvAss^1
+\frac{\mathscr E_0^1}{r^4u^{1+\dec}}.
\label{eq:M4:elliptic-eqns-for-improvement:D-B}
\\
\begin{split}
\DD\PFc
={}&
\frac32B
+O(r^{-1})\dkb^{\leq1}B
+O(r^{-2})(\Zc,\PFc)
+O(r^{-3})\Xh\\
&+
r^{-1}\MextGaugeInvAss^4+r^{-3}\mathcal G_0^5
+r^{-3}\mathcal G_{-1}^1
+\frac{\mathscr E_*^N+\mathscr E_0^4}
{r^{2+\delta}u^{1+\dec}}.
\end{split}
\label{eq:M4:elliptic-eqns-for-improvement:D-PF}
\\
\begin{split}
\DD\ov{\Pc}
={}&
\frac2rB
+O(r^{-2})(\dkb^{\leq1}B,\Pc)
+O(r^{-3})(\dkb^{\leq1}\PFc,\BBF,\Zc)
+O(r^{-4})\Xh\\
&+
r^{-2}\MextGaugeInvAss^4
+r^{-4}\mathcal G_0^5
+r^{-4}\mathcal G_{-1}^1
+\frac{\mathscr E_*^N+\mathscr E_0^4}
{r^4u^{1+\dec}}.
\end{split}
\label{eq:M4:elliptic-eqns-for-improvement:D-P}
\end{align}
\end{lemma}

\begin{proof}
We first derive
\zcref{eq:M4:elliptic-eqns-for-improvement:X-hat}.
The linearized Codazzi equation
\zcref{eq:linearized-Codazzi:Xh}, the bootstrap assumptions, and the
estimate for $\trXc$ in \zcref{lemma:firstcontroloftrXbcinMext} give
\begin{align*}
\ov\DD\c\Xh
={}&
\frac2r\Zc-2B+\frac{2Q}{q^2}\BF
+O(r^{-2})
 \bigl(\Zc,\Xh,\Hc,\widecheck{\DD(\cos\th)}\bigr)
+\frac{\mathscr E_*^N+\mathscr E_0^1}
{r^3u^{1+\dec}}.
\end{align*}
Using \zcref{eq:improvmentwithGoodtermsinMext:2} to eliminate
$\Hc$ and $\widecheck{\DD(\cos\th)}$, we obtain
\begin{align*}
\ov\DD\c\Xh
={}&
\frac2r\Zc-2B+\frac{2Q}{q^2}\BF
+O(r^{-2})(\Zc,\Xh,B)
+O(r^{-4})\BF\\
&+
r^{-3}\mathcal G_{-1}^1
+r^{-3}\mathcal G_0^0
+\frac{\mathscr E_*^N+\mathscr E_0^1}
{r^3u^{1+\dec}}.
\end{align*}

To eliminate $\BF$, recall that
\[
\mathfrak B=2\PF B-3\ov P\,\BF.
\]
The asymptotics of $P$ and $\PF$ therefore imply
\[
r^{-2}|\BF|
\lesssim
r^{-1}|B|+r|\mathfrak B|
+\bigl|\Ga_g\c(B,r^{-1}\BF)\bigr|.
\]
Using the bootstrap assumptions for $\Gag$ and absorbing the nonlinear term for $r_0$ sufficiently large,
we obtain
\begin{equation}
r^{-2}|\BF|
\lesssim
r^{-1}|B|+r^{-2}\MextGaugeInvAss^0.
\label{eq:control-BF-B}
\end{equation}
Substitution proves
\zcref{eq:M4:elliptic-eqns-for-improvement:X-hat}.

Next, the Bianchi identity
\zcref{eq:bianchi:nab-3-A}, together with the definition of
$\MextGaugeInvAss$, the bootstrap assumptions, and
\zcref{eq:control-BF-B}, gives
\begin{align*}
\DD\hot B
={}&
O(r^{-2})B
+O(r^{-3})\Xh
+O(r^{-3})\dkb^{\leq1}\BF
+r^{-2}\MextGaugeInvAss^1
+\frac{\mathscr E_0^1}{r^4u^{1+\dec}}\\
={}&
O(r^{-2})\dkb^{\leq1}B
+O(r^{-3})\Xh
+r^{-2}\MextGaugeInvAss^1
+\frac{\mathscr E_0^1}{r^4u^{1+\dec}},
\end{align*}
which proves
\zcref{eq:M4:elliptic-eqns-for-improvement:D-B}.

We now turn to $\PFc$. Combining the linearized Maxwell equation
\zcref{eq:maxwell:nab-3-BF} with
\zcref{eq:Leib_T-nab_3U:immediateconsequences, eq:M4:remarkable-transport}, we obtain
\begin{align*}
\DD\PFc
={}&
2\Lieb_\T\BF
+\frac1{2r}\BF
+\frac{\De}{|q|^2}\mathfrak X+
O(r^{-2})(\dkb^{\leq1}\BF,\Hc,\PFc)
+O(r^{-3})\widecheck{\DD(\cos\th)}
+\Ga_b\c\Ga_g.
\end{align*}
Using \eqref{eq:improvmentwithGoodtermsinMext:2},
\eqref{eq:control-BF-B}, and
\eqref{eq:LieT-BF-improv}, and then applying the bootstrap
assumptions, gives
\eqref{eq:M4:elliptic-eqns-for-improvement:D-PF}. 

Finally, the linearized Bianchi identity
\eqref{eq:bianchi:nab-3-B}, together with
\eqref{eq:Leib_T-nab_3U:immediateconsequences} and
\eqref{eq:modified-nab-4-B}, yields
\begin{align*}
\DD\ov{\Pc}
={}&
2\Lieb_\T B+\frac2rB
+O(r^{-2})(\dkb^{\leq1}B,\Pc)\\
&+
O(r^{-3})(\dkb^{\leq1}\PFc,\BF,\BBF,\Hc)
+O(r^{-4})\widecheck{\DD(\cos\th)}
+r^{-1}\Ga_b\c\Ga_g
+r^{-2}\MextGaugeInvAss^1.
\end{align*}
We eliminate $\Hc$, $\widecheck{\DD(\cos\th)}$, and $\BF$ using
\zcref{eq:improvmentwithGoodtermsinMext:2, eq:control-BF-B}. The estimate
\zcref{eq:M4:LieT-B-improvement}, together with the bootstrap
assumptions, then gives
\zcref{eq:M4:elliptic-eqns-for-improvement:D-P}.
\end{proof}

We now use the elliptic identities in 
\zcref{lemma:M4:elliptic-eqns-for-improvement} to prove bounds on the
angular derivatives of $B, \BF, P, \PF$, and $\widecheck{Z}$.

\begin{lemma}[Angular elliptic estimates]
\label{lemma:improving-angular-derivatives}

For every $1\leq k\leq N-17$, we have
\begin{align}
& r\left(
  |\dkb^{\leq k+1}B|
  +|\dkb^{\leq k}\Pc|
  \right)
 +|\dkb^{\leq k+1}(\BF,\Xh,\Zc)|
\nonumber\\
&\qquad\lesssim
 r^2\left|(\ov\DD\c B)_{\ell=1}\right|
 +r^{-1}|(\PFc)_{\ell=0}|
 +r^{-1}|\dkb^{\leq k+1}\BBF|
\nonumber\\
&\qquad\quad
 +\MextGaugeInvAss^{k+5}
 +r^{-2}\mathcal G_0^{k+7}
 +\frac{\mathscr E_*^N+\mathscr E_0^{k+6}}
        {r^2u^{1+\dec}}.
\label{eq:angular-elliptic-combined}
\end{align}
Moreover, for every $1\leq k\leq N-18$,
\begin{align}
|\dkb^{\leq k+1}\PFc|
\lesssim{}&
 r^2\left|(\ov\DD\c B)_{\ell=1}\right|
 +|(\PFc)_{\ell=0}|
 +r^{-2}|\dkb^{\leq k}\BBF|
\nonumber\\
&+\MextGaugeInvAss^{k+6}
 +r^{-2}\mathcal G_0^{k+8}
 +\frac{\mathscr E_*^N+\mathscr E_0^{k+7}}
        {r^{1+\dec}u^{1+\dec}}.
\label{eq:angular-elliptic-PF}
\end{align}
\end{lemma}

\begin{proof}
We first establish a weighted $L^2$ estimate. Fix
\[
1\leq m\leq N-16
\]
and introduce
\[
\begin{aligned}
\mathsf B_m
 &:=\|\dkb^{\leq m+2}B\|_{L^2(S)},&
\mathsf P_m
 &:=\|\dkb^{\leq m+1}\Pc\|_{L^2(S)},\\
\mathsf Z_m
 &:=\|\dkb^{\leq m+2}\Zc\|_{L^2(S)},&
\mathsf X_m
 &:=\|\dkb^{\leq m+2}\Xh\|_{L^2(S)},\\
\mathsf F_m
 &:=\|\dkb^{\leq m+1}\PFc\|_{L^2(S)},&
\mathsf C_m
 &:=\|\dkb^{\leq m}\BBF\|_{L^2(S)}.
\end{aligned}
\]
We also introduce the remainders
\begin{align*}
\mathcal R_m
:={}&
r\MextGaugeInvAss^{m+4}
+r^{-1}\mathcal G_0^{m+6}
+\frac{\mathscr E_*^N+\mathscr E_0^{m+5}}
       {ru^{1+\dec}},
\\
\mathcal R_m^{\mathrm{em}}
:={}&
r\MextGaugeInvAss^{m+3}
+r^{-1}\mathcal G_0^{m+5}
+\frac{\mathscr E_*^N+\mathscr E_0^{m+4}}
       {r^\dec u^{1+\dec}}.
\end{align*}

Recall from
\zcref{lem:frame-derivative-comparison} that
\begin{equation}
\DD'
=
\DD
+O(r^{-3})\dkb^{\leq1}
+O(r^{-1})\Lieb_\T
+r^{-1}\Ga_b\c\dk^{\leq1}.
\label{eq:DDprime-DD-angular-proof}
\end{equation}
We use this identity repeatedly below.

\paragraph{Step 1: Estimate for $B$.}

From \zcref{eq:M4:elliptic-eqns-for-improvement:D-B, eq:DDprime-DD-angular-proof}, we obtain
\begin{align*}
\DD'\hot B
={}&
O(r^{-1})\Lieb_\T B
+O(r^{-2})\dkb^{\leq1}B
+O(r^{-3})\Xh
+r^{-2}\MextGaugeInvAss^1
+\frac{\mathscr E_0^1}{r^4u^{1+\dec}}.
\end{align*}
Using \zcref{eq:M4:LieT-B-improvement}, as well as the bootstrap
assumptions, this becomes
\begin{align}
\DD'\hot B
={}&
O(r^{-2})(\dkb')^{\leq1}B
+O(r^{-3})\Xh
+r^{-2}\MextGaugeInvAss^4
+r^{-5}\mathcal G_0^5
+\frac{\mathscr E_*^N+\mathscr E_0^4}
       {r^4u^{1+\dec}}.
\label{eq:DB-prime-angular-proof}
\end{align}

We commute \zcref{eq:DB-prime-angular-proof} with
$(\dkb')^{\leq m+1}$ and apply the Hodge estimate \zcref{eq:Hodge-estimateDDs_2:1-form:ell=1} which gives
\begin{align*}
\mathsf B_m
\lesssim{}&
r^2\left|(\ov\DD'\c B)_{\ell=1}\right|
+r^{-1}\mathsf B_m
+r^{-2}\mathsf X_m\\
&\quad
+r^{-1}\MextGaugeInvAss^{m+4}
+r^{-4}\mathcal G_0^{m+5}
+\frac{\mathscr E_*^N+\mathscr E_0^{m+4}}
       {r^3u^{1+\dec}}.
\end{align*}
Here and below, changing all remaining primed derivatives back to
unprimed derivatives produces $\Lieb_\T$-terms. These are controlled
by the estimates of \zcref{sec:control-Lieb-T} and are included in the remainders
$\mathcal R_m$ and $\mathcal R_m^{\mathrm{em}}$.

Thus, after replacing the primed $\ell=1$ coefficient by its unprimed
counterpart and absorbing $r^{-1}\mathsf B_m$ for $r_0$ sufficiently
large, we obtain
\begin{equation}
r\mathsf B_m
\lesssim
r^3\left|(\ov\DD\c B)_{\ell=1}\right|
+r^{-1}\mathsf X_m
+\mathcal R_m.
\label{eq:weighted-angular-B}
\end{equation}

\paragraph{Step 2: Estimate for $\Zc$.}

We use the last identity in
\zcref{eq:improvmentwithGoodtermsinMext:2}. Differentiating it once
with $r\DD$ gives
\begin{align*}
r^2\DD\ov\DD\c\Zc
={}&
-2r^2\DD\ov\Pc
+8Q\Re(\DD\PFc)
+O(r^{-1})\dkb^{\leq1}\Zc
+O(r^{-1})\dkb^{\leq2}\Xh\\
&\quad
+O(1)\dkb^{\leq1}\Pc
+O(r^{-2})\dkb^{\leq1}\PFc
+O(1)\dkb^{\leq2}B\\
&\quad
+O(r^{-1})\dkb^{\leq2}\BF
+r^{-2}\mathcal G_0^3
+\frac{\mathscr E_*^N+\mathscr E_0^2}
       {r^2u^{1+\dec}}.
\end{align*}
We now substitute
\zcref{eq:M4:elliptic-eqns-for-improvement:D-PF} and
\zcref{eq:M4:elliptic-eqns-for-improvement:D-P}. Using also
\zcref{eq:control-BF-B}, we obtain
\begin{align}
\begin{split}
    r^2\DD\ov\DD\c\Zc
={}&
O(r)\dkb^{\leq2}B
+O(r^{-1})
 \bigl(
   \dkb^{\leq1}\Zc,
   \dkb^{\leq2}\Xh,
   \dkb^{\leq1}\PFc
 \bigr)\\
&\quad
+O(1)\dkb^{\leq1}\Pc
+O(r^{-1})\BBF
+\MextGaugeInvAss^2
+r^{-2}\mathcal G_0^5
+\frac{\mathscr E_*^N+\mathscr E_0^4}
       {r^2u^{1+\dec}},
\label{eq:DdivZ-angular-proof}
\end{split}
\end{align}
where we use \zcref{eq:comparison-Gp-Gq} to bound $\mathcal G _{-1}$.

Using \zcref{eq:DDprime-DD-angular-proof}, the difference between
$r^2\DD'\ov\DD'\c\Zc$ and $r^2\DD\ov\DD\c\Zc$ consists of lower-order
terms involving angular derivatives of $\Zc$ and $\Lieb_\T\Zc$.
The latter are controlled by \zcref{eq:M4:LiebT-Z-estimate}; hence,  \zcref{eq:DdivZ-angular-proof} implies
\begin{align*}
r^2\DD'\ov\DD'\c\Zc
={}&
O(r)\dkb^{\leq2}B
+O(r^{-1})
 \bigl(
   (\dkb')^{\leq2}\Zc,
   \dkb^{\leq2}\Xh,
   \dkb^{\leq1}\PFc
 \bigr)\\
&\quad
+O(1)\dkb^{\leq1}\Pc
+O(r^{-1})\BBF
+\mathcal R_0.
\end{align*}

Applying the Hodge estimate \zcref{eq:Hodge-estimateDDs_2:1-form}
and commuting with $(\dkb')^{\leq m}$, we obtain
\begin{align*}
\mathsf Z_m
\lesssim{}&
r\mathsf B_m
+\mathsf P_m
+r^{-1}
 \left(
  \mathsf Z_m+\mathsf X_m+\mathsf F_m+\mathsf C_m
 \right)
+\mathcal R_m.
\end{align*}
After absorbing $r^{-1}\mathsf Z_m$, this becomes
\begin{equation}
\mathsf Z_m
\lesssim
r\mathsf B_m
+\mathsf P_m
+r^{-1}
 \left(
  \mathsf X_m+\mathsf F_m+\mathsf C_m
 \right)
+\mathcal R_m.
\label{eq:weighted-angular-Z}
\end{equation}

\paragraph{Step 3: Estimate for $\Pc$.}

We again use the last identity of
\zcref{eq:improvmentwithGoodtermsinMext:2}, now in the form
\begin{align*}
2r\ov\Pc
={}&
8Qr^{-1}\Re(\PFc)
-r\ov\DD\c\Zc
+O(r^{-1})\Zc
+O(r^{-1})\dkb^{\leq1}\Xh\\
&\quad
+O(1)\Pc
+O(r^{-2})\PFc
+O(1)\dkb^{\leq1}B
+r^{-2}\mathcal G_0^2
+r^{-1}\MextGaugeInvAss^1
+\frac{\mathscr E_*^N+\mathscr E_0^1}
       {r^2u^{1+\dec}}.
\end{align*}
Commuting this identity with $\dkb^{\leq m+1}$ and absorbing the
$O(r^{-1})\Pc$ contribution gives
\begin{align*}
\mathsf P_m
\lesssim{}&
r^{-1}
 \left(
  \mathsf Z_m+\mathsf B_m
 \right)
+r^{-2}
 \left(
  \mathsf X_m+\mathsf F_m
 \right)
+r^{-1}\mathcal R_m.
\end{align*}
Equivalently,
\begin{equation}
r\mathsf P_m
\lesssim
\mathsf Z_m
+r^{-1}
 \left(
  r\mathsf B_m+\mathsf X_m+\mathsf F_m
 \right)
+\mathcal R_m.
\label{eq:weighted-angular-P}
\end{equation}

\paragraph{Step 4: Estimate for $\PFc$.}

From \zcref{eq:M4:elliptic-eqns-for-improvement:D-PF,eq:DDprime-DD-angular-proof}, we have
\begin{align*}
\DD'\PFc
={}&
O(r^{-1})\Lieb_\T\PFc
+\frac32B
+O(r^{-1})\dkb^{\leq1}B
+O(r^{-2})(\Zc,\dkb^{\leq1}\PFc)\\
&\quad
+O(r^{-3})\Xh
+r^{-1}\MextGaugeInvAss^4
+r^{-3}\mathcal G_0^5
+\frac{\mathscr E_*^N+\mathscr E_0^4}
       {r^{2+\de}u^{1+\dec}}.
\end{align*}
The first term is controlled by
\zcref{eq:M4:LiebT-P-PF-estimate}. Commuting with
$(\dkb')^{\leq m}$ and applying the scalar Hodge estimate \zcref{eq:2D-hodge-Mext:scalar} gives
\begin{align*}
\mathsf F_m
\lesssim{}&
r|(\PFc)_{\ell=0}|
+r\mathsf B_m
+r^{-1}\mathsf Z_m
+r^{-1}\mathsf F_m
+r^{-2}\mathsf X_m
+\mathcal R_m^{\mathrm{em}}.
\end{align*}
After absorbing $r^{-1}\mathsf F_m$, we obtain
\begin{equation}
\mathsf F_m
\lesssim
r|(\PFc)_{\ell=0}|
+r\mathsf B_m
+r^{-1}\mathsf Z_m
+r^{-2}\mathsf X_m
+\mathcal R_m^{\mathrm{em}}.
\label{eq:weighted-angular-PF}
\end{equation}

\paragraph{Step 5: Estimate for $\Xh$.}

Finally, from
\zcref{eq:M4:elliptic-eqns-for-improvement:X-hat, eq:DDprime-DD-angular-proof}, we obtain
\begin{align*}
r\ov\DD'\c\Xh
={}&
2\Zc-2rB
+O(r^{-1})(\Zc,\Xh)
+O(1)B\\
&\quad
+r^{-1}\MextGaugeInvAss^3+r^{-2}\mathcal G_0^0+r^{-2}\mathcal G_{-1}^1
+\frac{\mathscr E_*^N+\mathscr E_0^2}
       {r^2u^{1+\dec}},
\end{align*}
where the $\Lieb_\T\Xh$ term arising from the change of horizontal
structure is controlled by \zcref{eq:bound-LL-2-BF}.

We commute with $(\dkb')^{\leq m+1}$ and apply the Hodge estimate \zcref{eq:Hodge-estimateDDs_2:2-tensor}. This yields
\begin{align*}
\mathsf X_m
\lesssim{}&
\mathsf Z_m
+r\mathsf B_m
+r^{-1}\mathsf X_m
+\mathcal R_m.
\end{align*}
After absorption,
\begin{equation}
\mathsf X_m
\lesssim
\mathsf Z_m+r\mathsf B_m+\mathcal R_m.
\label{eq:weighted-angular-X}
\end{equation}

\paragraph{Step 6: Solving the coupled system.}

We now combine
\zcref{eq:weighted-angular-B}--\zcref{eq:weighted-angular-X}.
First, substituting \zcref{eq:weighted-angular-X} in
\zcref{eq:weighted-angular-B} gives
\begin{align}
r\mathsf B_m
\lesssim
r^3\left|(\ov\DD\c B)_{\ell=1}\right|
+r^{-1}\mathsf Z_m
+\mathcal R_m.
\label{eq:weighted-angular-B2}
\end{align}
Substituting \zcref{eq:weighted-angular-PF, eq:weighted-angular-X} into
\zcref{eq:weighted-angular-Z, eq:weighted-angular-P}, we obtain
\begin{align*}
\mathsf Z_m
\lesssim{}&
r\mathsf B_m+r^{-1}(r\mathsf P_m)
+|(\PFc)_{\ell=0}|
+r^{-1}\mathsf C_m
+\mathcal R_m,\\
r\mathsf P_m
\lesssim{}&
\mathsf Z_m
+r^{-1}(r\mathsf B_m)
+|(\PFc)_{\ell=0}|
+\mathcal R_m.
\end{align*}
Substituting the second inequality into the first, the resulting
$r^{-1}\mathsf Z_m$ term can be absorbed for $r_0$ sufficiently
large. Using also \zcref{eq:weighted-angular-B2}, we conclude that
\begin{align}
&r\mathsf B_m+r\mathsf P_m+\mathsf Z_m+\mathsf X_m
\lesssim
r^3\left|(\ov\DD\c B)_{\ell=1}\right|
+|(\PFc)_{\ell=0}|
+r^{-1}\mathsf C_m
+\mathcal R_m.
\label{eq:weighted-angular-final}
\end{align}
Substituting this estimate back into
\zcref{eq:weighted-angular-PF}, while retaining the additional
$r^{-1}$ multiplying the $\Zc$ contribution, gives
\begin{align}
\mathsf F_m
\lesssim{}&
r^3\left|(\ov\DD\c B)_{\ell=1}\right|
+r|(\PFc)_{\ell=0}|
+r^{-2}\mathsf C_m+\mathcal R_m
+\mathcal R_m^{\mathrm{em}}.
\label{eq:weighted-angular-PF-final}
\end{align}

\paragraph{Step 7: From $L^2$ to $L^\infty$.}

On every sphere $S$, the Sobolev inequality gives
\begin{equation}
|\dkb^{\leq j}U|
\lesssim
r^{-1}\|\dkb^{\leq j+2}U\|_{L^2(S)}.
\label{eq:Sobolev-angular-final}
\end{equation}

To prove \eqref{eq:angular-elliptic-combined}, we take $m=k+1$ in
\zcref{eq:weighted-angular-final} and apply
\zcref{eq:Sobolev-angular-final}. We also use
\[
\|\dkb^{\leq k+1}\BBF\|_{L^2(S)}
\lesssim
r|\dkb^{\leq k+1}\BBF|
\]
and the differentiated version of \zcref{eq:control-BF-B},
\[
r^{-2}|\dkb^{\leq k+1}\BF|
\lesssim
r^{-1}|\dkb^{\leq k+1}B|
+r^{-2}\MextGaugeInvAss^{k+1}.
\]
This yields the first estimate.

For \eqref{eq:angular-elliptic-PF}, we instead take $m=k+2$ in
\zcref{eq:weighted-angular-PF-final} and use
\zcref{eq:Sobolev-angular-final}. The restrictions
\[
k\leq N-17,
\qquad
k\leq N-18,
\]
come respectively from $m=k+1\leq N-16$ and
$m=k+2\leq N-16$. This completes the proof. 
\end{proof}

\subsubsection{Null derivatives of $\ImprovedQty$, $\Hc$, and
$\widecheck{\DD\cos\th}$}

We can now prove  \zcref{prop:firstcontrolofBPcXhZcHcDDcosth}.

\begin{proof}[Proof of 
\zcref{prop:firstcontrolofBPcXhZcHcDDcosth}]

For convenience, set
\begin{align*}
\mathcal A_k
\vcentcolon={}&
r^2\left|(\ov\DD\c B)_{\ell=1}\right|
+r^{-1}|(\PFc)_{\ell=0}|
+r^{-1}|\dkb^{\leq k+1}\BBF|\\
&+\MextGaugeInvAss^{k+5}
+r^{-2}\mathcal G_0^{k+7}
+\frac{\mathscr E_*^N+\mathscr E_0^{k+6}}
       {r^2u^{1+\dec}},
\\
\mathcal F_k
\vcentcolon={}&
r^2\left|(\ov\DD\c B)_{\ell=1}\right|
+|(\PFc)_{\ell=0}|
+r^{-2}|\dkb^{\leq k}\BBF|\\
&+\MextGaugeInvAss^{k+6}
+r^{-2}\mathcal G_0^{k+8}
+\frac{\mathscr E_*^N+\mathscr E_0^{k+7}}
       {r^{1+\dec}u^{1+\dec}}.
\end{align*}
By \zcref{lemma:improving-angular-derivatives}, we have
for $1\leq k\leq N-17$,
\begin{equation}
r\left(
 |\dkb^{\leq k+1}B|
 +|\dkb^{\leq k}\Pc|
\right)
+|\dkb^{\leq k+1}(\BF,\Xh,\Zc)|
\lesssim
\mathcal A_k,
\label{eq:angular-control-short-A}
\end{equation}
and, for $1\leq k\leq N-18$,
\begin{equation}
|\dkb^{\leq k+1}\PFc|
\lesssim
\mathcal F_k.
\label{eq:angular-control-short-F}
\end{equation}

\paragraph{Control of the $\nabla_4$ derivatives.}

The relevant transport equations can be written schematically as
\begin{align}
\nab_4\Xh
={}&
-A+O(r^{-1})\Xh+\Ga_g\c\Ga_g,
\label{eq:nab4-X-angular-conclusion}\\
\nab_4\Zc
={}&
-B+O(r^{-2})\BF
+O(r^{-1})\Zc
+O(r^{-2})\Xh
+O(r^{-2})\trXc
+\Ga_g\c\Ga_g,
\label{eq:nab4-Z-angular-conclusion}\\
\nab_4B
={}&
O(r^{-1})\dkb^{\leq1}A
+O(r^{-2})\mathfrak X
+O(r^{-1})B
+O(r^{-3})\BF
+\Ga_g\c(A,B,r^{-1}\BF),
\label{eq:nab4-B-angular-conclusion}\\
\nab_4\BF
={}&
\mathfrak X-\frac3{\ov q}\BF+\Ga_g\c\BF,
\label{eq:nab4-BF-angular-conclusion}\\
\nab_4\Pc
={}&
O(r^{-1})\dkb^{\leq1}B
+O(r^{-1})\Pc
+O(r^{-3})\PFc
+O(r^{-3})\dkb^{\leq1}\BF\\
&\quad
+O(r^{-3})\trXc
+r^{-1}\Ga_g\c\Ga_g
+\Ga_b\c A,
\label{eq:nab4-P-angular-conclusion}\\
\nab_4\PFc
={}&
O(r^{-1})\dkb^{\leq1}\BF
+O(r^{-1})\PFc
+O(r^{-2})\trXc
+\trXc\c\Ga_g.
\label{eq:nab4-PF-angular-conclusion}
\end{align}
These follow respectively from
\zcref{eq:nab4:Xh,eq:nab4:Zc,eq:M4:linearized-eqns:nab4-B,
eq:M4:remarkable-transport,eq:M4:linearized-eqns:nab4-P,
eq:linearized-eqns:nab4-PFc}.

We first commute
\zcref{eq:nab4-X-angular-conclusion}--\zcref{eq:nab4-P-angular-conclusion}
with angular derivatives. More precisely, applying
$\dkb^{\leq j}$ to the transport equations and multiplying by $r$,
we obtain, using \zcref{eq:angular-control-short-A}, the definition of
$\MextGaugeInvAss$, the estimate for $\trXc$ from
\zcref{lemma:firstcontroloftrXbcinMext}, and the bootstrap
assumptions,
\begin{align}
&r\left(
 |r\nab_4\dkb^{\leq k}B|
 +|r\nab_4\dkb^{\leq k-1}\Pc|
\right)
+|r\nab_4\dkb^{\leq k}(\BF,\Xh,\Zc)|
\lesssim
\mathcal A_k
\label{eq:one-nab4-angular-control-A}
\end{align}
for $1\leq k\leq N-17$.

We then commute the same transport equations with arbitrary
compositions of $r\nab_4$ and $\dkb$. Inducting on the total number of
derivatives, we obtain
\begin{align}
&r\left(
 |(r\nab_4,\dkb)^{\leq k+1}B|
 +|(r\nab_4,\dkb)^{\leq k}\Pc|
\right)
+|(r\nab_4,\dkb)^{\leq k+1}(\BF,\Xh,\Zc)|
\lesssim
\mathcal A_k.
\label{eq:nab4-angular-control-A}
\end{align}
Indeed, at each stage, the transport equations determine the term
with the highest number of $r\nab_4$ derivatives, while the
commutator terms contain either fewer $r\nab_4$ derivatives or
strictly lower total differential order. 

Applying the same argument to
\zcref{eq:nab4-PF-angular-conclusion}, and using
\zcref{eq:angular-control-short-F}, gives
\begin{equation}
|(r\nab_4,\dkb)^{\leq k+1}\PFc|
\lesssim
\mathcal F_k
\label{eq:nab4-angular-control-F}
\end{equation}
for $1\leq k\leq N-18$.

\paragraph{Control of the $\Lieb_\T$ and $\nabla_3$ derivatives.}

We next use the estimates for the Lie derivatives. In particular,
\zcref{eq:M4:LieT-B-improvement,eq:LieT-BF-improv,
eq:bound-LL-2-BF, eq:M4:LiebT-P-PF-estimate, eq:M4:LiebT-Z-estimate}, imply
\begin{align}
&r\left(
 \|\Lieb_\T B\|_{\infty,k}
 +\|\Lieb_\T\Pc\|_{\infty,k-1}
\right)
+\|\Lieb_\T(\BF,\Xh,\Zc)\|_{\infty,k}
\lesssim
\mathcal A_k
\label{eq:LieT-control-A}
\end{align}
for $1\leq k\leq N-17$. Similarly,
\zcref{eq:M4:LiebT-P-PF-estimate} gives
\begin{equation}
\|\Lieb_\T\PFc\|_{\infty,k}
\lesssim
\mathcal F_k
\label{eq:LieT-control-F}
\end{equation}
for $1\leq k\leq N-18$. 

Recall now from  \zcref{lemma:Leib_T-nab_3U} that one $\nabla_3$ derivative is controlled by one $\Lieb_\T$
derivative, one $\nabla_4$ derivative, angular derivatives, and
lower-order terms, and similarly by induction on the number of $\nabla_3$ derivatives.
Consequently,
\zcref{eq:nab4-angular-control-A, eq:LieT-control-A} imply
\begin{align}
&r\left(
 |\dk^{\leq k+1}B|
 +|\dk^{\leq k}\Pc|
\right)
+|\dk^{\leq k+1}(\BF,\Xh,\Zc)|
\lesssim
\mathcal A_k
\label{eq:full-derivative-control-A}
\end{align}
for $1\leq k\leq N-17$. Likewise,
\zcref{eq:nab4-angular-control-F, eq:LieT-control-F} imply
\begin{equation}
|\dk^{\leq k+1}\PFc|
\lesssim
\mathcal F_k
\label{eq:full-derivative-control-F}
\end{equation}
for $1\leq k\leq N-18$, as stated in 
\zcref{eq-prop:firstcontrolofBPcXhZcHcDDcosth1, eq:control-dk-PFc}.

\paragraph{Control of $\Hc$ and
$\widecheck{\DD\cos\theta}$.}

The first two identities in
\zcref{eq:improvmentwithGoodtermsinMext:2} imply schematically
\begin{align*}
\Hc
={}&
O(1)(\Zc,B)
+O(r^{-2})\Xh
+r^{-1}\mathcal G_{-1}^1
+\frac{\mathscr E_*^N+\mathscr E_0^0}
       {ru^{1+\dec}},
\\
\widecheck{\DD\cos\theta}
={}&
O(1)\Xh
+r^{-1}\mathcal G_0^0
+\frac{\mathscr E_*^N+\mathscr E_0^0}
       {ru^{1+\dec}}.
\end{align*}
Commuting these identities with $\dk^{\leq k+1}$ gives
\begin{align}
|\dk^{\leq k+1}\Hc|
\lesssim{}&
|\dk^{\leq k+1}(\Zc,B)|
+r^{-2}|\dk^{\leq k+1}\Xh|
+r^{-1}\mathcal G_{-1}^{k+2}
+\frac{\mathscr E_*^N+\mathscr E_0^{k+1}}
       {ru^{1+\dec}},
\label{eq:Hc-from-improved-quantities}\\
|\dk^{\leq k+1}\widecheck{\DD\cos\theta}|
\lesssim{}&
|\dk^{\leq k+1}\Xh|
+r^{-1}\mathcal G_0^{k+1}
+\frac{\mathscr E_*^N+\mathscr E_0^{k+1}}
       {ru^{1+\dec}}.
\label{eq:DDcostheta-from-X}
\end{align}

Applying \zcref{eq:full-derivative-control-A}, we conclude that, for
$1\leq k\leq N-17$,
\begin{align}
&|\dk^{\leq k+1}\Hc|
+|\dk^{\leq k+1}\widecheck{\DD\cos\theta}|
\nonumber\\
&\qquad\lesssim
r^2\left|(\ov\DD\c B)_{\ell=1}\right|
+r^{-1}|(\PFc)_{\ell=0}|
+r^{-1}|\dkb^{\leq k+1}\BBF|
\nonumber\\
&\qquad\quad
+\MextGaugeInvAss^{k+5}
+r^{-1}\mathcal G_0^{k+7}
+r^{-1}\mathcal G_{-1}^{k+5}
+\frac{\mathscr E_*^N+\mathscr E_0^{k+6}}
       {ru^{1+\dec}},
\label{eq:full-control-H-DDcostheta}
\end{align}
as stated in \zcref{eq-prop:firstcontrolofBPcXhZcHcDDcosth2}.
\end{proof}

\subsection{Control of charge, electromagnetic radiation, and center of mass}

In this section we obtain control over the quantities appearing on the right hand side of \zcref{eq-prop:firstcontrolofBPcXhZcHcDDcosth1, eq:control-dk-PFc, eq-prop:firstcontrolofBPcXhZcHcDDcosth2}, i.e. $(\DD \c B)_{\ell=1}$, $\PFc_{\ell=0}$ and $\BBF$, which will allow to promote the conditional estimates of \zcref{prop:firstcontrolofBPcXhZcHcDDcosth} to unconditional ones in \zcref{Prop:estimatesforBPXhZcHc}.

\subsubsection{Estimates for the $\ell=0$ mode of $\PFc$ and for $\BBF$}

We first control the charge mode $(\PFc)_{\ell=0}$ and the incoming
electromagnetic component $\BBF$. These quantities satisfy a coupled
transport system.

\begin{lemma}
\label{lemma:PFc-ell-0-decay}
For every $0\leq k\leq N-19$, we have
\begin{align}
\|(\PFc)_{\ell=0}\|_{\infty,k}(u,r)
\lesssim{}&
r^{-2}
\int_r^{r_*(u)}
\lambda^2
\left|(\ov\DD\c B)_{\ell=1}\right|(u,\lambda)
\,d\lambda
\nonumber\\
&+
r^{-2}\mathcal G_0^{k+9}
+\frac{\mathscr E_*^N+\mathscr E_0^{k+8}}
       {r^{2+\de}u^{1+\dec}}.
\label{eq:PFc-ell-0-decay}
\end{align}
Moreover, for every $1\leq k\leq N-18$,
\begin{align}
\|\BBF\|_{\infty,k}(u,r)
\lesssim{}&
r^{-1}
\int_r^{r_*(u)}
\lambda^2
\left|(\ov\DD\c B)_{\ell=1}\right|(u,\lambda)
\,d\lambda
\nonumber\\
&+
r^{-1}\mathcal G_0^{k+8}
+\frac{\mathscr E_*^N+\mathscr E_0^{k+7}}
       {ru^{1+\dec}}.
\label{eq:bound-for-BBF}
\end{align}
The zeroth-order estimate for $\BBF$ follows from the case $k=1$ by
monotonicity.
\end{lemma}

\begin{proof}
For fixed $u$, set
\[
C(r)
:=
\left|(\ov\DD\c B)_{\ell=1}(u,r)\right|,
\qquad
P_k(r)
:=
\|(\PFc)_{\ell=0}\|_{\infty,k}(u,r),
\qquad
B_k(r)
:=
\|\BBF\|_{\infty,k}(u,r),
\]
and
\[
I(r):=\int_r^{r_*(u)}\lambda^2C(\lambda)\,d\lambda.
\]

\paragraph{Step 1: Transport inequalities.}

Using
\zcref{cor:formuallikningnabprimeandnabintransfoformula:bis}, the
Maxwell equation \zcref{eq:linearized-eqns:nab4-PFc} becomes
\begin{align*}
\nab_4\PFc+\frac2{\ov q}\PFc
={}&
\frac12\ov\DD'\c\BF
+O(r^{-1})\Lieb_\T\BF
+O(r^{-3})\dkb^{\leq1}\BF
+O(r^{-2})\trXc
+\dk^{\leq1}\Gag\c\Ga_g.
\end{align*}
Applying \zcref{cor:e4derivativeofintegralonS} to the
spherical average, and using
\[
(\ov\DD'\c\BF)_{\ell=0}=0,
\]
we obtain
\begin{equation}
e_4(\PFc)_{\ell=0}
+\Re\left(\frac2q\right)(\PFc)_{\ell=0}
=F_{\mathrm{ch}},
\label{eq:charge-mode-transport}
\end{equation}
where
\[
F_{\mathrm{ch}}
=
O(r^{-1})\Lieb_\T\BF
+O(r^{-3})\dkb^{\leq1}\BF
+O(r^{-2})\trXc
+\dk^{\leq1}\Gag\c\Ga_g.
\]
The error from differentiating the sphere measure is included in the
last term. 
We may commute \zcref{eq:charge-mode-transport} with
$\dk^{\leq k}$ and apply \zcref{Lemma:TransportMext}. Using the bound \zcref{eq:bound-rhoF-l=0-ext} for $(\rhoFc)_{\ell=0}$ on $\Sigma_*$, we obtain for $r_0 \leq r \leq r_*(u)$
\begin{align}
r^2P_k(r)
\lesssim \frac{\mathscr E_*^N}
     {u^{1+\dec}}+
\int_r^{r_*}
\lambda^2
\|F_{\mathrm{ch}}\|_{\infty,k}(u,\lambda)
\,d\lambda.
\label{eq:charge-mode-integrated}
\end{align}
Using the estimate for $\Lieb_\T\BF$ in
\zcref{eq:LieT-BF-improv}, the conditional estimate for $\BF$ in
\zcref{eq-prop:firstcontrolofBPcXhZcHcDDcosth1}, the estimate for
$\trXc$ in \zcref{eq:trXc:decay-estimate}, and the bootstrap
assumptions \zcref{Ref1-smallk,Ref1-smallk:B}, we obtain
\begin{align*}
r^2P_k(r)
\lesssim{}&
\int_r^{r_*}
\left[
\MextGaugeInvAss^{k+3}
+\lambda^{-2}\mathcal G_0^{k+4}
+\frac{\mathscr E_*^N+\mathscr E_0^{k+3}}
       {\lambda^{1+\de}u^{1+\dec}}
\right]d\lambda
\\
&+
\int_r^{r_*}
\Bigg[
\lambda C(\lambda)
+\lambda^{-2}P_k(\lambda)
+\lambda^{-2}B_{k+1}(\lambda)
+\lambda^{-1}\MextGaugeInvAss^{k+5}
\\
&\hspace{3cm}
+\lambda^{-3}\mathcal G_0^{k+7}
+\frac{\mathscr E_*^N+\mathscr E_0^{k+6}}
       {\lambda^3u^{1+\dec}}
\Bigg]d\lambda+
\int_r^{r_*}
\frac{\mathscr E_*^N+\mathscr E_0^{k+1}}
     {\lambda^2u^{1+\dec}}
\,d\lambda.
\end{align*}
Using the definitions of the integrated gauge-invariant norms and
the monotonicity of the $\mathcal G_p^j$, we conclude that
\begin{align}
r^2P_k(r)
\lesssim{}&
\int_r^{r_*}
\left[
\lambda C(\lambda)
+\lambda^{-2}P_k(\lambda)
+\lambda^{-2}B_{k+1}(\lambda)
\right]d\lambda+
\mathcal G_0^{k+7}
+\frac{\mathscr E_*^N+\mathscr E_0^{k+6}}
       {r^\de u^{1+\dec}}.
\label{eq:charge-coupled-inequality}
\end{align}

On the other hand, 
  applying \zcref{Lemma:TransportMext} to the Maxwell equation
\zcref{eq:linearized-eqns:nab4-BBF}, we have
 for $r_0\leq r\le r_*(u)$ 
 \begin{align*}
         r\|\BBF\|_{\infty,k} (u, r) \les  r_* \|  \BBF \|_{\infty,k} (u,  r_*)
    + \int_r^{r_*}   \la \|F_{\mathrm{em}}\|_{\infty,k}(u, \la) d\la
 \end{align*}
where 
\begin{align*}
    F_{\mathrm{em}}=O(r^{-1})\dkb^{\leq 1} \PFc
   +O(r^{-2})\Zc
         +O(r^{-3})\widecheck{\DD(\cos\th)}+ \Gamma_g \cdot\Gamma_b.
\end{align*}
Using the estimate for $\BBF$ on $\Sigma_*$ from
\zcref{prop:improvedesitmatesfortemporalframeofMextonSigmastar}, the
conditional estimate for $\PFc$ in \zcref{eq:control-dk-PFc}, the
conditional estimates for $\Zc$ and
$\widecheck{\DD(\cos\th)}$ in
\zcref{eq-prop:firstcontrolofBPcXhZcHcDDcosth1,
eq-prop:firstcontrolofBPcXhZcHcDDcosth2}, and the bootstrap
assumptions \zcref{Ref1-smallk,Ref1-smallk:B}, we obtain, for
$1\leq k\leq N-18$,
\begin{align*}
rB_k(r)
\lesssim{}&
\frac{\mathscr E_*^N}{u^{1+\dec}}
+\int_r^{r_*}
\Bigg[
\lambda^2C(\lambda)
+P_0(\lambda)
+\lambda^{-2}B_k(\lambda)
+\MextGaugeInvAss^{k+6}
\\
&\hspace{3cm}
+\lambda^{-2}\mathcal G_0^{k+8}
+\frac{\mathscr E_*^N+\mathscr E_0^{k+7}}
       {\lambda^{1+\de}u^{1+\dec}}
\Bigg]d\lambda + \int_r^{r_{*}} \frac{\mathscr{E}_0^{k}}{\lambda^2u^{1+\dec}} \,d\lambda.
\end{align*}
Using the definitions of the integrated gauge-invariant norms and
the monotonicity of the $\mathcal G_p^k$, we conclude that
\begin{align}
rB_k(r)
\lesssim{}&
I(r)
+\int_r^{r_*}
\left[
P_0(\lambda)
+\lambda^{-2}B_k(\lambda)
\right]d\lambda+
\mathcal G_0^{k+8}
+\frac{\mathscr E_*^N+\mathscr E_0^{k+7}}
       {u^{1+\dec}}.
\label{eq:BBF-coupled-inequality}
\end{align}

\paragraph{Step 2: Closing the low-order coupled system.}

We first apply
\zcref{eq:charge-coupled-inequality} with $k=0$ and
\zcref{eq:BBF-coupled-inequality} with $k=1$. Set
\[
Y(r):=r^2P_0(r)+rB_1(r).
\]
Since
\[
P_0(\lambda)\leq \lambda^{-2}Y(\lambda),
\qquad
B_1(\lambda)\leq \lambda^{-1}Y(\lambda),
\]
the two transport inequalities imply
\begin{align*}
Y(r)
\lesssim{}&
I(r)
+\int_r^{r_*}
\left(
\lambda^{-2}+\lambda^{-3}
\right)Y(\lambda)\,d\lambda+
\mathcal G_0^9
+\mathcal G_{-1}^7
+\frac{\mathscr E_*^N+\mathscr E_0^8}
       { u^{1+\dec}}.
\end{align*}

Set
\[
A(r)
\vcentcolon=
I(r)
+\mathcal G_0^9(u,r)
+\frac{\mathscr E_*^N+\mathscr E_0^8}{u^{1+\dec}}.
\]
By definition, $A$ is nonincreasing in $r$. Moreover,
\[
\int_r^{r_*}
\left(\lambda^{-2}+\lambda^{-3}\right)d\lambda
\lesssim r^{-1}.
\]
Hence the finite-interval version of the backward Gronwall inequality,
proved exactly as Lemma~\ref{lemma:gronwall}, yields
\[
Y(r)
\lesssim
A(r).
\]
Consequently,
\begin{align}
r^2P_0(r)+rB_1(r)
\lesssim{}&
I(r)
+\mathcal G_0^9
+\frac{\mathscr E_*^N+\mathscr E_0^8}
       {u^{1+\dec}}.
\label{eq:low-order-charge-radiation}
\end{align}
In particular,
\begin{align}
\int_r^{r_*}|(\PFc)_{\ell=0}|(\lambda)\,d\lambda
\lesssim{}&
r^{-1}I(r)
+r^{-1}\mathcal G_0^9
+\frac{\mathscr E_*^N+\mathscr E_0^8}
       {ru^{1+\dec}}.
\label{eq:integrated-charge-mode}
\end{align}

\paragraph{Step 3: Higher-order estimate for $\BBF$.}

Substituting \zcref{eq:integrated-charge-mode} into
\zcref{eq:BBF-coupled-inequality}, we obtain
\begin{align*}
rB_k(r)
\lesssim{}&
I(r)
+\int_r^{r_*}\lambda^{-2}B_k(\lambda)\,d\lambda+
\mathcal G_0^{k+8}
+\frac{\mathscr E_*^N+\mathscr E_0^{k+7}}
       {u^{1+\dec}}.
\end{align*}
Again, by the backward Gronwall inequality as above we obtain
\[
B_k(r)
\lesssim
r^{-1}I(r)
+r^{-1}\mathcal G_0^{k+8}
+\frac{\mathscr E_*^N+\mathscr E_0^{k+7}}
       {ru^{1+\dec}},
\]
which proves \zcref{eq:bound-for-BBF}.

\paragraph{Step 4: Higher-order charge estimate.}
Plugging
\zcref{eq:bound-for-BBF} at order $k+1$ into \zcref{eq:charge-coupled-inequality}, we obtain for $k\leq N-19$
\begin{align*}
r^2P_k(r)
\lesssim{}&
\int_r^{r_*}
\left[
\lambda C(\lambda)
+\lambda^{-2}P_k(\lambda)
\right]d\lambda+
\mathcal G_0^{k+9}
+\frac{\mathscr E_*^N+\mathscr E_0^{k+8}}
       {r^\de u^{1+\dec}}.
\end{align*}
A final application of the backward Gronwall inequality to the above gives
\begin{align*}
P_k(r)
\lesssim{}&
r^{-2}I(r)
+r^{-2}\mathcal G_0^{k+9}
+\frac{\mathscr E_*^N+\mathscr E_0^{k+8}}
       {r^{2+\de}u^{1+\dec}},
\end{align*}
which is \zcref{eq:PFc-ell-0-decay}. This concludes the proof.
\end{proof}

\subsubsection{Estimates for the center-of-mass quantity}

We finally show how to obtain control of
$(\overline{\DD}\cdot B)_{\ell=1}$. First of all, we rewrite the transport equations for $h^{(p)}$ defined in \zcref{eq:hp-Aux:def}. Define 
\[
\mathbf h
\vcentcolon=
\bigl(h^{(0)},h^{(+)},h^{(-)}\bigr).
\]

\begin{lemma}
\label{lemma:nab4-eqn:conditional-qtys}
The vector
$\mathbf h$ satisfies a system of the form
\begin{align}\label{eq:nab4-eqn:conditional-qtys:hp}
  e_4\mathbf h
=
\mathcal A(r)\mathbf h+\mathbf F,
\qquad
|\mathcal A(r)|\lesssim r^{-2}, 
\end{align}
where
\begin{align*}
|\mathbf F|
\lesssim{}&
|(\PFc)_{\ell=0}|
+r^{-1}|\dkb^{\leq3}\BBF|
+\MextGaugeInvAss^7+
r^{-2}\mathcal G_0^9
+\frac{\mathscr E_*^N+\mathscr E_0^8}
       {r^{1+\de}u^{1+\dec}}.
\end{align*}
\end{lemma}

\begin{proof}
By the definition of $\widetilde{\bm C}$ in
\zcref{def:ren-center-mass} and the asymptotics $\Si^K=r^2+O(1)$
we have
\begin{equation}
\mathbf h
=
r^5(\ov\DD\c B)_{\ell=1}
+O(r^4)\Lieb_\T B
+O(r^3)\dk^{\leq1}
 \bigl(B,\Pc,A,r^{-1}\BF,r^{-2}\PFc\bigr).
\label{eq:relationbetweenh0hplushminusandell=1modeofovDDcB}
\end{equation}

Using the estimate for $\Lieb_\T B$ in
\zcref{eq:M4:LieT-B-improvement}, the definition of
$\MextGaugeInvAss$ in terms of $A$, and the conditional estimates
\zcref{eq-prop:firstcontrolofBPcXhZcHcDDcosth1,
eq:control-dk-PFc}, we may replace the center-of-mass term in those
estimates by $\mathbf h$. More precisely, applying
\zcref{eq-prop:firstcontrolofBPcXhZcHcDDcosth1} at order $k=2$ and
\zcref{eq:control-dk-PFc} at order $k=1$, and absorbing the
lower-order terms arising from
\zcref{eq:relationbetweenh0hplushminusandell=1modeofovDDcB} for
$r_0$ sufficiently large, we obtain
\begin{align}
&r\left(
 |\dk^{\leq3}B|
 +|\dk^{\leq2}\Pc|
\right)
+|\dk^{\leq3}(\BF,\Xh,\Zc)|
+r^{-1}|\dk^{\leq2}\PFc|
\nonumber\\
&\qquad\lesssim
r^{-3}|\mathbf h|
+r^{-1}|(\PFc)_{\ell=0}|
+r^{-1}|\dkb^{\leq3}\BBF|
\nonumber\\
&\qquad\quad
+\MextGaugeInvAss^7
+r^{-2}\mathcal G_0^9
+\frac{\mathscr E_*^N+\mathscr E_0^8}
       {r^{2}u^{1+\dec}}.
\label{eq:bound-rB-etc-in-terms-of-h}
\end{align}
We now use \zcref{Proposition:Identity.ell=1Div B}. Using \zcref{eq:bound-rB-etc-in-terms-of-h}, the estimate for
$\trXc$ in \zcref{eq:trXc:decay-estimate}, the definition of
$\MextGaugeInvAss$ in terms of $A$, and the bootstrap assumptions
\zcref{Ref1-smallk,Ref1-smallk:B}, all the terms appearing in the error term $\mathcal E$ defined in \zcref{eq:MAINPOINTWISE-ELL=1B:err} satisfy
the common bound
\begin{align}
|\mathcal E|
\lesssim{}&
r^{-3}|\mathbf h|
+|(\PFc)_{\ell=0}|
+r^{-1}|\dkb^{\leq3}\BBF|
\nonumber\\
&+
\MextGaugeInvAss^7
+r^{-2}\mathcal G_0^9
+\frac{\mathscr E_*^N+\mathscr E_0^8}
       {r^{1+\de}u^{1+\dec}}.
\label{eq:center-mass-error-bound}
\end{align}

Similarly, using the bootstrap assumptions, we have
\[
\frac{r^2\ep}{u^{\frac12+\dec}}
\left|
\dk^{\leq1}
\bigl(A,B,r^{-1}\Pc,r^{-2}\BF,r^{-2}\PFc\bigr)
\right| \lesssim\frac{\mathscr E_0^1}
     {r^{1+\de}u^{1+\dec}}.
\]

Consequently,
\begin{align*}
e_4h^{(0)}
={}&
O(r^{-3})|\mathbf h|
+O(1)|(\PFc)_{\ell=0}|
+O(r^{-1})|\dkb^{\leq3}\BBF|\\
&+
\MextGaugeInvAss^7
+r^{-2}\mathcal G_0^9
+\frac{\mathscr E_*^N+\mathscr E_0^8}
       {r^{1+\de}u^{1+\dec}},
\\
e_4h^{(\pm)}
\mp\frac a{r^2}h^{(\mp)}
={}&
O(r^{-3})|\mathbf h|
+O(1)|(\PFc)_{\ell=0}|
+O(r^{-1})|\dkb^{\leq3}\BBF|\\
&+
\MextGaugeInvAss^7
+r^{-2}\mathcal G_0^9
+\frac{\mathscr E_*^N+\mathscr E_0^8}
       {r^{1+\de}u^{1+\dec}}.
\end{align*}
The coupling term $a h^{(\mp)}/r^2$ and the
$O(r^{-3})|\mathbf h|$ error are jointly bounded by
$O(r^{-2})|\mathbf h|$, which proves
\zcref{eq:nab4-eqn:conditional-qtys:hp}.
\end{proof}

We are now ready to estimate the center-of-mass quantity.

\begin{lemma}
\label{lemma:h0hpm:estimate}
On $\Mext$, we have
\begin{equation}
\label{eq:h0hpm:estimate}
r^5\left|(\ov\DD\c B)_{\ell=1}\right|
\lesssim
r^2\MextGaugeInvAss^2
+\mathcal G_0^{11}
+\frac{\mathscr E_*^N+\mathscr E_0^{10}}
       {u^{1+\dec}}.
\end{equation}
\end{lemma}

\begin{proof}
Integrating \zcref{eq:nab4-eqn:conditional-qtys:hp} along a fixed
outgoing generator and the backward Gr\"onwall inequality give
\[
|\mathbf h(u,r)|
\lesssim
|\mathbf h(u,r_*(u))|
+\int_r^{r_*(u)}|\mathbf F(u,\lambda)|\,d\lambda.
\]
Indeed, the corresponding integrating factor is uniformly bounded
because
\[
\int_r^{r_*(u)}|\mathcal A(\lambda,u)|\,d\lambda
\lesssim
\int_r^{r_*(u)}\lambda^{-2}\,d\lambda
\lesssim r^{-1}.
\]
The estimate on $\Sigma_*$
\zcref{eq:control-CC-LLT} gives
\[
|\mathbf h(u,r_*(u))|\les  | \widetilde{\bm{C}}^{(ext)}_{\ell=1}|
\lesssim
\frac{\mathscr E_*^N}{u^{1+\dec}}.
\]
 Therefore,
\begin{align}
|\mathbf h(u,r)|
\lesssim{}&
\frac{\mathscr E_*^N}{u^{1+\dec}}
+\int_r^{r_*}|(\PFc)_{\ell=0}|(u,\lambda)\,d\lambda+
\int_r^{r_*}
\lambda^{-1}
\|\BBF\|_{\infty,3}(u,\lambda)\,d\lambda \nonumber
\\
&+\int_r^{r_*}\MextGaugeInvAss^7(u,\lambda)\,d\lambda+
\int_r^{r_*}
\lambda^{-2}
\left(
\mathcal G_0^9
\right)(u,\lambda)\,d\lambda
+
\int_r^{r_*}
\frac{\mathscr E_*^N+\mathscr E_0^8}
     {\lambda^{1+\de}u^{1+\dec}}
\,d\lambda.
\label{eq:h-vector-integrated}
\end{align}
Using \zcref{eq:integrated-charge-mode} and applying \eqref{eq:bound-for-BBF} to bound
\begin{align}
\int_r^{r_*}
\lambda^{-1}\|\BBF\|_{\infty,3}(u,\lambda)\,d\lambda
\lesssim{}&
r^{-1}I(r)
+r^{-1}\mathcal G_0^{11}+
\frac{\mathscr E_*^N+\mathscr E_0^{10}}
     {ru^{1+\dec}},
\label{eq:integrated-BBF-for-center}
\end{align}
we obtain
\begin{equation}
|\mathbf h(u,r)|
\lesssim
r^{-1}I(r)
+\mathcal G_0^{11}
+\frac{\mathscr E_*^N+\mathscr E_0^{10}}
       {u^{1+\dec}}.
\label{eq:bound-h-before-center-gronwall}
\end{equation}

We now return to the relation
\eqref{eq:relationbetweenh0hplushminusandell=1modeofovDDcB}.
Using the estimate for $\Lieb_\T B$ in
\zcref{eq:M4:LieT-B-improvement}, the definition of
$\MextGaugeInvAss$, the conditional estimates of
Proposition~\ref{prop:firstcontrolofBPcXhZcHcDDcosth}, and
\zcref{eq:PFc-ell-0-decay,eq:bound-for-BBF}, we obtain
\begin{align}
r^5C(r)
\lesssim{}&
|\mathbf h(u,r)|
+I(r)
+r^2\MextGaugeInvAss^2(u,r)+
\mathcal G_0^{11}(u,r)
+\frac{\mathscr E_*^N+\mathscr E_0^{10}}
       {u^{1+\dec}}.
\label{eq:center-before-substitution-h}
\end{align}
Combining this with
\eqref{eq:bound-h-before-center-gronwall}, and using
$r^{-1}I(r)\leq I(r)$, gives
\begin{align}
r^5C(r)
\lesssim{}&
I(r)
+r^2\MextGaugeInvAss^2(u,r)
+\mathcal G_0^{11}(u,r)+
\frac{\mathscr E_*^N+\mathscr E_0^{10}}
     {u^{1+\dec}}.
\label{eq:center-before-gronwall}
\end{align}

Set
\[
f(r)
\vcentcolon=
r^5\left|(\ov{\DD}\c B)_{\ell=1}(u,r)\right|
\]
and
\[
A(r)
\vcentcolon=
r^2\MextGaugeInvAss^{2}(u,r)
+\mathcal G_0^{11}(u,r)
+\frac{\mathscr E_*^N+\mathscr E_0^{10}}
       {u^{1+\dec}}.
\]
Since
\[
\int_r^{r_*(u)}
\lambda^2
\left|(\ov{\DD}\c B)_{\ell=1}(u,\lambda)\right|
\,d\lambda
=
\int_r^{r_*(u)}\lambda^{-3}f(\lambda)\,d\lambda,
\]
the preceding estimate takes the form
\[
f(r)
\leq
A(r)
+C\int_r^{r_*(u)}\lambda^{-3}f(\lambda)\,d\lambda
\]
for a universal constant $C>0$. Applying the backward Gr\"onwall
inequality in Lemma~\ref{lemma:gronwall}, with $R=r_*(u)$, gives
\begin{equation}
f(r)
\leq
A(r)
+
Ce^{\frac{C}{2r^2}}
\int_r^{r_*(u)}\lambda^{-3}A(\lambda)\,d\lambda.
\label{eq:center-mass-after-gronwall}
\end{equation}

By the definition of the integrated gauge-invariant norms,
\[
\int_r^{r_*(u)}
\lambda^{-3}
\left(\lambda^2\MextGaugeInvAss^2(u,\lambda)\right)
\,d\lambda
=
\int_r^{r_*(u)}
\lambda^{-1}\MextGaugeInvAss^2(u,\lambda)\,d\lambda
\leq
\mathcal G_{-1}^{2}(u,r).
\]
Moreover, by the monotonicity of the integrated norms,
\[
\begin{aligned}
\int_r^{r_*(u)}\lambda^{-3}A(\lambda)\,d\lambda
\lesssim{}&
\mathcal G_{-1}^{2}(u,r)
+r^{-2}\mathcal G_0^{11}(u,r)+
\frac{\mathscr E_*^N+\mathscr E_0^{10}}
     {r^2u^{1+\dec}}.
\end{aligned}
\]
Since $r\geq r_0$ is sufficiently large,
$e^{C/(2r^2)}\lesssim1$, 
the integral contribution in
\eqref{eq:center-mass-after-gronwall} is bounded by $A(r)$. Therefore,
\[
r^5\left|(\ov{\DD}\c B)_{\ell=1}\right|
\lesssim
r^2\MextGaugeInvAss^{2}
+\mathcal G_0^{11}
+\frac{\mathscr E_*^N+\mathscr E_0^{10}}
       {u^{1+\dec}},
\]
which proves the lemma.
\end{proof}

We are finally ready to prove
\zcref{Prop:estimatesforBPXhZcHc}.

\begin{proof}[Proof of
\zcref{Prop:estimatesforBPXhZcHc}]
From \zcref{eq:h0hpm:estimate}, we have
\begin{align}
  \int_r^{r_*(u)}
  \lambda^2
  \left|(\ov{\DD}\c B)_{\ell=1}\right|
  \,d\lambda
  \lesssim{}&\int_r^{r_*(u)}
              \lambda^{-1}\MextGaugeInvAss^2(u,\lambda)\,d\lambda \nonumber\\
            &+ \int_r^{r_*(u)}
              \lambda^{-3}
              \left(
              \mathcal G_0^{11}(u,\lambda)
              \right)
              \,d\lambda \nonumber\\
            &+ \int_r^{r_*(u)}
              \frac{\mathscr E_*^N+\mathscr E_0^{10}}
              {\lambda^3u^{1+\dec}}
              \,d\lambda\nonumber\\
  \lesssim{}& r^{-2}\mathcal G_0^{11}
              +\mathcal G_{-1}^{9}
              +\frac{\mathscr E_*^N+\mathscr E_0^{10}}
              {r^2u^{1+\dec}}.
              \label{eq:integrated-center-mass-final-simplified}
\end{align}

Substituting
\zcref{eq:integrated-center-mass-final-simplified} into
\zcref{eq:PFc-ell-0-decay, eq:bound-for-BBF}, we obtain, for $3\leq k\leq N-19$
\begin{equation}
\begin{split}
\|(\PFc)_{\ell=0}\|_{\infty,k}
\lesssim{}&
r^{-2}\mathcal G_0^{k+9}
+\frac{\mathscr E_*^N+\mathscr E_0^{k+8}}
       {r^{2+\de}u^{1+\dec}}.
\end{split}
\label{eq:control-PFc-ell0-final}
\end{equation}
Moreover, for every $3\leq k\leq N-18$,
\begin{equation}
\begin{split}
\|\BBF\|_{\infty,k}
\lesssim{}&
r^{-1}\mathcal G_0^{k+8}
+\frac{\mathscr E_*^N+\mathscr E_0^{k+7}}
       {ru^{1+\dec}}.
\end{split}
\label{eq:control-BBF-final}
\end{equation}

We now substitute
\eqref{eq:h0hpm:estimate},
\eqref{eq:control-PFc-ell0-final}, and
\eqref{eq:control-BBF-final} into
\zcref{prop:firstcontrolofBPcXhZcHcDDcosth} and obtain \zcref{eq:Prop.estimatesforBPXhZcHc1, eq:Prop-estimatesforBPXhZcHc-PFc, eq:Prop-estimatesforBPXhZcHc-H-DDcosth} for $3\leq k\leq N-19$.
The corresponding estimates at lower regularity follow from the case
$k=3$ by monotonicity of the norms in the regularity index.

It remains to control the $\nab_3$ derivatives. For any horizontal
tensor $U$, Corollary
\ref{cor:decompositionofnab3inLiebTnab4andlot} gives
\[
\nab_3U
=
2\Lieb_\T U
+O(r^{-1})\dk^{\leq1}U
+\Ga_b\c U.
\]
Applying this identity to
\[
U\in\{B,\Pc,\BF,\Xh,\Zc,\PFc\},
\]
and using
\zcref{eq:Prop.estimatesforBPXhZcHc1, eq:Prop-estimatesforBPXhZcHc-PFc},
the previously established estimates for their $\Lieb_\T$ derivatives,
and the bootstrap bound for $\Ga_b$, yields
\zcref{eq:Prop.estimatesforBPXhZcHc2}.

This completes the proof of
\zcref{Prop:estimatesforBPXhZcHc}.
\end{proof}


\section{Control of the remaining quantities}\label{sec:last-section}

In this section we complete the proof of
\zcref{final-theorem}. Building on
\zcref{Prop:estimatesforBPXhZcHc} and the estimates already
obtained, two tasks remain. First, we establish the
$u^{-1-\dec}$ decay for $\trXbc$ and for the remaining quantities in
$\Gab$; this completes the corresponding decay estimates for the full
collections $\Gag$ and $\Gab$. Second, we derive the complementary
$u^{-\frac12-\dec}$ decay estimates for the quantities in $\Gag$.
These two steps are carried out in the following subsections.

\subsection{The \texorpdfstring{$u^{-1-\dec}$}{}-decay for $\trXbc$ and $\Gab$}


We now recover the $u^{-1-\dec}$ decay for $\trXbc$ and the $\Gab$ quantities.

\begin{proposition}
\label{Proposition:remaining.estimatesMext}
We have on $\Mext$, for every $3\leq k\leq N-21$,
\begin{align}
\label{eq:remaining-trXbc}
\|\trXbc\|_{\infty,k}
\lesssim{}&
r^{-1}\mathcal G_0^{k+9}
+\frac{\mathscr E_*^N+\mathscr E_0^{k+8}}
       {ru^{1+\dec}},
\\
\label{eq:remaining-nab3-trXbc}
\|\nab_3\trXbc\|_{\infty,k}
\lesssim{}&
r^{-2}\mathcal G_0^{k+11}
+\frac{\mathscr E_*^N+\mathscr E_0^{k+10}}
       {r^2u^{1+\dec}},
\\
\label{eq:remaining-Gab}
\|\Gab\|_{\infty,k}
\lesssim{}&\MextGaugeInvAss^{k+5}+
r^{-1}\mathcal G_0^{k+11}
+\frac{\mathscr E_*^N+\mathscr E_0^{k+10}}
       {ru^{1+\dec}}.
\end{align}
\end{proposition}

The corresponding estimates at lower regularity, $0\leq k\leq2$,
follow from the case $k=3$ by monotonicity of the norms in the
regularity index.

\begin{proof}
We proceed in three steps. We first introduce the collections of
quantities that have already been estimated:
\begin{align*}
\Gamma_0
&\vcentcolon=
\ImprovedQty\cup\{\trXc\},\\
\Gamma_{\mathrm{std}}
&\vcentcolon=
\left\{
\Hc,\widecheck{\DD\cos\theta},\BBF
\right\}.
\end{align*}
We then divide the remaining unweighted quantities into the triangular
hierarchy
\begin{align*}
\Gamma_1
\vcentcolon=\Big\{&
\Bb,\ \ombc,\
\DD\hot\Jk,\
\widecheck{\ov\DD\c\Jk},\
\DD\hot\Jk_\pm,\
\widecheck{\ov\DD\c\Jk_\pm},\
\widecheck{\DD(J^{(\pm)})},\
\widecheck{\DD u},\
e_3(\cos\theta)
\Big\},
\\
\Gamma_2
\vcentcolon=\Big\{&
\trXbc,\ \Xbh,\
\widecheck{e_3(r)},\
\widecheck{e_3(u)},\
\widecheck{e_3(J^{(\pm)})}
\Big\},
\\
\Gamma_3
\vcentcolon=\Big\{&
\Xib,\ \Ab,\
\widecheck{\nab_3\Jk},\
\widecheck{\nab_3\Jk_\pm}
\Big\}.
\end{align*}
Every quantity in $\Gamma_i$ can be estimated from
$\Gamma_0$, $\Gamma_{\mathrm{std}}$, and the quantities in
$\Gamma_j$, $j<i$.
More precisely, for each $U\in\Gamma_i$, $i\geq1$, the equations in
\zcref{LEMMA:LINEARIZED-NULLSTR, LEMMA:OTHERLINEARIZEDQUANT} have one of the forms
\[
\nab_4U+\frac{c_U}{q}U=F_U,
\qquad
\nab_4U+\frac{c_U}{\ov q}U=F_U,
\qquad\text{or}\qquad
\nab_4U+\Re\left(\frac{c_U}{q}\right)U=F_U,
\]
for some $c_U\in\{0,1,2\}$, where $F_U$ depends only on
\[
\Gamma_0,\qquad
\Gamma_{\mathrm{std}},\qquad
\Gamma_j,\quad j<i,
\]
together with the gauge-invariant source terms and quadratic terms.

\paragraph{Step 1: Estimates for $\Gamma_1$.}

We first estimate $\ombc$, for which we retain a slightly stronger
bound than the one required in the proposition. Its transport
equation is
\[
\nab_4\ombc
=
\Re(\Pc)
+O(r^{-2})(\PFc,\Zc,\Hc)
+\Gab\c\Gag.
\]
Hence, applying  \zcref{Lemma:TransportMext},
\begin{align*}
\|\ombc\|_{\infty,k}(u,r)
\lesssim{}&
\|\ombc\|_{\infty,k}(u,r_*(u))\\
&+
\int_r^{r_*(u)}
\Big(
 \|\Pc\|_{\infty,k}
 +\lambda^{-2}
  \|(\PFc,\Zc,\Hc)\|_{\infty,k}
 +\|\Gab\c\Gag\|_{\infty,k}
\Big)(u,\lambda)\,d\lambda.
\end{align*}
Using the estimates on $\Sigma_*$, the bounds for
$\Gamma_0$ and $\Gamma_{\mathrm{std}}$, and the bootstrap assumptions,
we obtain the stronger estimate
\begin{equation}
\begin{split}
\|\ombc\|_{\infty,k}(u,r)
\lesssim{}&
\frac{\mathscr E_*^N}{r_*(u)u^{1+\dec}}
+r^{-2}\mathcal G_0^{k+9}(u,r)
+\mathcal G_{-1}^{k+7}(u,r)+
\frac{\mathscr E_*^N+\mathscr E_0^{k+8}}
     {r^2u^{1+\dec}}.
\end{split}
\label{eq:strong-ombc-hierarchy}
\end{equation}
which implies the collective bound for $\ombc$. We retain the more precise
form here because its integral in $r$ is used in
Step~3.

The remaining equations at this level are summarized below:
\[
\begin{array}{c|c|l}
U & c_U & F_U\text{, up to quadratic terms}\\
\hline
\Bb
&2&
-\DD\Pc
+O(r^{-3})\dk^{\leq1}\PFc
+O(r^{-3})(\BF,\BBF,\Zc)+O(r^{-4})\widecheck{\DD\cos\theta}
\\[1mm]
\DD\hot\Jk,\ 
\widecheck{\ov\DD\c\Jk}
&2&
O(r^{-1})B
+O(r^{-3})\BF
+O(r^{-2})(\trXc,\Xh,\Zc)
+O(r^{-3})\widecheck{\DD\cos\theta}
\\[1mm]
\DD\hot\Jk_\pm,\ 
\widecheck{\ov\DD\c\Jk_\pm}
&2&
O(r^{-1})B
+O(r^{-3})\BF
+O(r^{-2})(\trXc,\Xh,\Zc)
+O(r^{-3})\widecheck{\DD\cos\theta}
\\[1mm]
\widecheck{\DD(J^{(\pm)})}
&1&
O(r^{-1})(\trXc,\Xh)
\\[1mm]
\widecheck{\DD u}
&1&
O(r^{-1})(\trXc,\Xh)
\\[1mm]
e_3(\cos\theta)
&0&
O(r^{-1})(\Hc,\Zc)
+O(r^{-2})\widecheck{\DD\cos\theta}.
\end{array}
\]
In each row, the omitted terms are quadratic bootstrap errors of the
form $\Gab\c\Gag$ or $\Gab\c\Gab$.

Applying \zcref{Lemma:TransportMext} to the equations in the
preceding table, using the estimates on $\Sigma_*$, the bounds for
$\Gamma_0$ and $\Gamma_{\mathrm{std}}$, and the bootstrap
assumptions, we obtain, for $3\leq k\leq N-20$,
\begin{equation}
\begin{split}
&
\|r\Bb,\ombc,
r\DD\hot\Jk,
r\widecheck{\ov\DD\c\Jk},
r\DD\hot\Jk_\pm,
r\widecheck{\ov\DD\c\Jk_\pm}, \widecheck{\DD(J^{(\pm)})},
\widecheck{\DD u},
e_3(\cos\theta)\|_{\infty,k}\\
&\qquad\lesssim
r^{-1}\mathcal G_0^{k+10}
+\frac{\mathscr E_*^N+\mathscr E_0^{k+9}}
       {ru^{1+\dec}}.
\end{split}
\label{eq:Gamma1-hierarchy-bound}
\end{equation}

For later use in the estimate of $\trXbc$, we retain the stronger
bound furnished directly by the $c=2$ transport equations:
\begin{equation}
\begin{split}
&
\|\DD\hot\Jk,
\widecheck{\ov\DD\c\Jk},
\DD\hot\Jk_\pm,
\widecheck{\ov\DD\c\Jk_\pm}\|_{\infty,k}\lesssim
r^{-2}\mathcal G_0^{k+9}
+\frac{\mathscr E_*^N+\mathscr E_0^{k+8}}
       {r^2u^{1+\dec}}.
\end{split}
\label{eq:strong-angular-J-hierarchy}
\end{equation}

\paragraph{Step 2: Estimates for $\Gamma_2$.}

We begin with $\trXbc$. Its transport equation \zcref{eq:nab4:trXb}
is
\[
    \nab_4\widecheck{\tr\Xb}
    +\frac{1}{q}\trXbc
    ={} -\DD\c\ov{\Zc}
         +2\ov{\Pc }+O(r^{-1})\big(\trXc, \widecheck{\DD\c\ov{\Jk}}\big)
         +O(r^{-2})\Zc
         +O(r^{-3})\widecheck{\DD(\cos\th)}
         +\Ga_b\c\Ga_g,
\]
Applying \zcref{Lemma:TransportMext}, and using
\zcref{eq:strong-angular-J-hierarchy} together with the estimates for
$\Gamma_0$ and $\Gamma_{\mathrm{std}}$, gives
\begin{equation}
\|\trXbc\|_{\infty,k}(u,r)
\lesssim
r^{-1}\mathcal G_0^{k+9}(u,r)
+\frac{\mathscr E_*^N+\mathscr E_0^{k+8}}
       {ru^{1+\dec}}.
\label{eq:trXbc-hierarchy-bound}
\end{equation}
The remaining equations at this level have the following principal
sources:
\[
\begin{array}{c|c|l}
U & c_U & F_U\text{, up to quadratic terms}\\
\hline
\Xbh
&1&
-\frac12\DD\hot\Zc
+O(r^{-1})\Xh
+O(r^{-1})\DD\hot\Jk+O(r^{-3})\widecheck{\DD\cos\theta}
\\[1mm]
\widecheck{e_3(r)}
&0&
-2\ombc
\\[1mm]
\widecheck{e_3(u)}
&0&
O(r^{-1})(\Hc,\Zc)
+O(r^{-2})\widecheck{\DD u}
\\[1mm]
\widecheck{e_3(J^{(\pm)})}
&0&
O(r^{-2})\widecheck{\DD(J^{(\pm)})}
+O(r^{-1})(\Zc,\Hc).
\end{array}
\]
Applying Lemma~\ref{Lemma:TransportMext} to the remaining equations at
this level, and using
\zcref{eq:strong-ombc-hierarchy, eq:Gamma1-hierarchy-bound},
the estimates for $\Gamma_0$ and $\Gamma_{\mathrm{std}}$, and the
bounds on $\Sigma_*$, we obtain, for $3\leq k\leq N-20$,
\begin{equation}
\begin{split}
&
\|\Xbh,
r^{-1}\widecheck{e_3(r)},
r^{-1}\widecheck{e_3(u)},
\widecheck{e_3(J^{(\pm)})}\|_{\infty,k}\lesssim
r^{-1}\mathcal G_0^{k+10}
+\frac{\mathscr E_*^N+\mathscr E_0^{k+9}}
       {ru^{1+\dec}}.
\end{split}
\label{eq:Gamma2-hierarchy-bound}
\end{equation}

\paragraph{Step 3: Estimates for $\Gamma_3$.}

The transport equation for $\Xib$ is
\[
\nab_4\Xib+\frac1q\Xib
=
O(r^{-1})\dkb^{\leq1}\ombc
+O(r^{-2})(\Zc,\Hc,\trXbc)
+O(r^{-3})\widecheck{\DD\cos\theta}
+\Gab\c(\ombc,\Gag).
\]
Applying \zcref{Lemma:TransportMext}, we obtain
\begin{align*}
r\|\Xib\|_{\infty,k}
\lesssim{}&
r_*\|\Xib\|_{\infty,k}(u,r_*)\\
&+
\int_r^{r_*}
\Big(
 \|\dkb^{\leq1}\ombc\|_{\infty,k}
 +\lambda^{-1}
  \|(\Zc,\Hc,\trXbc)\|_{\infty,k}
 +\lambda^{-2}
  \|\widecheck{\DD\cos\theta}\|_{\infty,k}
 +\lambda\|\Gab\c(\ombc,\Gag)\|_{\infty,k}
\Big)\,d\lambda.
\end{align*}
The finer bound
\zcref{eq:strong-ombc-hierarchy}, together with
\zcref{eq:trXbc-hierarchy-bound} and the estimates for
$\Gamma_0\cup\Gamma_{\mathrm{std}}$, makes the right-hand side
integrable and gives
\begin{equation}
\begin{split}
\|\Xib\|_{\infty,k}
\lesssim{}&
r^{-1}\mathcal G_0^{k+10}+
\frac{\mathscr E_*^N+\mathscr E_0^{k+9}}
     {ru^{1+\dec}},
\qquad
3\leq k\leq N-20.
\end{split}
\label{eq:Xib-hierarchy-bound}
\end{equation}

The remaining equations at this level are
\[
\begin{array}{c|c|l}
U & c_U & F_U\text{, up to lower-order terms}\\
\hline
\Ab
&1&
O(r^{-1})\dkb^{\leq1}\Bb
+O(r^{-3})\Xbh
+O(r^{-3})\dk^{\leq1}\BBF
\\[1mm]
\widecheck{\nab_3\Jk},\
\widecheck{\nab_3\Jk_\pm}
&1&
O(r^{-3})
 \bigl(\widecheck{e_3(r)},e_3(\cos\theta)\bigr)
+O(r^{-2})
 \bigl(\ombc,\Hc,\Zc,\widecheck{\nab\Jk}\bigr)
+O(r^{-1})\Pc.
\end{array}
\]
Using
\zcref{eq:Gamma1-hierarchy-bound, eq:Gamma2-hierarchy-bound}, and applying
\zcref{Lemma:TransportMext} to the equations for the quantities in
$\Gamma_3$, we obtain, for $3\leq k\leq N-21$,
\begin{equation}
\begin{split}
&
\|\Xib,\Ab,
r\widecheck{\nab_3\Jk},
r\widecheck{\nab_3\Jk_\pm}\|_{\infty,k}\lesssim
r^{-1}\mathcal G_0^{k+11}
+\frac{\mathscr E_*^N+\mathscr E_0^{k+10}}
       {ru^{1+\dec}}.
\end{split}
\label{eq:Gamma3-hierarchy-bound}
\end{equation}
Together with the estimates already available for
$\Gamma_{\mathrm{std}}$ in \zcref{eq:Prop-estimatesforBPXhZcHc-H-DDcosth}, this proves that
the claimed collective estimate
for $\Gab$.

It remains to estimate $\nab_3\trXbc$. From
\zcref{eq:nab-3-trXbc},
\[
\nab_3\trXbc
=
O(r^{-1})
\bigl(
 \dkb^{\leq1}\Xib,\trXbc,\ombc
\bigr)
+
O(r^{-2})
\bigl(
 \widecheck{e_3(r)},e_3(\cos\theta)
\bigr)
+\Gab\c\Gab.
\]
Using
\zcref{eq:strong-ombc-hierarchy, eq:trXbc-hierarchy-bound, eq:Gamma2-hierarchy-bound, eq:Gamma3-hierarchy-bound}, together with the bootstrap
assumptions, gives
\begin{equation}
\begin{split}
\|\nab_3\trXbc\|_{\infty,k}
\lesssim{}&
r^{-2}\mathcal G_0^{k+11}+
\frac{\mathscr E_*^N+\mathscr E_0^{k+10}}
     {r^2u^{1+\dec}},
\qquad
3\leq k\leq N-21.
\end{split}
\label{eq:nab3-trXbc-hierarchy-bound}
\end{equation}
This completes the proof.
\end{proof}


\subsection{The \texorpdfstring{$u^{-\frac12-\dec}$}{}
decay estimates for $\Gag$}

We now establish the complementary $u^{-\frac12-\dec}$ decay
for the $\Gag$ quantities.

\begin{proposition}
\label{Proposition:estimatesforBPcXhZc-halfdecayinu}
We have on $\Mext$, for every $3\leq k\leq N-21$,
\begin{equation}
\begin{split}
\|\Gag\|_{\infty,k}
\lesssim{}&
\frac{r_*\mathcal G_*^{k}}{r}
+\frac{r_*^2\mathcal G_*^{k+2}}{r^2}
+\MextGaugeInvAss^{k+4}+
r^{-2}\mathcal G_1^{k+8}
+\frac{\mathscr E_*^N+\mathscr E_0^{k+8}}
       {r^2u^{\frac12+\dec}}.
\end{split}
\label{eq:half-u-decay-Gag}
\end{equation}
Moreover,
\begin{align}
\begin{split}
\|B,r^{-1}\BF\|_{\infty,k}
\lesssim{}&
r\|\nab_3A\|_{\infty,k+1}
+\|A\|_{\infty,k+1}+
r^2\|\mathfrak B\|_{\infty,k+2} \\
&+\frac{r_*^2\mathcal G_*^{k+1}}{r^4}
+r^{-2}\MextGaugeInvAss^{k+4}
+r^{-4}\mathcal G_1^{k+8}
+\frac{\mathscr E_*^N+\mathscr E_0^{k+7}}
{r^{\frac 7 2 +\de}u^{\frac 1 2+\dec}},
\label{eq:B-BF-half-decay-final}
\end{split}
\end{align}
\end{proposition}

The corresponding estimates for $0\leq k\leq2$ follow from the case
$k=3$ by monotonicity of the norms in the regularity index.

\begin{proof}
The proof consists of an elliptic estimate for $B$, followed by a
triangular sequence of outgoing transport estimates.

\paragraph{Step 1: Estimate for $\Xh$.}
Applying \zcref{Lemma:TransportMext} to \zcref{eq:nab4:Xh}, using the boundary estimate
on $\Sigma_*$, the definition of $\MextGaugeInvAss$, and the bootstrap
assumptions, gives
\begin{equation}
\|\Xh\|_{\infty,k}
\lesssim
\frac{r_*^2\mathcal G_*^k}{r^2}
+r^{-2}\mathcal G_1^k
+\frac{\mathscr E_*^N+\mathscr E_0^k}
       {r^2u^{\frac12+\dec}}.
\label{eq:half-u-decay-Xh}
\end{equation}

\paragraph{Step 2: Elliptic estimates for $B$ and $\BF$.}

The Bianchi identity \zcref{eq:bianchi:nab-3-A}, the definition of the
gauge-invariant norms, and \zcref{eq:control-BF-B} give
\begin{align*}
    \DD\hot B
&=
2\nab_3A+O(r^{-1})A
+O(r^{-2})B
+O(r^{-3})\Xh
+O(r^{-3})\dk^{\leq1}\BF
+\dk^{\leq 1}(\Gag \c \BF) + r^{-1}\Gag \c \Gag\\
&=O(r^{-2})\dkb^{\leq 1}B+O(r^{-3})\Xh+
2\nab_3A+O(r^{-1})A
+O(1)\dk^{\leq1}\mathfrak{B}
+\mathcal R_B
\end{align*}
where the bootstrap
assumptions \zcref{Ref-bA-7/2} give
\[
\|\mathcal R_B\|_{\infty,j}= \|\dk^{\leq 1}(\Gag \c \BF) + r^{-1}\Gag \c \Gag\|_{\infty, j}
\lesssim 
\frac{\mathscr E_0^{j+1}}
     {r^{\frac{9}{2}+\de}u^{\frac 1 2+\dec}}.
\]
Commuting with $\dkb^{k+1}$ we obtain
\begin{align*}
\|\dkb^{\leq k+1}\DD\hot B\|_{L^2(S)}
\lesssim{}& r^{-2}\|\dkb^{\leq k+2}B\|_{L^2(S)}
+r^{-3}\|\dkb^{\leq k+1}\Xh\|_{L^2(S)}\\
&+\|\dkb^{\leq k+1}\nab_3A\|_{L^2(S)}
+r^{-1}\|\dkb^{\leq k+1}A\|_{L^2(S)}+\|\dkb^{\leq k+2}\mathfrak B\|_{L^2(S)}
+\mathcal R^{(2)}_{B,k},
\end{align*}
where
\[
\mathcal R_{B,k}^{(2)}
\vcentcolon=
\|\dkb^{\leq k+1}\mathcal R_B\|_{L^2(S)}\lesssim
\frac{\mathscr E_0^{k+2}}
     {r^{\frac 7 2 +\de}u^{\frac 1 2+\dec}}.
\]

We next replace $\DD$ by the operator $\DD'$ associated with the
integrable horizontal structure. By
\zcref{lem:frame-derivative-comparison}, we have
\begin{align*}
\DD'\hot B
={}&
\DD\hot B
+O(r^{-3})\dkb^{\leq1}B
+O(r^{-1})\Lieb_\T B
+r^{-1}\Ga_b\c\dk^{\leq1}B.
\end{align*}
Commuting this identity with $(\dkb')^{\leq k+1}$ and applying
\zcref{eq:M4:LieT-B-improvement} to $\Lieb_\T B$ and \zcref{eq:half-u-decay-Xh} to $\Xh$, we obtain from
the above
\begin{align}
\|(\dkb')^{\leq k+1}\DD'\hot B\|_{L^2(S)}
\lesssim{}&
r^{-2}\|(\dkb')^{\leq k+2}B\|_{L^2(S)}
\nonumber\\
&+
r\|\nab_3A\|_{\infty,k+1}
+\|A\|_{\infty,k+1}+
r\|\mathfrak B\|_{\infty,k+2} \nonumber\\
&+\frac{r_*^2\mathcal G_*^{k+1}}{r^4}
+r^{-3}\MextGaugeInvAss^{k+4}
+r^{-4}\mathcal G_0^{k+5}+r^{-4}\mathcal G_1^{k+1}
+\frac{\mathscr E_*^N+\mathscr E_0^{k+4}}
{r^{\frac 7 2+\de}u^{\frac 12+\dec}}.
\label{eq:L2-Dprimehot-B-half-decay}
\end{align}
Applying the Hodge estimate
\zcref{eq:Hodge-estimateDDs_2:1-form:ell=1}, we find
\begin{align*}
\|(\dkb')^{\leq k+2}B\|_{L^2(S)}
\lesssim{}&r^2\left|(\ov\DD'\c B)_{\ell=1}\right|+
r^{-1}\|(\dkb')^{\leq k+2}B\|_{L^2(S)}
\\
&+r^2\|\nab_3A\|_{\infty,k+1}
+r\|A\|_{\infty,k+1}+
r^2\|\mathfrak B\|_{\infty,k+2} \\
&+\frac{r_*^2\mathcal G_*^{k+1}}{r^3}
+r^{-2}\MextGaugeInvAss^{k+4}
+r^{-3}\mathcal G_0^{k+5}+r^{-3}\mathcal G_1^{k+1}
+\frac{\mathscr E_*^N+\mathscr E_0^{k+4}}
{r^{\frac 5 2+\de}u^{\frac 12+\dec}}.
\end{align*}
The comparison between $\DD'$ and $\DD$ from \zcref{lem:frame-derivative-comparison}, together with
\zcref{eq:M4:LieT-B-improvement}, shows that replacing
$(\ov\DD'\c B)_{\ell=1}$ by $(\ov\DD\c B)_{\ell=1}$ produces terms
already contained in the right-hand side.
Moreover, for $r_0$ sufficiently large, the first term on the right-hand side
is absorbed into the left-hand side. Therefore, using the bound for $(\ov\DD\c B)_{\ell=1}$ in  \zcref{eq:h0hpm:estimate} we arrive to
\begin{align*}
\|(\dkb')^{\leq k+2}B\|_{L^2(S)}
\lesssim{}&r^2\|\nab_3A\|_{\infty,k+1}
+r\|A\|_{\infty,k+1}+
r^2\|\mathfrak B\|_{\infty,k+2} \\
&+\frac{r_*^2\mathcal G_*^{k+1}}{r^3}
+r^{-1}\MextGaugeInvAss^{k+4}
+r^{-3}\mathcal G_1^{k+8}
+\frac{\mathscr E_*^N+\mathscr E_0^{k+7}}
{r^{\frac 5 2 +\de}u^{\frac 1 2+\dec}}
\end{align*}
where we used \zcref{eq:comparison-Gp-Gq} to bound $\mathcal G_{-1}^{9} \leq r^{-2} \mathcal G_1^{k+6}$ and $r^{-3} \mathcal G_0^{11} \leq r^{-3} \mathcal G_0^{k+8}\leq r^{-4} \mathcal G_1^{k+8}$ for $k \geq 3$.

Applying Sobolev inequality on $S$
we obtain
\begin{align*}
\|B\|_{\infty, k}
\lesssim{}&r\|\nab_3A\|_{\infty,k+1}
+\|A\|_{\infty,k+1}+
r\|\mathfrak B\|_{\infty,k+2} \\
&+\frac{r_*^2\mathcal G_*^{k+1}}{r^4}
+r^{-2}\MextGaugeInvAss^{k+4}
+r^{-4}\mathcal G_1^{k+8}
+\frac{\mathscr E_*^N+\mathscr E_0^{k+7}}
{r^{\frac 7 2 +\de}u^{\frac 1 2+\dec}}
\end{align*}

Finally, using the bootstrap assumptions to bound
\begin{align*}
r^{-1}\|\BF\|_{\infty, k}
\lesssim&
\|B\|_{\infty, k}+r^2\|\mathfrak B\|_{\infty, k}
+r\dk^{\leq k}\bigl|\Ga_g\c(B,r^{-1}\BF)\bigr|\\
\lesssim&
\|B\|_{\infty, k}+r^2\|\mathfrak B\|_{\infty, k}
+\frac{\mathscr E_0^{k}}{r^4 u^{1+2\dec}},
\end{align*}
and combining with the above we obtain the stronger bound \zcref{eq:B-BF-half-decay-final}. In particular, by bounding the first line of \zcref{eq:B-BF-half-decay-final} by $r^{-1}\MextGaugeInvAss^{k+1}$, it gives 
\begin{align}\label{eq:half-u-decay-B-BF}
    \|B,r^{-1}\BF\|_{\infty,k}
\lesssim{}&
\frac{r_*^2\mathcal G_*^{k+1}}{r^4}
+r^{-1}\MextGaugeInvAss^{k+4}
+r^{-4}\mathcal G_1^{k+8}
+\frac{\mathscr E_*^N+\mathscr E_0^{k+7}}
{r^{\frac 7 2 +\de}u^{\frac 1 2+\dec}},
\end{align}
which implies the bound \zcref{eq:half-u-decay-Gag} for $(rB, \BF)$.

\paragraph{Step 3: Transport estimates for the remaining quantities.}

The remaining quantities satisfy the triangular system
\begin{align*}
\nab_4\Zc+\frac2q\Zc
={}&
-B+O(r^{-2})(\BF, \Xh,\trXc)
+\Gag\c\Gag,
\\
\nab_4\PFc+\frac2{\ov q}\PFc
={}&
O(r^{-1})\dkb^{\leq1}\BF
+O(r^{-2})\trXc
+\Gag\c\Gag,
\\
\nab_4\Pc+\frac3q\Pc
={}&
O(r^{-1})\dkb^{\leq1}B
+O(r^{-3})\trXc
+O(r^{-3})\dk^{\leq1}(\BF,\PFc)\\
&\quad
+r^{-1}\Gag\c\Gag
+\Gab\c A,
\\
\nab_4\trXbc+\frac1q\trXbc
={}&
r^{-1}\dkb^{\leq1}\Zc
+\ov\Pc
+O(r^{-1})\trXc\\
&\quad
+O(r^{-1})\widecheck{\DD\c\ov\Jk}
+O(r^{-3})\widecheck{\DD(\cos\th)}
+\Gab\c\Gag.
\end{align*}
We apply \zcref{Lemma:TransportMext} successively in the order
\[
\Zc,\qquad \PFc,\qquad \Pc,\qquad \trXbc.
\]
Using \zcref{eq:half-u-decay-Xh,eq:half-u-decay-B-BF}, the estimate for $\trXc$, the auxiliary
angular estimate \zcref{eq:strong-angular-J-hierarchy}, the bounds from
\zcref{Proposition:remaining.estimatesMext}, the bootstrap
assumptions, and the boundary estimates on $\Sigma_*$, we obtain
\begin{align}
\|\Zc\|_{\infty,k}
\lesssim{}&
\frac{r_*^2\mathcal G_*^{k+1}}{r^2}
+r^{-2}\mathcal G_1^{k+4}
+\frac{\mathscr E_*^N+\mathscr E_0^{k+7}}
       {r^2u^{\frac12+\dec}},
\label{eq:half-u-decay-Zc}
\\
\|\Pc\|_{\infty,k}
+r^{-1}\|\PFc\|_{\infty,k}
\lesssim{}&
\frac{r_*^2\mathcal G_*^{k+2}}{r^3}
+r^{-3}\mathcal G_1^{k+5}
+\frac{\mathscr E_*^N+\mathscr E_0^{k+8}}
       {r^3u^{\frac12+\dec}},
\label{eq:half-u-decay-P-PF}
\\
\|\trXbc\|_{\infty,k}
\lesssim{}&
\frac{r_*\mathcal G_*^{k}}{r}
+\frac{r_*^2\mathcal G_*^{k+2}}{r^2}
+r^{-2}\mathcal G_1^{k+5}+
\frac{\mathscr E_*^N+\mathscr E_0^{k+8}}
       {r^2u^{\frac12+\dec}}.
\label{eq:half-u-decay-trXbc}
\end{align}

The estimates for $rA$ and $\trXc$ follow directly from the definition
of $\MextGaugeInvAss$ and the previously established estimate for
$\trXc$. Combining these bounds with
\zcref{eq:half-u-decay-Xh,eq:half-u-decay-B-BF,eq:half-u-decay-Zc,eq:half-u-decay-P-PF,eq:half-u-decay-trXbc} gives
\zcref{eq:half-u-decay-Gag}. This completes the proof.
\end{proof}

\appendix 

\section{Derivation of the equations}

\subsection{Proof of \zcref{LEMMA:LINEARIZED-NULLSTR}}
\label{appendix: Proof of Lemma-ref{LEMMA:LINEARIZED-NULLSTR}}


The proof relies on the null structure equations, Maxwell equations
and Bianchi identities, the definition of the linearized quantities
and of $\Ga_g$ and $\Ga_b$ and the following
identities
\begin{eqnarray*}
e_4(r)=1, \qquad e_4(\th)=0, \qquad \nab_4\Jk=-\frac{1}{q}\Jk, \qquad e_4(q)=1, \qquad e_4(\ov{q})=1, \qquad \nab(r)=0.
\end{eqnarray*}
 We collect here the proof for the equations which are different or new with respect to the vacuum case in Kerr, see Lemma 6.15 in \cite{klainermanKerrStabilitySmall2023}.

The proof of the null structure equations is identical to Kerr, noticing that 
\begin{align*}
    B\pm \ov{\PF}\BF=B\pm \frac{Q}{q^2}\BF + \Gag \c \Gag, \qquad 2\rhoF \rhoFc = \frac{2Q}{|q|^4}\Re(q^2) \Re(\PFc).
\end{align*}

We now derive the linearization of the Maxwell equations. 
From
  \begin{align*}
          \nab_4 \BBF+ \DD\ov{\PF}={}&- \frac{1}{2} \tr X \BBF+2\ov{\PF} Z +\frac{1}{2} \Xbh \c \ov{\BF},
          \end{align*}
we infer 
 \begin{eqnarray*}
 \nab_4 \BBF+ \DD\ov{\PFc}&=&- \frac{1}{q}  \BBF+O(r^{-2})\PFc+O(r^{-2})\Zc -\DD\left(\frac{Q}{q^2}\right)+\frac{2Q}{q^2}\frac{a\ov{q}}{|q|^2}\Jk +\Ga_b\c\Ga_g \\
 &=&- \frac{1}{q}  \BBF+O(r^{-2})\PFc+O(r^{-2})\Zc +O(r^{-3})\widecheck{\DD(\cos\th)} +\Ga_b\c\Ga_g.
\end{eqnarray*}

From
    \begin{align*}
    \nab_4 \PF- \frac{1}{2}\ov{\DD} \c \BF={}&- \ov{\tr X} \PF,
  \end{align*}
we infer
    \begin{align*}
    \nab_4 \PFc- \frac{1}{2}\ov{\DD} \c \BF={}&-\frac{2}{\ov{q}} \PFc+O(r^{-2})\trXc-\nab_4 \big(\frac{Q}{\ov{q}^2} \big)-\frac{2Q}{\ov{q}^3}+\Gag \c \Gag\\
    ={}&-\frac{2}{\ov{q}} \PFc+O(r^{-2})\trXc+\Gag \c \Gag,
  \end{align*}
as stated.

\subsection{Proof of \zcref{PROP: EQFORRENORMALIZED.QUANTITIES}}
\label{app:proof-renormalized-transport}

\begin{proof}
We prove separately the three transport equations in
\zcref{PROP: EQFORRENORMALIZED.QUANTITIES}. Throughout
the proof, all unlabelled error terms are understood pointwise.

\paragraph{The equation for $[\Hc]_{\mathrm{ren}}$.}
Using the equations for $\nab_4\Hc$ and $\nab_4\Zc$, we obtain
\begin{align*}
\nab_4(\bar q\Hc-q\Zc)
={}&
(q-\bar q)B
+(q-\bar q)\frac{Q}{q^2}\BF
+\frac{a(q^2-r\bar q)}{|q|^2}\ov{\Jk}\c\widehat X
+O(r^{-1})\trXc
+r\Ga_b\c\Ga_g.
\end{align*}
The equation for $B$, together with the definition of $\mathfrak X$,
gives
\begin{align*}
\nab_4\left(
\frac{|q|^2-\bar q^{\,2}}{3}B
\right)
={}&
(\bar q-q)B
-\frac{Q}{q^2}(q-\bar q)\BF
+O(1)\dkb^{\leq1}(A,\mathfrak X)
+r\dkb^{\leq1}(\Ga_g\c\Ga_g).
\end{align*}
Finally, using the equation for $\nab_4\Xh$ and
$\nab_4\Jk=-q^{-1}\Jk$, we find
\begin{align*}
\nab_4\left(
\frac a2(q-\bar q)\ov{\Jk}\c\Xh
\right)
={}&
-\frac{a(q^2-r\bar q)}{|q|^2}\ov{\Jk}\c\widehat X
+O(r^{-1})A
+r^{-1}\Ga_g\c\Ga_g.
\end{align*}
Adding these three identities cancels the $B$, $\BF$ and
$\widehat X$ terms. By the definition of $[\Hc]_{\mathrm{ren}}$, the
result is precisely
\zcref{eq:M4:renormalized-qtys:Hren-transport-eqn}.

\paragraph{The equation for
$[\widecheck{\DD\cos\theta}]_{\mathrm{ren}}$.}
From \zcref{LEMMA:OTHERLINEARIZEDQUANT}, we have
\begin{align*}
\nab_4\left(q\widecheck{\DD\cos\theta}\right)
=
\frac i2q\ov{\Jk}\c\Xh
+O(1)\trXc
+r\Ga_b\c\Ga_g.
\end{align*}
On the other hand, the transport equation for $\Xh$, together with
$\nab_4\Jk=-q^{-1}\Jk$, gives
\begin{align*}
\nab_4\left(\frac i2|q|^2\ov{\Jk}\c\Xh\right)
=
-\frac i2q\ov{\Jk}\c\Xh
+O(r)A
+r\Ga_g\c\Ga_g.
\end{align*}
Adding the last two identities and using the definition of
$[\widecheck{\DD\cos\theta}]_{\mathrm{ren}}$ gives
\zcref{eq:M4:renormalized-qtys:DDcosren-transport-eqn}.

\paragraph{The equation for $[\Mc]_{\mathrm{ren}}$.}

We introduce the following auxiliary quantities:
\begin{align}
\mathcal F
&\vcentcolon=
(\ov q\,\ov\DD-a\ov{\Jk})
\c(\ov q^{\,3}\BF),
\label{eq:def-current-F}\\
\mathcal B
&\vcentcolon=
\ov q^{\,4}B-\frac{3Q\ov q^{\,3}}{q}\BF,
\label{eq:def-current-B}\\
\mathcal K
&\vcentcolon=
(\ov q\,\ov\DD-a\ov{\Jk})\c\mathcal B.
\label{eq:def-current-K}
\end{align}
We will also use the notation
\[
\mathcal J_B\vcentcolon=
a\ov q\,\ov{\Jk}\c\mathcal B,
\qquad
\mathcal J_F\vcentcolon=
a\ov q^{\,4}\ov{\Jk}\c\BF.
\]

We first establish the following consequences of the Maxwell
and Bianchi equations.

\begin{lemma}[Transport of the auxiliary quantities]
\label{lem:transport-auxiliary-currents}
The quantities defined in
\eqref{eq:def-current-F}--\eqref{eq:def-current-K}
satisfy
\begin{align}
\nab_4\mathcal F
={}&
O(r^3)\dkb^{\leq1}\mathfrak X
+r^3\dkb^{\leq1}(\Ga_g\c\BF),
\label{eq:transport-current-F}\\
\nab_4\mathcal B
={}&
\frac{\ov q^{\,4}}2\ov\DD\c A
+O(r^2)(A,\mathfrak X)
+r^4\Ga_g\c(A,B,r^{-1}\BF),
\label{eq:transport-current-B}\\
\begin{split}
\nab_4\mathcal K
={}&
\frac{\ov q^{\,5}}2
\ov\DD\c\ov\DD\c A
+O(r^2)\dkb^{\leq2}(A,\mathfrak X)+r^4\dkb^{\leq1}
\bigl(\Ga_g\c(A,B,r^{-1}\BF)\bigr).
\end{split}
\label{eq:transport-current-K}
\end{align}
\end{lemma}

\begin{proof}
Observe first that, by Lemma~\ref{lem:weighted-angular-commutators}
and $\nab_4(\ov q\,\ov{\Jk})=0$, we have for an
anti-self-dual horizontal one-form $U$,
\begin{align*}
[\nab_4,(\ov q\,\ov\DD-a\ov{\Jk})\c]U
&=\Ga_g\c\dkb^{\leq1}U.
\end{align*}
Equation~\eqref{eq:transport-current-F} follows by applying
the commutation formula to
\[
\nab_4(\ov q^{\,3}\BF)
=\ov q^{\,3}\mathfrak X+r^3\Ga_g\c\BF,
\]
which follows from \eqref{eq:M4:remarkable-transport}.

Next, using \eqref{eq:M4:linearized-eqns:nab4-B}
and \eqref{eq:M4:remarkable-transport}, we obtain
\begin{align*}
\nab_4(\ov q^{\,4}B)
={}&
\frac{\ov q^{\,4}}2\ov\DD\c A
-\frac{3Q\ov q^{\,3}}{q^2}\BF
+O(r^2)(A,\mathfrak X)
+r^4\Ga_g\c(A,B,r^{-1}\BF).
\end{align*}
Since
\[
\nab_4\left(-\frac{3Q\ov q^{\,3}}q\BF\right)
=
\frac{3Q\ov q^{\,3}}{q^2}\BF
+O(r^2)\mathfrak X+r^2\Ga_g\c\BF,
\]
we deduce \eqref{eq:transport-current-B}.
Finally, applying $(\ov q\,\ov\DD-a\ov{\Jk})\c$
to \eqref{eq:transport-current-B} and using the above
commutation formula gives \eqref{eq:transport-current-K}.
\end{proof}

In what follows, we denote by $\mathfrak E_M$ any error term
satisfying
\begin{equation}
\begin{split}
|\mathfrak E_M|
\lesssim{}&
|\dkb^{\leq1}\trXc|
+r|\dkb^{\leq2}(A,\mathfrak X)|
+r^2|\dkb^{\leq1}(\Ga_g\c\Ga_g)|+r^3|\Ga_b\c(A,B,r^{-1}\BF)|.
\end{split}
\label{eq:def-error-Mren}
\end{equation}
In particular, by
\eqref{eq:transport-current-F}--\eqref{eq:transport-current-K}
and $\nab_4(\ov q\,\ov{\Jk})=0$, we have schematically
\[
r^{-2}\nab_4
(\mathcal F,\mathcal K,\mathcal J_B,\mathcal J_F)
=\mathfrak E_M.
\]
Consequently, for any
$U\in\{\mathcal F,\mathcal K,\mathcal J_B,\mathcal J_F\}$
or its complex conjugate, and any scalar coefficient
$f(q,\ov q)=O(r^{-2})$, we have
\[
\nab_4(fU)=e_4(f)U+\mathfrak E_M.
\]
We will repeatedly use this observation in the computations below.

We first consider the terms involving $\Pc$ and $\PFc$.
Using \eqref{eq:M4:linearized-eqns:nab4-P} and
\eqref{eq:linearized-eqns:nab4-PFc}, we obtain
\begin{align*}
\nab_4\left(
2\ov q^{\,3}\ov{\Pc}
-4Qq\ov{\PFc}
-4Q\frac{\ov q^2}{q}\PFc
\right)={}&
\ov q^{\,3}\ov\DD\c B
-a\ov q^2\ov{\Jk}\c B
+Q\left(\frac{\ov q^3}{q^2}
-\frac{2\ov q^2}{q}\right)\ov\DD\c\BF\\
&+\frac{aQ\ov q^2}{q^2}\ov{\Jk}\c\BF
-2Q(q\DD-a\Jk)\c\ov{\BF}
+\mathfrak E_M.
\end{align*}
Rewriting the right-hand side in terms of the auxiliary
quantities, using $\DD q=-a\Jk+\widecheck{\DD q}$ and
$\DD\ov q=a\Jk-\widecheck{\DD q}$, gives
\begin{equation}
\label{eq:Mren-P-contribution}
\begin{split}
\nab_4\left(
2\ov q^{\,3}\ov{\Pc}
-4Qq\ov{\PFc}
-4Q\frac{\ov q^2}{q}\PFc
\right)={}&
\frac1{\ov q^2}\mathcal K
+\frac4{\ov q^3}\mathcal J_B
+Q\left(
\frac1{q^2\ov q}+\frac1{q\ov q^2}
\right)\mathcal F\\
&+Q\left(
\frac2{q^2\ov q^2}+\frac4{q\ov q^3}
\right)\mathcal J_F
-\frac{2Q}{q^3}\ov{\mathcal F}
-\frac{6Q}{q^4}\ov{\mathcal J_F}
+\mathfrak E_M.
\end{split}
\end{equation}

Next, using \eqref{eq:nab4:Zc}, \eqref{eq:nab4:Xh}
and $\nab_4(\ov q\,\ov{\Jk})=0$, we have
\begin{align*}
\nab_4\left(
q^2\Zc-\frac a2q(q+\ov q)\ov{\Jk}\c\Xh
\right)={}&
-q^2B-Q\BF
+O(r)A+O(1)\trXc+r^2\Ga_g\c\Ga_g,
\end{align*}
where the shear terms cancel in view of
\[
e_4\left(-\frac{a(q+\ov q)}{2\ov q^2}\right)
=\frac{aq}{\ov q^3}.
\]
Applying $(\ov q\,\ov\DD-a\ov{\Jk})\c$ to the above, we obtain
\begin{align*}
\nab_4\left(
(\ov q\,\ov\DD-a\ov{\Jk})\c
\left(q^2\Zc-\frac a2q(q+\ov q)
\ov{\Jk}\c\Xh\right)
\right)={}&
-(\ov q\,\ov\DD-a\ov{\Jk})\c(q^2B+Q\BF)
+\mathfrak E_M.
\end{align*}
Since
\[
q^2B+Q\BF
=
\frac{q^2}{\ov q^4}\mathcal B
+Q\left(\frac{3q}{\ov q^4}
+\frac1{\ov q^3}\right)\ov q^3\BF,
\]
the product rule gives
\begin{equation}
\label{eq:Mren-Z-contribution}
\begin{split}
\nab_4\left(
(\ov q\,\ov\DD-a\ov{\Jk})\c
\left(q^2\Zc-\frac a2q(q+\ov q)
\ov{\Jk}\c\Xh\right)
\right)={}&
-\frac{q^2}{\ov q^4}\mathcal K
-\left(\frac{2q}{\ov q^4}
+\frac{4q^2}{\ov q^5}\right)\mathcal J_B\\
&-Q\left(\frac{3q}{\ov q^4}
+\frac1{\ov q^3}\right)\mathcal F
-Q\left(\frac{12q}{\ov q^5}
+\frac6{\ov q^4}\right)\mathcal J_F
+\mathfrak E_M.
\end{split}
\end{equation}
Here and in \eqref{eq:Mren-P-contribution}, the terms
involving $\widecheck{\DD q}$ are of the form
$r^2\Ga_b\c(B,r^{-2}\BF)$ and are therefore included in
$\mathfrak E_M$.

We now combine \eqref{eq:Mren-P-contribution} and
\eqref{eq:Mren-Z-contribution}. Set
\begin{equation}
\label{eq:def-M0}
c(q,\ov q)
\vcentcolon=
\frac{(\ov q-q)(q+2\ov q)}{3\ov q^3},
\qquad
\mathcal M_0
\vcentcolon=
\ov q q^2[\Mc]_{\mathrm{ren}}-c(q,\ov q)\mathcal K.
\end{equation}
Recalling the definition of $[\Mc]_{\mathrm{ren}}$, we have
\begin{align*}
\mathcal M_0
={}&
(\ov q\,\ov\DD-a\ov{\Jk})\c
\left(q^2\Zc-\frac a2q(q+\ov q)\ov{\Jk}\c\Xh\right)\\
&+2\ov q^3\ov{\Pc}
-4Qq\ov{\PFc}
-4Q\frac{\ov q^2}{q}\PFc\\
&+\left(
-\frac1{\ov q^2}
-\frac{10(q-\ov q)}{3\ov q^3}
-\frac{(q-\ov q)^2}{\ov q^4}
\right)\mathcal J_B\\
&+Q\left(
\frac1{|q|^2}-\frac{q+\ov q}{\ov q^3}
\right)\mathcal F
-\frac Q{q^2}\ov{\mathcal F}\\
&+Q\left(
\frac2{q\ov q^2}
-\frac{3(q+\ov q)}{\ov q^4}
\right)\mathcal J_F
-\frac{2Q}{q^3}\ov{\mathcal J_F}.
\end{align*}
Using $e_4(q)=e_4(\ov q)=1$ and $e_4(q-\ov q)=0$,
we compute
\begin{align*}
e_4\left(
-\frac1{\ov q^2}
-\frac{10(q-\ov q)}{3\ov q^3}
-\frac{(q-\ov q)^2}{\ov q^4}
\right)
&=-\frac4{\ov q^3}
+\frac{2q}{\ov q^4}
+\frac{4q^2}{\ov q^5},\\
e_4\left(
\frac1{|q|^2}-\frac{q+\ov q}{\ov q^3}
\right)
&=-\frac1{q^2\ov q}
-\frac1{q\ov q^2}
+\frac{3q}{\ov q^4}
+\frac1{\ov q^3},\\
e_4\left(
\frac2{q\ov q^2}
-\frac{3(q+\ov q)}{\ov q^4}
\right)
&=-\frac2{q^2\ov q^2}
-\frac4{q\ov q^3}
+\frac{12q}{\ov q^5}
+\frac6{\ov q^4}.
\end{align*}
Consequently, all the terms involving $\mathcal J_B$,
$\mathcal F$, $\mathcal J_F$ and their conjugates cancel,
up to $\mathfrak E_M$, leaving
\begin{equation}
\label{eq:transport-M0}
\nab_4\mathcal M_0
=
\left(\frac1{\ov q^2}
-\frac{q^2}{\ov q^4}\right)\mathcal K
+\mathfrak E_M.
\end{equation}

Finally, since
\[
e_4c(q,\ov q)
=\frac{q^2}{\ov q^4}-\frac1{\ov q^2},
\qquad
c(q,\ov q)=O(r^{-2}),
\]
we deduce from \eqref{eq:transport-current-K} that
\[
\nab_4\bigl(c(q,\ov q)\mathcal K\bigr)
=
\left(\frac{q^2}{\ov q^4}
-\frac1{\ov q^2}\right)\mathcal K
+\mathfrak E_M.
\]
Adding this identity to \eqref{eq:transport-M0}, we obtain
\begin{align*}
\nab_4\bigl(\ov q q^2[\Mc]_{\mathrm{ren}}\bigr)
={}&
O(1)\dkb^{\leq1}\trXc
+O(r)\dkb^{\leq2}(A,\mathfrak X)
+r^2\dkb^{\leq1}(\Ga_g\c\Ga_g)\\
&+r^3\Ga_b\c(A,B,r^{-1}\BF),
\end{align*}
which is \eqref{eq:M4:renormalized-qtys:Mren-transport-eqn}.
This completes the proof.

\end{proof}


\subsection{Proof of \zcref{LE:MAINPOINTWISE-ELL=1B}}
 \label{section:ProofLemma-mainpointwise-ell=1B}
 

We write
\[
  \mathcal T:=\nabla_4-a\Re(\Jk)^b\nabla_b,
  \qquad
  [\bar{\DD}\cdot]_{ren}
  :=
  \bar{\DD}\cdot
  -\frac a2\bar{\Jk}\cdot\nabla_4
  -\frac a2\bar{\Jk}\cdot\nabla_3 .
\]
Recall that
\[
  \widetilde{\bm C}
  =
  r[\bar{\DD}\cdot]_{ren}(r^4\widetilde{\bm B})
  +4Q\bar q^2\PFc .
\]

We first record the transport equation for \(\widetilde{\bm B}\). Using
the \(e_4\)-Bianchi equation for \(B\), the Maxwell equation for \(\BF\),
the \(e_4\)-equation for \(\Pc\), and the identities
\(\nabla_4\Jk=-q^{-1}\Jk\), \(e_4(q)=1\), one obtains
\[
\begin{split}
  \mathcal T\widetilde{\bm B}+\frac4r\widetilde{\bm B}
  ={}&
  - \frac{4ia\cos\theta}{r^2}B
  - \frac{3a}{4}(\bar{\DD}\cdot B)\Jk
  -a\Re(\Jk)^b\nabla_bB
  +\frac12\bar{\DD}\cdot A  \\
  &-\frac a4\bar{\Jk}\cdot\nabla_4A
  -\frac{a}{4\bar q}\bar{\Jk}\cdot A
  -\frac{2Q}{q^3}\left(\BF-a\overline{\PFc}\Jk\right)
  +\mathcal E_1,
\end{split}
\]
where
\begin{align*}
      \mathcal E_1
  &=
  O(r^{-3})B
  +O(r^{-4})\BF
  +O(r^{-3})\dkb^{\le1}\Pc
  +O(r^{-4})\PFc
  +O(r^{-3})\dkb^{\le1}A\\
  &
  +O(r^{-4})\trXc+\Ga_g\cdot(B,A)
  +r^{-2}\Ga_g\cdot\Ga_g .
\end{align*}
We note the cancellation of the
\((Q/q^2)\nabla_4\BF\) term coming from the Bianchi equation for \(B\)
with the corresponding term produced by differentiating
\(-Qq^{-2}\BF\) in \(\widetilde{\bm B}\).

Next, by the frame transformation formula between \(\DD\) and \(\DD'\),
together with the algebraic identity
\[
  \bar{\DD}\cdot(\Jk\hot B)
  =
  -\frac14\bar{\Jk}\cdot(\DD\hot B)
  +\frac32(\bar{\DD}\cdot B)\Jk
  +2\Re(\Jk)^b\nabla_bB
  +\frac{8i(r^2+a^2)\cos\theta}{|q|^4}B
  +r^{-1}\Ga_b\cdot B,
\]
the first six displayed terms above satisfy
\[
\begin{split}
 &-\frac{4ia\cos\theta}{r^2}B
  - \frac{3a}{4}(\bar{\DD}\cdot B)\Jk
  -a\Re(\Jk)^b\nabla_bB
  +\frac12\bar{\DD}\cdot A
  -\frac a4\bar{\Jk}\cdot\nabla_4A
  -\frac{a}{4\bar q}\bar{\Jk}\cdot A  \\
 &\qquad =
 \frac12\bar{\DD}'\cdot\big(A-a(\Jk\hot B)\big)
 +\mathcal E_2,
\end{split}
\]
where
\begin{align*}
    \mathcal E_2
  &=
  O(r^{-3})B
  +O(r^{-2})\nabla_3B
  +O(r^{-4})\dk^{\le1}\BF
  +O(r^{-4})\Xh
  +O(r^{-2})\nabla_3A
  +O(r^{-3})\dk^{\le1}A\\
  &
  +\Ga_b\cdot\nabla_3A
  +r^{-1}\Ga_b\cdot(A,B)
  +r^{-2}\Ga_g\cdot\Ga_g .
\end{align*}
  
Multiplying by \(r^4\) and using \(e_4(r)=1\), we obtain
\[
\begin{split}
  \mathcal T(r^4\widetilde{\bm B})
  =
  \frac{r^4}{2}\bar{\DD}'\cdot\big(A-a(\Jk\hot B)\big)
  -2Qr\left(\BF-a\overline{\PFc}\Jk\right)
  +\mathcal E_3,
\end{split}
\]
where
\[
\begin{split}
  \mathcal E_3={}&
  O(1)\Xh
  +O(r)\dk^{\le1}B
  +O(1)\dk^{\le1}\BF
  +O(r^2)\nabla_3B
  +O(r)\dkb^{\le1}\Pc
  +O(1)\dk^{\le1}\PFc  \\
  &+O(1)\trXc
  +O(r^2)\nabla_3A
  +O(r)\dk^{\le1}A
  +r^4\Ga_g\cdot(B,A)
  +r^4\Ga_b\cdot\nabla_3A
  +r^2\dk^{\le1}(\Ga_g\cdot\Ga_g).
\end{split}
\]

Applying the commutator, see Lemma C.6.6 in \cite{klainermanKerrStabilitySmall2023},
\[
  [\mathcal T,r[\bar{\DD}\cdot]_{ren}]U
  =
  O(r^{-3})\dk^{\le1}U
  +O(r^{-2})\nabla_3U
  +\Ga_g\cdot\dk^{\le1}U,
\]
with \(U=r^4\widetilde{\bm B}\), and using
\[
  r\bar{\DD}'\cdot
  =
  r[\bar{\DD}\cdot]_{ren}
  +O(r^{-2})\dk^{\le1}
  +O(r^{-1})\nabla_3
  +r^{-1}\Ga_b\dk^{\le1}
  +\Ga_b\nabla_3,
\]
we infer
\[
\begin{split}
  \mathcal T\Big(r[\bar{\DD}\cdot]_{ren}(r^4\widetilde{\bm B})\Big)
  =
  \frac{r^5}{2}\bar{\DD}'\cdot\bar{\DD}'\cdot
  \big(A-a(\Jk\hot B)\big)
  -2Qr[\bar{\DD}\cdot]_{ren}(r\BF)
  +\mathcal E_4,
\end{split}
\]
where \(\mathcal E_4\) is bounded by the error \(\mathcal E\) in the statement,
except for the additional Maxwell cancellation term displayed explicitly.

It remains to absorb the last displayed term. From the Maxwell equation \eqref{eq:linearized-eqns:nab4-PFc}
and \(e_4(\bar q)=1\), we obtain
\[
  \nabla_4(\bar q^2\PFc)
  =
  \frac12\bar q^2\bar{\DD}\cdot\BF
  +O(1)\trXc
  +r^2\Ga_g\cdot\Ga_g .
\]
Equivalently,
\[
\begin{split}
  \mathcal T(\bar q^2\PFc)
  =
  \frac12 r[\bar{\DD}\cdot]_{ren}(r\BF)
  +O(1)\dk^{\le1}\BF
  +O(r)\nabla_3\BF
  +O(1)\dk^{\le1}\PFc
  +O(1)\trXc
  +r^2\Ga_g\cdot\Ga_g .
\end{split}
\]
Adding \(4Q\) times this identity to the above gives
\[
\begin{split}
  \mathcal T\widetilde{\bm C}
  =
  \frac{r^5}{2}\bar{\DD}'\cdot\bar{\DD}'\cdot
  \big(A-a(\Jk\hot B)\big)
  +\err,
\end{split}
\]
which is the desired identity.
This concludes the proof of the Lemma
\ref{LE:MAINPOINTWISE-ELL=1B}.

\printbibliography


\end{document}

%% file: Preamble.tex
\usepackage{amsthm,amsfonts,amssymb,amsmath,comment,mathtools}
\usepackage{tikz}
\usetikzlibrary{decorations.pathmorphing}
\usetikzlibrary{arrows.meta}
\usepackage{pgfplots}
\usepgfplotslibrary{fillbetween}
\usetikzlibrary{intersections}
\usetikzlibrary{calc}
\usepackage{mathabx}
\usepackage[utf8]{inputenc}
\usepackage[T1]{fontenc}
\usepackage{graphicx}
\usepackage{bbm}
\usepackage{slashed}
\colorlet{rouge}{red!50!black}
\colorlet{vert}{green!40!black}
\usepackage[bookmarksopen=true, colorlinks, linkcolor=vert, citecolor=rouge]{hyperref} 
\usepackage{mathrsfs}
\usepackage{geometry}
\usepackage[nottoc]{tocbibind}
\allowdisplaybreaks[3]
\renewcommand{\c}{\cdot}

\usepackage{zref-clever}
\zcsetup{cap=true}
\zcRefTypeSetup{equation}{
    Name-sg=,
    name-sg=,
    Name-pl=,
    name-pl=,
    Name-sg-ab=,
    name-sg-ab=,
    Name-pl-ab=,
    name-pl-ab=
}
\usepackage{bm}

\AddToHook{env/proposition/begin}{%
  \zcsetup{countertype={thm=proposition}}}
\AddToHook{env/lemma/begin}{%
  \zcsetup{countertype={thm=lemma}}}
\AddToHook{env/remark/begin}{%
  \zcsetup{countertype={thm=remark}}}
\AddToHook{env/corollary/begin}{%
  \zcsetup{countertype={thm=corollary}}}
\AddToHook{env/definition/begin}{%
  \zcsetup{countertype={thm=definition}}}
\AddToHook{env/theorem/begin}{%
  \zcsetup{countertype={thm=theorem}}}
 \newtheorem{thm}{Theorem}[section]
\newtheorem{theorem}[thm]{Theorem}
\newtheorem{remark}[thm]{Remark}
\newtheorem{lemma}[thm]{Lemma}

\newtheorem{proposition}[thm]{Proposition}

\newtheorem{corollary}[thm]{Corollary}
\newtheorem{definition}[thm]{Definition}

\DeclarePairedDelimiter{\abs}{\lvert}{\rvert}
\DeclarePairedDelimiter{\norm}{\lVert}{\rVert}

\newcommand{\ImprovedQty}{\Gamma_g^\bowtie}

\def\bF{\,^{(\mathbf{F})} \hspace{-2.2pt}\b}
\def\bbF{\,^{(\mathbf{F})} \hspace{-2.2pt}\bb}
\def\rhoF{\,^{(\mathbf{F})} \hspace{-2.2pt}\rho}

\def\rhodF{\,^{(\mathbf{F})} \hspace{-2.2pt}\rhod}

\def\BF{\,^{(\mathbf{F})} \hspace{-2.2pt} B}
\def\BBF{\,^{(\mathbf{F})} \hspace{-2.2pt}\underline{B}}
\def\PF{\,^{(\mathbf{F})} \hspace{-2.2pt} P}

\renewcommand{\a}{{\alpha}}

\renewcommand{\b}{{\beta}}

\newcommand{\Ga}{\Gamma}
\newcommand{\de}{\delta}
\newcommand{\De}{\Delta}
\newcommand{\ep}{\varepsilon}

\newcommand{\la}{\lambda}

\newcommand{\Si}{\Sigma}
\newcommand{\om}{\omega}

\newcommand{\vphi}{\varphi}

\renewcommand{\th}{\theta}

\newcommand{\ze}{\zeta}

\newcommand{\nab}{\nabla}

\newcommand{\Up}{\Upsilon}

\newcommand{\Zc}{\widecheck{Z}}
\newcommand{\Hc}{\widecheck{H}}

\newcommand{\trXc}{\widecheck{\tr X}}
\newcommand{\trXbc}{\widecheck{\tr\Xb}}
\newcommand{\Pc}{\widecheck{P}}
\newcommand{\PFc}{\widecheck{\PF}}
\newcommand{\ombc}{\widecheck{\omb}}

\newcommand{\Mc}{\widecheck M}
\newcommand{\rhoc}{\widecheck{\rho}}
\newcommand{\rhoFc}{\widecheck{\rhoF}}

\renewcommand{\ombc}{\underline{\widecheck{\omega}}}

\newcommand{\trchc}{\widecheck{\tr\chi}}
\newcommand{\trchbc}{\widecheck{\tr\chib}}

\newcommand{\pr}{{\partial}}
\newcommand{\les}{\lesssim}
\renewcommand{\c}{\cdot}

\newcommand{\trch}{{\tr\chi}}
\newcommand{\chih}{{\widehat \chi}}
\newcommand{\chib}{{\underline \chi}}
\newcommand{\chibh}{{\underline{\chih}}}

\newcommand{\etab}{{\underline \eta}}
\newcommand{\omb}{{\underline{\om}}}
\newcommand{\bb}{{\underline{\b}}}
\renewcommand{\aa}{\protect\underline{\a}}
\newcommand{\xib}{{\underline \xi}}

\newcommand{\Xib}{\underline{\Xi}}

\newcommand{\qf}{\qk}

\newcommand{\F}{\mathbf{F}}

\renewcommand{\div}{\sdiv}

\newcommand{\DDc}{\,^{(c)} \DD}

\newcommand{\hot}{\widehat{\otimes}}
\newcommand{\rhod}{\,\dual\hspace{-2pt}\rho}

\newcommand{\Bb}{\underline{B}}
\newcommand{\Xbh}{\widehat{\Xb}}

\newcommand{\Ab}{\underline{A}}
\newcommand{\MMext}{\ext}

\newcommand{\Mext}{\ext}

\newcommand{\ext}{{^{(ext)}\MM}}

\newcommand{\Gag}{\Ga_g}
\newcommand{\Gab}{\Ga_b}

\newcommand{\D}{\mathbf{D}}
\newcommand{\DD}{\mathcal{D}}
\newcommand{\dkb}{\slashed{\dk}}

\newcommand{\Xb}{\underline{X}}
\newcommand{\Lieb}{{\slashed{\Lie}}}
\newcommand{\T}{{\mathbf{T}}}
\renewcommand{\c}{\cdot}

\newcommand{\Hb}{{\underline{H}}}

\newcommand{\dec}{\de_{dec}}

\DeclareMathOperator{\sdiv}{div}

\newcommand{\fb}{\underline{f}}
\newcommand{\qk}{\mathfrak{q}}

\newcommand{\pf}{\mathfrak{p}}

\newcommand{\Jk}{\mathfrak{J}}

\newcommand{\dk}{\mathfrak{d}}

\newcommand{\ds}{\displaystyle}

\renewcommand{\O}{\mathbf{O}}

\newcommand{\dee}{\de_{extra}}

\newcommand{\atr}{{}^{(a)}\tr}
\newcommand{\atrch}{\atr\chi}
\newcommand{\atrchb}{\atr\chib}
\newcommand{\muc}{\widecheck{\mu}}

\newcommand{\ov}{\overline}

 \newcommand{\Xh}{\widehat{X}}

\newcommand{\MM}{\mathcal{M}}

\DeclareMathOperator{\tr}{tr}

\renewcommand{\th}{\theta}
\renewcommand{\a}{\alpha}
\renewcommand{\b}{\beta}
\newcommand{\g}{{\bf g}}

\renewcommand{\aa}{\underline{\a}}

\newcommand{\Jp}{J^{(p)}}
\DeclareMathOperator{\err}{Err}

\numberwithin{equation}{section}

\newcommand{\W}{{\bf W}}
\newcommand{\Lie}{{\mathcal L}}

\newcommand{\dual}{{^*}}

 \newcommand{\trchb}{\tr\chib}

\newcommand{\dds}{\slashed{d}^*}
\newcommand{\ddd}{\slashed{d}}

\newcommand{\hch}{\widehat{\chi}}
\newcommand{\hchb}{\widehat{\chib}}

\DeclareMathOperator{\curl}{curl}

\newcommand{\Z}{{\mathbf{Z}}}

\newcommand{\jS}{j^{Sw}}

\newcommand{\MextGaugeInvAss}{\mathcal{G}_{(\operatorname{ext})}}
\newcommand{\IntGaugeInvAss}[2]{\mathcal{G}_{#1}^{#2}}

\makeatother
\allowdisplaybreaks

%% file: MExt.tex
\begin{tikzpicture}[scale=1,every node/.style={scale=1.0}]
  \def \s{2}
  \coordinate (SStar) at (0, \s);
  \coordinate (SigmaStarEnd) at (\s, \s);

  \def \MExtBottomLength{1.2*\s}
  \def \MExtTopLength{0.3*\s}
  \coordinate (MExtLowerRight) at ($(SigmaStarEnd) - (\MExtBottomLength,\MExtBottomLength)$);
  \coordinate (MExtLowerLeft) at ($(SStar) - (\MExtTopLength, \MExtTopLength)$);

  \draw[ultra thick, blue, decorate,decoration = {snake, amplitude = 2pt, segment length= 30pt}] (SStar)
  -- node[midway, above]{$\Sigma_{*}$}
  (SigmaStarEnd);
  \draw (SigmaStarEnd) -- (MExtLowerRight);
  \draw (SStar) -- (MExtLowerLeft);
  \draw[red, dashed, decorate,decoration = {snake, amplitude = 2pt, segment length= 45pt}] (MExtLowerLeft) -- (MExtLowerRight);
  \node[circle, draw=black, fill=white,inner sep=2pt, label={$S_{*}$}] at (SStar) {};
\end{tikzpicture}